\documentclass[a4paper,UKenglish,cleveref, autoref, thm-restate]{lipics-v2021}

\usepackage{tikz}
\usepackage{graphicx}
\usepackage{amsmath}
\usepackage{amssymb}
\usepackage{subcaption}
\usepackage{stmaryrd}
\SetSymbolFont{stmry}{bold}{U}{stmry}{m}{n}
\DeclareFontFamily{U}{stmry}{}
\DeclareFontShape{U}{stmry}{m}{n}{
  <-5.5> stmary5
  <5.5-6.5> stmary6
  <6.5-7.5> stmary7
  <7.5-8.5> stmary8
  <8.5-9.5> stmary9
  <9.5-> stmary10
}{}

\DeclareFontShape{T1}{lmr}{bx}{sc}{<-> ssub * cmr/bx/sc}{}
\input{t1lmss.fd}
\DeclareFontShape{T1}{lmss}{bx}{sc}{<->ssub * lmss/bx/n}{}

\usetikzlibrary{automata,matrix,shapes, arrows.meta, positioning, calc, fit, backgrounds}
\usetikzlibrary{decorations.pathreplacing}
\usepackage{xspace}
\newtheorem*{openquestion}{Open Question}
\NewDocumentCommand\highlight{m}{\pmb{#1}}

\NewDocumentCommand\Dom{r()}{\mathop{Dom}(#1)}
\NewDocumentCommand\subtree{e{_} m}{#2_{#1}}  

\NewDocumentCommand\AP{}{\mathit{AP}}  
\NewDocumentCommand\Var{}{\mathit{Var}}  

\NewDocumentCommand\Lang{r()}{\mathscr{L}(#1)}  

\renewcommand\textsc[1]{\text{\upshape\scshape #1}}

\newcommand{\MSO}{\textsc{MSO}\xspace}
\newcommand{\MCL}{\textsc{MCL}\xspace}

\newcommand{\MPL}{\textsc{MPL}\xspace}

\newcommand{\WMPL}{\textsc{WMPL}\xspace}
\newcommand{\FO}{\textsc{FO}\xspace}
\newcommand{\WMSO}{\textsc{WMSO}\xspace}
\newcommand{\WMCL}{\textsc{WMCL}\xspace}
\newcommand{\WCL}{\textsc{WMCL}\xspace}

\newcommand{\PDL}{\textsc{PDL}\xspace}

\newcommand{\LPDL}{\textsc{LPDL}\xspace}

\newcommand{\DPDL}{\textsc{$\Delta$PDL}\xspace}

\NewDocumentCommand{\Loop}{d()}{\mathop{loop}\IfValueT{#1}{(#1)}}

\let\oldrangle\rangle

\makeatletter
\def\rangle{%
  \oldrangle
  \@ifnextchar^{\rangle@sup}{}%
}
\def\rangle@sup^+{%
  ^{\mkern-1.8mu\raisebox{0.25ex}{$\scriptscriptstyle \infty$}}%
}
\makeatother

\newcommand{\WoT}{\textsc{WoT}\xspace}

\newcommand{\CTLs}{\textsc{CTL$^*$}\xspace}
\newcommand{\ECTLs}{\textsc{ECTL$^*$}\xspace}

\newcommand{\PCTL}{\textsc{PCTL}\xspace}
\newcommand{\CTL}{\textsc{CTL}\xspace}

\newcommand{\Lmu}{\textsc{L$_\mu$}\xspace}
\newcommand{\Lmupdl}{\textsc{L$_\mu^\PDL$}\xspace}
\newcommand{\Lmulpdl}{\textsc{L$_\mu^\LPDL$}\xspace}
\newcommand{\Lmudpdl}{\textsc{L$_\mu^\DPDL$}\xspace}
\newcommand{\AFLmu}{\textsc{AFL$_\mu$}\xspace}

\newcommand{\spli}{{\emph{split}}\xspace}

\let\diamond\Diamond
\let\square\Box

\newcommand{\APT}{\textsc{APT}\xspace}
\newcommand{\ABT}{\textsc{ABT}\xspace}

\newcommand{\AWT}{\textsc{AWT}\xspace}
\newcommand{\HWT}{\textsc{HWT}\xspace}

\newcommand{\NBW}{\textsc{NBW}\xspace}
\newcommand{\DBW}{\textsc{DBW}\xspace}
\newcommand{\UWW}{\textsc{UWW}\xspace}

\newcommand{\UBW}{\textsc{UBW}\xspace}

\newcommand{\NCW}{\textsc{NCW}\xspace}
\newcommand{\UCW}{\textsc{UCW}\xspace}

\newcommand{\HTApm}{\textsc{HWT$_\pm$}\xspace}
\newcommand{\HPT}{\textsc{HPT}\xspace}

\newcommand{\DSW}{\textsc{DSW}\xspace}

\newcommand{\Y}{\mathsf{Y}\xspace}

\newcommand{\lipicsitem}{\textcolor{lipicsBulletGray}{\rule{0.67em}{0.33em}}\hspace{0.83em}}

\title{\PDL Strikes Back: Expressiveness and Definability on Words-on-Trees Languages} 

\author{Massimo {Benerecetti}}{Università degli Studi di Napoli ``Federico II'', Italy}{massimo.benerecetti@unina.it}{}{}
\author{Dario {Della Monica}}{Università degli Studi di Udine, Italy}{dario.dellamonica@uniud.it}{}{}
\author{Angelo {Matteo}}{Università degli Studi di Udine, Italy}{angelo.matteo@uniud.it}{}{}
\author{Fabio {Mogavero}}{Università degli Studi di Napoli ``Federico II'', Italy}{fabio.mogavero@unina.it}{}{}
\author{Gabriele {Puppis}}{Università degli Studi di Udine, Italy}{gabriele.puppis@uniud.it}{}{}

\authorrunning{M. Benerecetti, D. Della Monica, A. Matteo, F. Mogavero and G. Puppis} 

\Copyright{Massimo Benerecetti, Dario Della Monica, Angelo Matteo, Fabio Mogavero and Gabriele Puppis} 



\nolinenumbers 

\acknowledgements{We are grateful to Stefano Pessotto for early discussions about the proof of \Cref{lem:twlemma}.}

\EventEditors{}
\EventNoEds{2}
\EventLongTitle{}
\EventShortTitle{}
\EventAcronym{}
\EventYear{}
\EventDate{}
\EventLocation{}
\EventLogo{}
\SeriesVolume{}
\ArticleNo{}

\begin{document}

\maketitle

\begin{abstract}
Logical definability problems ask whether a language specified in an expressive formalism 
can also be defined in a weaker logic. For regular languages of infinite trees, these problems remain largely open. 
We investigate them for \emph{words-on-trees} (\WoT) languages, a subclass of 
the $\omega$-regular tree languages in which a tree is accepted precisely when all its branches, 
viewed as infinite words, belong to an underlying $\omega$-regular word language.
Our approach builds on two early extensions of propositional dynamic logic 
over infinite unordered full binary trees: Loop \PDL (\LPDL) and Delta \PDL (\DPDL).

We first determine where these logics lie within the expressive hierarchies 
of the modal $\mu$-calculus, monadic second-order logic (\MSO), and tree automata.
We show that \DPDL is effectively equivalent in expressive power to 
monadic chain logic (\MCL) and characterise it by a corresponding syntactic fragment 
of the modal $\mu$-calculus. For \LPDL, we give an effective translation into an 
equivalent fragment of the alternation-free modal $\mu$-calculus, and introduce 
a matching automata model, which we call hesitant weak tree automata.

We then use these characterisations to solve the corresponding definability
problems over \WoT languages.
One of our main results shows that \LPDL is as expressive as
weak monadic second-order logic (\WMSO) over \WoT languages.
More precisely, a \WoT language is \LPDL-definable exactly when its underlying
word language is a recurrence language in the Manna-Pnueli hierarchy.
This characterisation makes the following problem decidable: given a sentence of
\MSO defining a \WoT language, check whether that language is definable
in \LPDL.
Among other results, we also show that a \WoT language is definable in weak monadic chain logic
(\WMCL), resp.~first-order logic (\FO), if and only if its underlying word language 
is a safety language, resp.~a star-free safety language.
Building on these characterisations, we get that both the \WMCL- and \FO-definability 
problems are decidable for \WoT languages specified by \MSO sentences.
\end{abstract}


 \newpage
 \tableofcontents
\newpage

\newcommand{\figexpr}
{
  \begin{tikzpicture}[
    node/.style={
        minimum width=2.2cm,
        minimum height=0.7cm,
        font=\large,
        inner sep=2pt
    },
    vequiv/.style={
        inner sep=0pt,
        font=\large
    },
    citelabel/.style={
        font=\scriptsize,
        inner sep=1pt
    },
    contribution area/.style={
        fill=blue!20,
        draw=blue!60,
        fill opacity=0.5,
        rounded corners=4pt,
        line width=1pt,
        inner sep=2pt
    },
    open question area/.style={
        fill=orange!20,
        draw=orange,
        fill opacity=0.5,
        rounded corners=4pt,
        line width=1.3pt,
        inner sep=2pt
    }
]

\matrix(m) [
    ampersand replacement=\&,
    matrix of math nodes,
    row sep=0.9cm,
    column sep=2.2cm,
    nodes={node}
] {
    \WMCL
      \&
    \parbox{2.2cm}{
        \centering
        \color{orange!90!black}
        natural fragment\\
        of \WMSO?
    }
      \&
    \MCL
    \\
    \PDL
      \&
    \LPDL
      \&
    \DPDL
    \\
    \Lmupdl
      \&
    \Lmulpdl
      \&
    \Lmudpdl
    \\
    \HTApm
      \&
    \HWT
      \&
    \HPT
    \\
};

\begin{scope}[on background layer]
    \foreach \i in {1,2,3} {
        \node[
            fit=(m-1-\i) (m-4-\i),
            fill=gray!10,
            rounded corners=6pt,
            draw=gray!20,
            dashed,
            line width=0.5pt,
            inner sep=6pt
        ] (col\i) {};
    }

    \node[
        contribution area,
        fit=(m-2-2) (m-4-2)
    ] {};

    \node[
        contribution area,
        fit=(m-1-3) (m-3-3)
    ] {};

    \node[
        open question area,
        fit=(m-1-2)
    ] {};
\end{scope}

\tikzset{
    relationSymbol/.style={
        font=\fontsize{40}{48}\selectfont,
        inner sep=0pt
    }
}

\coordinate (midL) at ($(col1.east)!0.5!(col2.west)$);
\coordinate (midR) at ($(col2.east)!0.5!(col3.west)$);

\node[relationSymbol, xshift=-0.1cm] at (midL) {$<$};
\node[relationSymbol, xshift=-0.1cm] at (midR) {$<$};

\path
    (m-1-1) -- (m-2-1)
    node[midway, vequiv] {\rotatebox{90}{$\equiv$}}
    node[midway, right=0.15cm, citelabel] {\cite{Car15}};

\path
    (m-2-1) -- (m-3-1)
    node[midway, vequiv] {\rotatebox{90}{$\equiv$}}
    node[midway, right=0.15cm, citelabel] {\cite{CV14}};

\path
    (m-3-1) -- (m-4-1)
    node[midway, vequiv] {\rotatebox{90}{$\equiv$}}
    node[midway, right=0.15cm, citelabel] {\cite{Car15,CV14}};

\path
    (m-1-2) -- (m-2-2)
    node[midway, vequiv, text=orange!90!black]
        {\rotatebox{90}{$\equiv\;?$}};

\path
    (m-2-2) -- (m-3-2)
    node[midway, vequiv] {\rotatebox{90}{$\equiv$}}
    node[midway, right=0.15cm, citelabel]
        {Th.~\ref{thm:mulpdl=lpdl}};

\path
    (m-3-2) -- (m-4-2)
    node[midway, vequiv] {\rotatebox{90}{$\equiv$}}
    node[midway, right=0.15cm, citelabel]
        {Th.~\ref{thm:mainthm}};

\path
    (m-1-3) -- (m-2-3)
    node[midway, vequiv] {\rotatebox{90}{$\equiv$}}
    node[midway, right=0.15cm, citelabel]
        {Th.~\ref{thm:dpdl=mcl}};

\path
    (m-2-3) -- (m-3-3)
    node[midway, vequiv] {\rotatebox{90}{$\equiv$}}
    node[midway, right=0.15cm, citelabel]
        {Th.~\ref{thm:mudpdl=dpdl}};

\path
    (m-3-3) -- (m-4-3)
    node[midway, vequiv] {\rotatebox{90}{$\equiv$}};

\end{tikzpicture}
}

\newcommand{\figomegahier}
{
  \begin{tikzpicture}[
                auto,
                >=Stealth,
                every node/.style={transform shape}
            ]
                \pgfdeclarelayer{background}
                \pgfsetlayers{background,main}

                \tikzset{
                    box/.style={
                        rectangle,
                        rounded corners,
                        draw=black,
                        minimum width=4.2cm,
                        minimum height=1.5cm,
                        align=center,
                        inner sep=4pt,
                        font=\normalsize
                    },
                    new result/.style={
                        fill=blue!20,
                        draw=blue!60,
                        line width=1pt
                    }
                }

                \node (react) [box] {
                    \textbf{Reactivity} \\
                    {\small \MCL}
                };

                \node (recurr) [box, new result, below left=1.8cm and -0.4cm of react] {
                    \textbf{Recurrence} \\
                    {\small \LPDL}
                };
                \node (persist) [box, below right=1.8cm and -0.4cm of react] {
                    \textbf{Persistence}
                };

                \node (oblig) [box, below=4.5cm of react] {
                    \textbf{Obligation}
                };

                \node (safe) [box, new result, below left=1.8cm and -0.4cm of oblig] {
                    \textbf{Safety} \\
                    {\small \WCL}
                };
                \node (guaran) [box, below right=1.8cm and -0.4cm of oblig] {
                    \textbf{Guarantee}
                };

                \path [->, thick] (recurr) edge (react);
                \path [->, thick] (persist) edge (react);
                \path [->, thick] (oblig) edge (recurr);
                \path [->, thick] (oblig) edge (persist);
                \path [->, thick] (safe) edge (oblig);
                \path [->, thick] (guaran) edge (oblig);

                \begin{pgfonlayer}{background}
                    \path [fill=gray!20, rounded corners=0.5cm]
                        ($(recurr.north west) + (-0.4, 0.4)$) --
                        ($(recurr.north east) + (0.4, 0.4)$) --
                        ($(oblig.north east) + (0.4, 0.4)$) --
                        ($(guaran.north east) + (0.4, 0.4)$) --
                        ($(guaran.south east) + (0.4, -0.4)$) --
                        ($(safe.south west) + (-0.4, -0.4)$) --
                        cycle;
                \end{pgfonlayer}

                \node[above right=4mm and 0.1cm of guaran, font=\sffamily\bfseries, text=gray!80!black, align=center] (wmso_note) {Classes whose \\ \WoT languages \\ are definable in \\ \WMSO};
                \draw[-{Latex[length=2.5mm]}, thick, gray!80!black, shorten >=2pt] (wmso_note.west) to[out=180, in=0] ($(wmso_note.west) + (-1, 0)$);

            \end{tikzpicture}%
}

\newcommand{\figsfomegahier}
{
  \begin{tikzpicture}[
      auto,
      >=Stealth,
      every node/.style={transform shape}
    ]
    \pgfdeclarelayer{background}
    \pgfsetlayers{background,main}
    
    \tikzset{
      box/.style={
        rectangle,
        rounded corners,
        draw=black,
        minimum width=4.2cm,
        minimum height=1.5cm,
        align=center,
        inner sep=4pt,
        font=\normalsize
      },
      new result/.style={
        fill=blue!20,
        draw=blue!60,
        line width=1pt
      }
    }
    
    \node (react2) [box] {
      \textbf{Reactivity} \\
             {\small \MPL}
    };
    
    \node (recurr2) [box, below left=1.8cm and -0.4cm of react2] {
      \textbf{Recurrence} \\
             {\small \PCTL \cite{BDMMP26}}
    };
    \node (persist2) [box, below right=1.8cm and -0.4cm of react2] {
      \textbf{Persistence}
    };
    
    \node (oblig2) [box, below=4.5cm of react2] {
      \textbf{Obligation}
    };
    
    \node (safe2) [box, new result, below left=1.8cm and -0.4cm of oblig2] {
      \textbf{Safety} \\
             {\small \FO, \WMPL}
    };
    \node (guaran2) [box, below right=1.8cm and -0.4cm of oblig2] {
      \textbf{Guarantee}
    };
    
    \path [->, thick] (recurr2) edge (react2);
    \path [->, thick] (persist2) edge (react2);
    \path [->, thick] (oblig2) edge (recurr2);
    \path [->, thick] (oblig2) edge (persist2);
    \path [->, thick] (safe2) edge (oblig2);
    \path [->, thick] (guaran2) edge (oblig2);
    
    \begin{pgfonlayer}{background}
      \path [fill=gray!20, rounded corners=0.5cm]
      ($(recurr2.north west) + (-0.4, 0.4)$) --
      ($(recurr2.north east) + (0.4, 0.4)$) --
      ($(oblig2.north east) + (0.4, 0.4)$) --
      ($(guaran2.north east) + (0.4, 0.4)$) --
      ($(guaran2.south east) + (0.4, -0.4)$) --
      ($(safe2.south west) + (-0.4, -0.4)$) --
      cycle;
    \end{pgfonlayer}
    
    \node[above right=4mm and 0.1cm of guaran2, font=\sffamily\bfseries, text=gray!80!black, align=center] (wmso_note2) {Classes whose \\ \WoT languages \\ are definable in \\ \WMSO};
    \draw[-{Latex[length=2.5mm]}, thick, gray!80!black, shorten >=2pt] (wmso_note2.west) to[out=180, in=0] ($(wmso_note2.west) + (-1, 0)$);
    
  \end{tikzpicture}%
}



\section{Introduction}

Over infinite, unordered, full binary trees, the modal $\mu$-calculus, monadic
second-order logic (\MSO), and alternating parity tree automata provide three
equivalent views of regular branching-time
properties~\cite{Koz83,Rab69,EJ91,Lod21}.
This robust equivalence, however, becomes considerably less transparent 
at the level of fragments, 
where one asks how restrictions on fixpoint recursion
and second-order quantification correspond to restrictions on automata
transitions and acceptance conditions.
These questions are important from both a descriptive and an algorithmic perspective. 
At the descriptive level, they identify which forms of recursion and set quantification 
are necessary to express a given property. At the algorithmic level, they lead to 
\emph{definability (or membership) problems}: given a regular tree language, 
determine whether it can be defined in a weaker logic or recognised by a more 
restricted automata model. 
For instance, given an \MSO sentence defining a tree language, is there an equivalent 
sentence in weak \MSO (\WMSO), monadic chain logic (\MCL), or first-order logic (\FO)? 
Despite decades of research, decidability of these problems remain largely open for 
the full class of $\omega$-regular tree languages.

The difficulty is structural.
For word languages, foundational results by Sch{\"u}tzenberger~\cite{Sch65},
McNaughton and Papert~\cite{MP71}, and Perrin and Pin~\cite{PP95} underpin
algebraic, logical, and automata-theoretic methods that yield decision
procedures for numerous fragments of first-order and temporal logic.
For finite tree languages, several algebraic formalisms have likewise been
developed, giving rise to a comparatively mature theory~\cite{Boj21}.
For infinite tree languages, by contrast, the algebraic landscape remains far
more fragmented.
Existing approaches include algebras for infinite forests~\cite{BI09}, regular
tree algebras and their applications to logical
fragments~\cite{Blu11,Blu20,BL21}, and recent set-system algebras~\cite{CDK25}.
Although these developments have yielded important partial results, they have
not yet produced a comparably general and effective theory of logical
definability for infinite trees~\cite{Blu26}.
This gap is compounded by the complex interplay between branching and infinite
paths, which makes definability problems notoriously hard.
For example, more than fifty years after Rabin established the
automata-theoretic framework for infinite trees~\cite{Rab69,Rab70}, it remains
open whether a regular tree language, given, say, by a parity or Rabin tree
automaton, is definable in \WMSO~\cite{CKLV13}.
The few positive results have come either by restricting the input languages or
by isolating specific classes of automata.

A particularly well-behaved setting is provided by \emph{words-on-trees} (\WoT) languages,
which are tree languages of the form $\triangle[L]$, consisting of trees whose branches 
spell words in a given $\omega$-word language $L$, called the \emph{underlying word language}.
Thus, membership in a \WoT language is determined branchwise by its underlying word language.
Crucially, this subclass can be recognised effectively: given an $\omega$-regular tree language, 
specified for instance by an \MSO sentence or by a Rabin tree automaton, one can decide whether 
it is a \WoT language and, if so, extract its underlying word language (cf.~\cite{Boj08}). 
Kupferman and Vardi~\cite{KV05} characterised the \WoT languages that are also definable in
\WMSO in terms of deterministic Büchi recognisability of their underlying word languages. 
Combined with the effective test and extraction above, their characterisation yields 
a decision procedure for \WMSO-definability over the subclass of \WoT languages.
This transfer from words to trees is no coincidence. 
A result of Kupferman, Safra, and Vardi~\cite{KSV06} further illustrates why
this subclass is interesting: 
an $\omega$-word language $L$ is recognised by a
non-deterministic B\"uchi word automaton but by no deterministic B\"uchi word
automaton if and only if $\triangle[L]$ is recognised by a non-deterministic
Rabin tree automaton but by no non-deterministic B\"uchi tree automaton.
In other words, universal branchwise lifting transfers the expressive gap 
between non-deterministic and deterministic B\"uchi word automata to the gap 
between Rabin and B\"uchi tree automata. 
Although this correspondence does not reduce arbitrary tree-language questions to 
word-language questions, it shows why restricting attention to \WoT languages 
allows powerful methods from the theory of $\omega$-words to be applied to trees.

From the viewpoint of expressive power, \WoT languages do not require the full
strength of \MSO: every such language is indeed definable in 
\emph{Monadic Chain Logic} (\MCL), the restriction of \MSO in which set 
quantification is limited to sets of nodes totally ordered by the ancestor relation.
Although \MCL and \WMSO are incomparable over arbitrary trees, this inclusion
implies that, over \WoT languages, their common expressive power coincides with
that of \WMSO.
The characterisation of Kupferman and Vardi describes this class via word
automata for the underlying language, rather than via a formalism operating
directly on trees.
This raises a different question:
\emph{can the same class be captured by a natural logic interpreted over trees?}
This is precisely the central question addressed in this work.
We show that the intersection of \WoT and \WMSO is captured precisely by an old, 
arguably overlooked, extension of propositional dynamic logic (\PDL), namely \emph{Loop \PDL}
(\LPDL)\footnote{Here and throughout, \LPDL denotes the Harel-Sherman
infinite-computation construct, not the self-reachability operator recently
called LoopPDL in description logic~\cite{BS26}, nor the Loop-PDL of
\cite{Dan84}, which is the extension of PDL with a
self-reachability operator.}.
Moreover, thanks to this characterisation, Kupferman and Vardi's decision procedure 
of \WMSO-definability within \WoT languages can be directly used to decide
the definability problem for \LPDL
within the same subclass.
As a matter of fact, we conjecture that our characterisation extends
beyond the \WoT setting: over arbitrary trees, \LPDL is expected 
to capture exactly the languages definable in both \WMSO and \MCL.

We also provide similar characterisations and decision procedures 
for the target logics \emph{weak monadic chain logic} and \emph{first-order logic}.
To the best of our knowledge, these are the first decidability results for
membership problems on these logics over any subclass of regular languages of infinite trees.

\paragraph*{Main Contributions}

The contributions of the paper are split into two main parts.
The first one revisits two early extensions of \PDL, namely \LPDL and \emph{\DPDL}, over infinite, unordered,
full binary trees.
It combines classical connections with new 
automata-theoretic characterisations that position both logics within 
the hierarchies of modal $\mu$-calculus and \MSO.
The second part, instead, uses those findings to obtain decidability results
over \WoT languages for \LPDL, weak monadic chain logic (\WMCL), and first-order
logic (\FO).

\subparagraph*{Looping in \PDL and Expressive Power.}

\begin{figure}[!t]
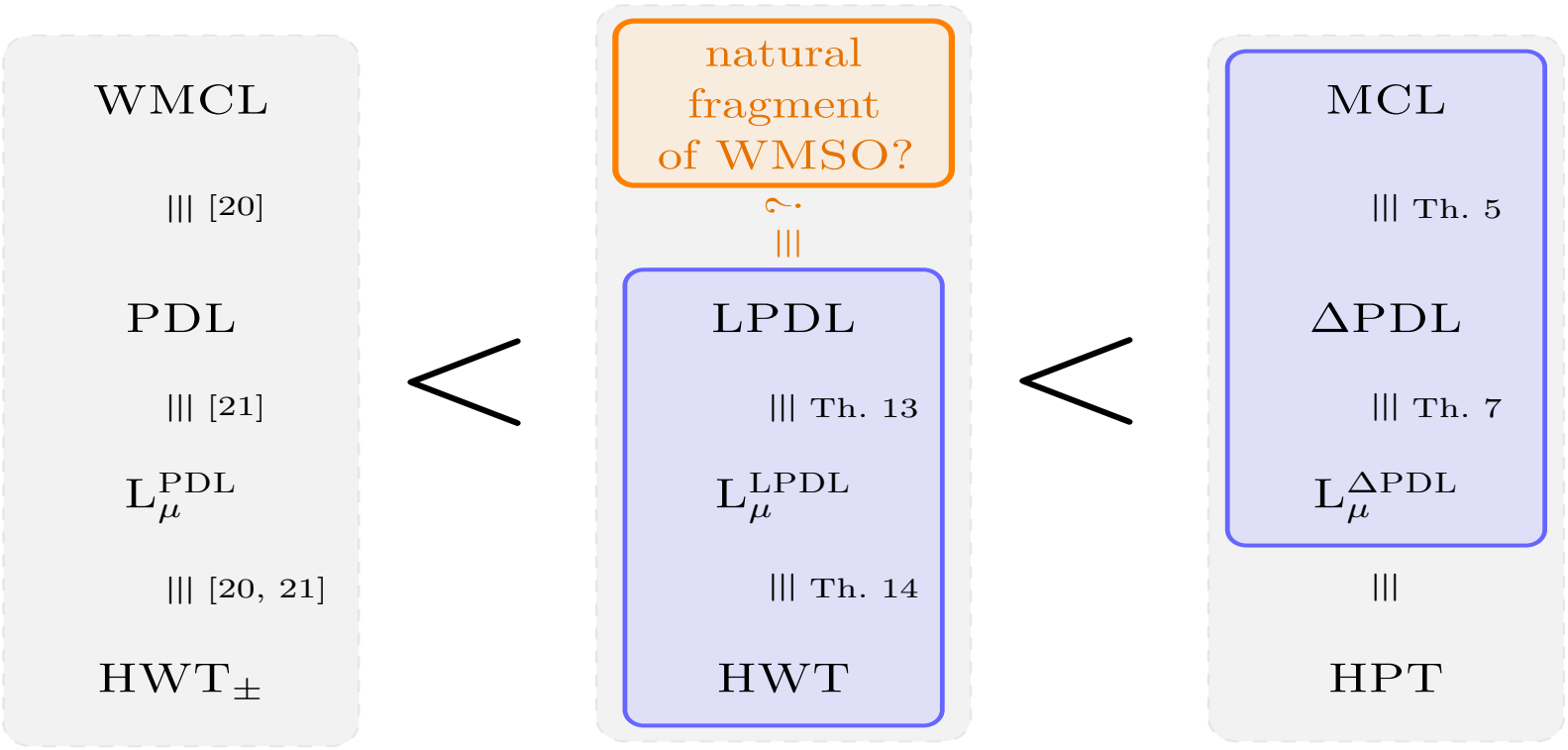

\centering
\scalebox{0.9}[0.75]{
\figexpr
}
\caption{\label{fig:logical_map_enhanced}
Summary of main equivalence results ($<$ denotes strict increase in expressive
power).
}
\end{figure}

Figure~\ref{fig:logical_map_enhanced} summarises the results of the first part.
Such results identify the precise connections between (extensions of) \PDL,
(fragments of) \MSO and the $\mu$-calculus, and classes of tree automata.
The greyed areas in the figure include equivalence results already present in
the literature, while the blue ones contain new results.

\PDL~\cite{FL79} extends modal logic with
modalities of the form $\langle \rho \rangle \varphi$, where $\rho$ is a regular
program.
Its iteration operator $\rho^*$ describes arbitrarily long but finite executions
and, by itself, cannot describe a program that runs forever.
This limitation motivated two early extensions.
\LPDL
was isolated and studied by Harel and
Sherman~\cite{HS82}, building on Harel and Pratt's earlier treatment of
divergence~\cite{HP78}, and adds a construct $\Loop(\rho)$
expressing that an execution of $\rho$ can diverge.
Streett's \emph{\DPDL}~\cite{Str82} instead adds a construct $\Delta(\rho)$
expressing an infinite computation composed of an infinite number of consecutive
executions of $\rho$.
Over arbitrary transition systems, these logics form the strict hierarchy $\PDL
< \LPDL < \DPDL$~\cite{HS82}.
The connection between program looping and fixpoints was already drawn in this
early literature.
To the best of our knowledge, however, no exact $\mu$-calculus or automata
characterisations of \LPDL has previously been proposed.
Streett established in~\cite{Str85} polynomial-time reductions between the
satisfiability problems of $\mu$-calculus and \DPDL, and between the
satisfiability problems of the alternation-free $\mu$-calculus and \LPDL.
These reductions, however, are not model-preserving translations and, therefore,
do not imply the characterisation results established here.

In this first part, we settle the expressiveness status of such extensions of
\PDL, identifying the corresponding fragments of monadic second-order logic, of
the $\mu$-calculus and, where it is unknown, the class of tree automata.
The analysis of \LPDL (central column in Figure~\ref{fig:logical_map_enhanced}),
however, provides the first major group of new results.
A direct translation of the $\Loop$ operator into the modal
$\mu$-calculus combines a greatest fixpoint, used to search for an infinite
computation, with the least fixpoints generated by the Kleene stars occurring
inside programs.
While the resulting formula appears to require genuine fixpoint alternations, we
show that such alternations can always be eliminated.
We then identify the precise fragment of the alternation-free $\mu$-calculus
(\AFLmu), namely \Lmulpdl, that characterises \LPDL.
The least-fixpoint component of \Lmulpdl retains the auxiliary grammar of the
\Lmu fragment equivalent to \PDL: recursive variables occur under existential
modalities and in at most one conjunct.
The $\Loop$ operator adds a parallel greatest-fixpoint
component with the dual syntactic constraints: recursive variables occur under
universal modalities and in at most one disjunct.
In particular, the least- and greatest-fixpoint components can be nested only
through sentences, so their variables cannot depend on one another.
This separation explains why \Lmulpdl remains alternation-free, while being a
proper fragment of \AFLmu.
The syntactic constraints of \Lmulpdl also suggest a corresponding natural tree
automata model, namely the alternating \emph{hesitant weak tree automata}
(\HWT), whose weak components satisfy the same existential or universal
transition restrictions as the corresponding components of classical hesitant
parity tree automata (\HPT)~\cite{KVW00}.
The latter characterise \MCL~\cite{BBMP24} and hence, by our equivalence, also
\DPDL.
The class {\HWT} does not correspond to the standard alternating weak tree
automata (\AWT), which capture \WMSO.
The relevant hierarchy is, instead, $\HTApm < \HWT < \HPT$, where \HTApm denotes
the polarised subclass of \HWT, corresponding to \PDL and
\WMCL~\cite{CV14,Car15}.

\subparagraph*{Definability over \WoT Languages.}

In the second part, we deal with definability problems for \WoT languages.
Every such language is definable in \MCL: a universal quantifier over chains ensures that every
branch satisfies the $\omega$-regular condition.
The central interesting question we consider is which \WoT languages fall into
weaker formalisms.


The Manna-Pnueli hierarchy organises infinite-word languages according to how
they can be constructed from languages of finite prefixes~\cite{MP89}.
In particular, a recurrence language consists of all infinite words having
infinitely many prefixes in some fixed language of finite words.
For $\omega$-regular languages, the recurrence class coincides with
recognisability by deterministic B\"uchi word automata (\DBW).
Earlier transfer results connect this class with the tree formalisms considered
here.
More precisely, an $\omega$-regular language $L$ is recognised by a
deterministic B\"uchi word automaton (\DBW) precisely when its corresponding
universal lifting $\triangle[L]$ is recognised by an \AWT~\cite{KSV06}, or,
equivalently, is definable in \WMSO~\cite{KV05}.

Our characterisation of \LPDL in terms of \HWT automata shows that the same word
condition controls \LPDL definability.
Indeed, from a \DBW for $L$ we shall construct a universal weak word automaton
with an accepting and a rejecting copy and then lift it to an \HWT for
$\triangle[L]$.
Conversely, every \HWT is in particular an \AWT, so the reverse implication
follows from the transfer result of Kupferman, Safra, and Vardi~\cite{KSV06}.
We thus obtain the following four equivalent descriptions:
\begin{enumerate}
\item
  $L$ belongs to the recurrence class of the Manna-Pnueli hierarchy;
\item
  $L$ is recognised by a \DBW;
\item
  $\triangle[L]$ is definable in \LPDL, equivalently, recognised by an \HWT;
\item
  $\triangle[L]$ is definable in \WMSO, equivalently, recognised by an \AWT.
\end{enumerate}
Since every \WoT language is \MCL-definable, this equivalence yields our
central semantic characterisation.

\begin{restatable*}[name=]{theorem}{mclwmso}
\label{thm:mclcapwmso}
  Over \WoT languages, \LPDL is as expressive as \WMSO, namely, $\LPDL \cap \WoT
  = \WMSO \cap \WoT$.
\end{restatable*}

The recurrence criterion is also effective: given a regular tree language, one
can decide whether it is a \WoT language and, if this is the case, extract its
underlying word language~\cite{Boj08}.
Recognisability of an $\omega$-regular word language by a \DBW is also
decidable~\cite{KV05}.
Since both \MSO and \MCL sentences can be translated effectively into parity
tree automata, this gives the two promised-input variants of the definability
problem.

\begin{restatable*}[name=]{theorem}{msotolpdl}
\label{thm:msotolpdl}
It is decidable whether a given \WoT language is definable in \LPDL.
\end{restatable*}

The connection between \LPDL characterisation in terms of automata and monadic
second order logic, on the one hand, and the decidability of the corresponding
membership problem, on the other, suggests that a similar analysis can be
carried out for weaker fragments.
Specifically, we prove the decidability of the membership problems of regular
\WoT languages in \WMCL and \FO.

\begin{restatable*}[name=]{theorem}{fodecid}
\label{thm:fodeci}
It is decidable whether a given \WoT language is definable in \WMCL,
and, similarly, whether it is definable in \FO.
\end{restatable*}

These results complement existing procedures for other restricted automata
inputs, including B\"uchi, co-B\"uchi, and deterministic parity tree
automata~\cite{CKLV13}.



\section{Preliminaries}\label{sct:prl}

We briefly recall some tree logics and word automata that will be considered throughout the paper, with the main purpose of fixing notation.

\subparagraph{Trees.}
Unless otherwise stated, we work with unordered, leafless binary trees. In other words, a tree
is a connected directed graph with nodes of indegree at most one, but outdegree
exactly two. We use binary trees rather than unranked trees, where nodes may have an arbitrary finite number of children,
in order to keep a direct correspondence between dynamic and monadic logics.
As a matter of fact, on unranked trees, temporal logics correspond only to bisimulation-invariant fragments
of monadic logics, unless extended with counting operators (see, e.g., \cite{MR03}).
Restricting the branching degree allows us to bypass these technicalities, though it is understood
that our results readily extend to the unranked case. Given a tree $t$, we denote by $Dom(t)$ its set of nodes. A $\Sigma$-tree is a tree labeled by an alphabet $\Sigma$. A tree language $T$ over $\Sigma$ is a set of $\Sigma$-trees.

\subparagraph{Monadic logics.}
We introduce \emph{monadic second-order logic} (\MSO) on trees.
Fix a finite set $\AP$ of atomic propositions.
MSO formulae are defined by the grammar
\[
\varphi ~::=~
  x = y
  ~\bigm|~
  x \le y
  ~\bigm|~
  x \in X
  ~\bigm|~
  a(x)
  ~\bigm|~
  \neg \varphi
  ~\bigm|~
  \varphi \lor \varphi
  ~\bigm|~
  \exists x. ~ \varphi
  ~\bigm|~
  \exists X. ~ \varphi
\]
where $a\in\AP$ and
$x,y$ (resp.,~$X$) are first-order (resp., monadic) variables.
First-order variables are interpreted as single nodes of a $\Sigma$-tree, with $\Sigma = 2^{\AP}$, while monadic
variables are interpreted as sets of nodes.
The atom $x \le y$ states that the node assigned to $y$ is a descendant of the node assigned to $x$;
the atom $x \in X$ states that the node assigned to $x$ belongs to the set assigned to $X$;
and $a(x)$ states that the node assigned to $x$ carries the proposition $a$, that is,
$a$ belongs to its label.
The rest of the semantics is standard. We think of $\varphi_1\land\varphi_2$ (resp., $\forall x. \varphi$, etc.)
as a shorthand for $\neg(\neg\varphi_1\lor\neg\varphi_2)$ (resp., $\neg\exists x. \neg\varphi$, etc.).

Evaluating a sentence requires only a $\Sigma$-tree, since there are no free variables to interpret. Accordingly, for a $\Sigma$-tree $t$, we write $t \models \varphi$ to mean that $t$ satisfies the sentence $\varphi$.
A tree language $T$ is \emph{\MSO-definable} if there is a sentence $\varphi$
such that $T = \{ t \mid t \models \varphi \}$.
Due to the correspondence between \MSO and several classes of automata on $\Sigma$-trees
and due to the closure properties satisfied by these classes \cite{Rab69,Mos84,Tho97},
\MSO-definable tree languages are also often called \emph{$\omega$-regular}.

Finally, we recall the following fragments of \MSO:
\begin{itemize}
    \item \emph{Weak Monadic Second-Order logic} (\WMSO) is the fragment in which
          monadic variables can only be assigned \emph{finite sets} of nodes of a tree.
    \item \emph{Monadic Chain Logic} (\MCL) is the \MSO fragment in which monadic second-order variables can range only over sets where any two elements are related via the partial prefix order of a tree. We call these sets \emph{chains}. \emph{Weak Monadic Chain Logic} (\WMCL) is \MCL in which monadic second-order variables can range only over \emph{finite chains}.
    \item \emph{Monadic Path Logic} (\MPL) and \emph{Weak \MPL} (\WMPL) are the fragments in which
          monadic variables can only be assigned to, respectively, \emph{paths} and \emph{finite paths}.
    \item \emph{First-Order logic} (\FO) is the fragment in which monadic variables are disallowed.
\end{itemize}

\subparagraph*{\PDL.}
\emph{Propositional Dynamic Logic} (\PDL) \cite{FL79} is the logic generated by the grammar
\begin{align*}
\varphi ~::= &~
  a \mid \neg\varphi \mid \varphi \lor \varphi \mid
  \langle \rho \rangle\varphi
\\
  \rho ~::= &~
  \bullet \mid \varphi? \mid \rho + \rho \mid \rho \rho \mid
\rho^*
\end{align*}
where $a$ ranges over a set $\AP$ of atomic propositions.
Expressions generated by $\varphi$ are called \emph{\PDL formulae}, while expressions generated by
$\rho$ are called \emph{\PDL programs}, and programs of the form $\varphi?$ are called \emph{tests}. 
\PDL formulae are interpreted over
\emph{pointed $\Sigma$-trees}, i.e., pairs $(t,u)$ consisting of a $\Sigma$-tree $t$,
with $\Sigma = 2^{\AP}$, and a distinguished node $u\in\Dom(t)$.
The satisfaction relation $\models$ between pointed $\Sigma$-trees and \PDL formulae is standard, with only one non-trivial rule:
\begin{itemize}
    \item $(t,u) \models \langle \rho \rangle \varphi$ iff there is $u'$ such that $(t, u') \models \varphi$ and $(u, u') \in \mathcal{R}(\rho, t)$;
\end{itemize}
where $\mathcal{R}(\rho, t)$ is a binary relation on nodes of $t$ defined inductively on the program $\rho$:
\begin{itemize}
    \item $\mathcal{R}(\bullet, t) = \{(u, u') \mid$ $u'$ is a child of $u$\}; \quad \lipicsitem $\mathcal{R}(\varphi?, t) = \{(u, u) \mid (t, u) \models \varphi \}$;
    \item $\mathcal{R}(\rho_1 + \rho_2, t) = \mathcal{R}(\rho_1, t) \cup \mathcal{R}(\rho_2, t)$;
    \item $\mathcal{R}(\rho_1 \rho_2, t) = \{ (u, u') \mid \exists u''. ~
                                              (u, u'') \in \mathcal{R}(\rho_1, t) \land
                                              (u'',u') \in \mathcal{R}(\rho_2, t) \}$;
    \item $\mathcal{R}(\rho^*, t) \!=\! \{(u,u') \!\mid\! \exists n\ge 0\exists u_0,u_1,\dots,u_n. ~ u_0\!=\!u \land u_n\!=\!u' \land \forall 0\!\le\! i\!<\!n. ~
                                      (u_i,u_{i+1}) \in \mathcal{R}(\rho, t) \}$.
\end{itemize}
When we write $t \models \varphi$, without a distinguished node $u$, we mean that $\varphi$ is true at the root of $t$ and we call $t$ a \emph{model} of $\varphi$. A tree language $T$ is \emph{\PDL-definable} if $T =\{t \mid t \models \varphi\}$ for
some \PDL formula $\varphi$.

\subparagraph{The modal $\mu$-calculus.} We also recall the \emph{modal $\mu$-calculus} (\Lmu) \cite{Koz83}.
This is generated by the following grammar, given a set $\AP$ of atomic propositions and a set $\Var$ of variables:
%
\[
\varphi ~::= ~
  a \mid X \mid \neg \varphi \mid
  \varphi \lor \varphi \mid \Diamond \varphi \mid
  \mu X. \varphi
\]
%
where $a \in AP$ and $X \in \Var$. 
Intuitively, this is a modal logic extended with a \emph{least fixpoint operator} $\mu$. To guarantee the existence of fixpoints, we require that (1) for every formula $\mu X. \varphi$, the variable $X$ occurs only positively inside $\varphi$, and (2) any new binding introduces a fresh variable. 
If a variable occurrence is within the scope of a fixpoint operator, it is said to be \emph{bound}, otherwise it is \emph{free}.
%
%
%
%
%
An \Lmu formula $\varphi$ is interpreted over a pointed $\Sigma$-tree $(t,u)$, with $\Sigma = 2^{\AP}$, extended with an \emph{assignment} $\eta: \Var \rightarrow 2^{\Dom(t)}$
that associates a set of nodes in $t$ with each variable:
\begin{itemize}
    \item $(t,u), \eta \models X$ iff $u \in \eta(X)$;
    \item $(t,u), \eta \models \Diamond \varphi$ iff there is a child $u'$ of $u$ such that $(t,u'), \eta \models \varphi$;
    \item $(t,u),\eta \models \mu X. \varphi$ iff $u \in \bigcap \{ S \subseteq Dom(t) \mid F_X^\varphi(S) \subseteq S \}$, 
where $F_X^\varphi(S) = \{u' \in Dom(t) \mid (t, u'), \eta[X \leftarrow S] \models \varphi\}$
and $\eta[X \leftarrow S]$ is the assignment that maps $X$ to $S$ and leaves unchanged the sets
for the other variables.
\end{itemize}
%
%
We often use $\Box\varphi$ as an abbreviation for $\neg\Diamond\neg\varphi$.
%
%
The dual of the least fixpoint operator $\mu$ is the \emph{greatest fixpoint
  operator} $\nu$. It is definable as expected in terms of operators $\neg$ and
$\mu$, but 
we give its semantics explicitly:
\begin{itemize}
\item $(t,u), \eta \models \nu X. \varphi$ iff $u \in \bigcup \{ S \subseteq
  Dom(t) \mid S \subseteq F_X^\varphi(S) \}$.
\end{itemize}
A \emph{sentence} is a formula without free variables.
Given a sentence $\varphi$, we write $t \models \varphi$ if $(t,u), \eta\models \varphi$, where $u$ is the root of $t$ and $\eta$ is the empty assignment. As usual, a tree language $T$ is \emph{\Lmu-definable} if $T = \{t \mid t \models \varphi\}$
for some \Lmu sentence $\varphi$.

Consider any path in the syntax tree of an \Lmu formula in negation normal form that starts at a fixpoint operator and ends at an occurrence of its variable $X$. The \emph{alternation depth} of the formula is the maximum length of an alternating sequence of $\mu$ and $\nu$ operators found along any such path. The \emph{alternation-free} modal $\mu$-calculus (\AFLmu) is the set of formulae that, in negation normal form, have alternation depth at most one, meaning that no path from a fixed-point operator to its variable passes through an operator of the opposite type.

\subparagraph{Word automata.}
A \emph{word} over $\Sigma$ is an infinite sequence $\sigma_1 \sigma_2 \dots$ of letters from $\Sigma$.
A \emph{word language} is a set of words over the same alphabet. We assume the reader to be familiar with
the theory of $\omega$-regular word languages \cite{Buc62}.

A word automaton is a tuple $\mathcal{A} = \langle Q, \Sigma, \delta, q_I, F \rangle$, where
$Q$ is a finite set of states,
$\Sigma$ is the alphabet,
$q_I \in Q$ is the initial state, and
$F \subseteq Q$ is the set of final states.
The transition function is of type $\delta: Q \times\Sigma\to Q$ for a deterministic automaton, and
$\delta: Q\times\Sigma\to 2^Q$ for a non-deterministic one.
Thus, a non-deterministic transition may admit several successor states for the same source state and input letter. 
This branching can be interpreted either existentially (i.e., the input is accepted if some initial run on it is accepting) or universally (i.e., the input is accepted if every initial run on it is accepting).
We use three-letter acronyms for automaton classes. The first letter specifies the branching mode: deterministic (D), existential non-deterministic (N), or universal non-deterministic (U). For tree automata, introduced later, we will also consider a fourth type of transition function that can be interpreted as an alternation of existential and universal choices; in this case we will use A as the first letter of the acronym.
The second letter specifies the acceptance condition: Büchi (B), co-Büchi (C), or weak (W), where \emph{weak} means that every strongly connected component is either contained in or disjoint from $F$. The third letter is W, for words, distinguishing these automata from the tree automata introduced later. 
For example, $\UCW$ denotes universal co-B\"uchi word automata.
We denote by $\Lang(\mathcal{A})$ the language recognized by the automaton $\mathcal{A}$.

\section{Loop \PDL and \texorpdfstring{\DPDL}{DeltaPDL}}
\label{sct:lpdl}

\emph{Loop \PDL} (\LPDL), introduced in 1978~\cite{HP78},
extends \PDL with the ability to express the possibility 
for a program to diverge by looping inside a sub-expression,
a property that is not expressible in classical \PDL.
Streett's \emph{\DPDL}, introduced in the 
early 1980s~\cite{Str82}, also captures the existence of infinite
computations, but through an operator that asserts the existence
of an infinite sequence of successive terminating executions of a 
given program.
%
%
Following~\cite{HS82}, we recall the syntax and
semantics of \DPDL and \LPDL, in this precise order, and investigate
their expressive power, particularly in relation to fragments
of \MSO and \Lmu.

\subparagraph{\DPDL.} 
Formulae of \DPDL are generated by the grammar below, where $a \in AP$ as usual:
\begin{align*}
\varphi ~::= &~
  a \mid \neg \varphi \mid \varphi \lor \varphi \mid  
  \langle \rho \rangle\varphi \mid \Delta(\rho)
\\
  \rho ~::= &~
  \bullet \mid \varphi? \mid \rho + \rho \mid \rho \rho \mid
\rho^*
\end{align*}
The semantics of \DPDL coincides with that of classical \PDL. 
The $\Delta$ operator is interpreted over pointed trees as an infinite repetition of programs:
    $(t,u) \models \Delta(\rho)$ iff there is an infinite sequence of nodes $u_0, u_1, \dots$ in $t$ such that $u_0 = u$ and for every $i \ge 0$, $(u_i,u_{i+1}) \in \mathcal{R}(\rho, t)$.

\DPDL can express \emph{complex} properties of infinite paths, where complex here means that the properties cannot be expressed in \WMSO, or even in the modal $\mu$-calculus without genuine fixpoint alternation. 
Conversely, there are properties expressible in \WMSO but not in \DPDL, so the two logics are actually incomparable:

\begin{example} \label{exm:lpdl<dpdl}
In \mbox{\cite{Rab70}}, Rabin proved that the tree language ``on every path, there are finitely many occurrences of $a$'' is not definable in \WMSO. On the other hand, the language can be expressed by the \DPDL formula
\[
\underbrace{\neg \vphantom{\Delta(\bullet^*a?\bullet)}}_{\text{there is no}} \; \underbrace{\Delta(\bullet^*a?\bullet)}_{\text{path with infinitely many } a\text{-nodes}}
\]
Conversely, the tree language ``there is a finite, even number of $a$'s'' is definable in \WMSO, but not in \DPDL. 
The non-definability argument for \DPDL can be obtained from \cite[Theorem 3.1]{Tho87}, which shows that the same 
language cannot be expressed in \MCL, combined with the equivalence between \DPDL and \MCL, that will be established  in \cref{thm:dpdl=mcl}.
\end{example}

\subparagraph{Loop \PDL.} 
Formulae of \LPDL are generated by the following syntax, where $a \in AP$:
\begin{align*}
\varphi ~::= &~
  a \mid \neg \varphi \mid \varphi \lor \varphi \mid  
  \langle \rho \rangle\varphi \mid \Loop(\rho)
\\
  \rho ~::= &~
  \bullet \mid \varphi? \mid \rho + \rho \mid \rho \rho \mid
\rho^*
\end{align*}
For convenience, we define the semantics of $\Loop(\rho)$ inductively using $\Delta(\rho)$ as an abbreviation for the corresponding semantic condition, although $\Delta(\rho)$ is not itself a formula of \LPDL:
\begin{itemize}
    \item $(t,u) \not\models \Loop(\bullet)$; 
    \item $(t,u) \not\models \Loop(\varphi?)$;
    \item $(t,u) \models \Loop(\rho_1 + \rho_2)$ iff $(t,u) \models \Loop(\rho_1)$ or $(t,u) \models \Loop(\rho_2)$;
    \item $(t,u) \models \Loop(\rho_1\rho_2)$ iff $(t,u) \models \Loop(\rho_1)$ or $(t,u)\models \langle \rho_1\rangle \Loop(\rho_2)$;
    \item $(t,u) \models \Loop(\rho^*)$ iff $(t,u) \models \langle\rho^*\rangle \Loop(\rho)$ or $(t,u) \models \Delta(\rho)$.
\end{itemize}



Intuitively, the operator $\Loop(\rho)$ expresses that the program $\rho$ admits
a \emph{non-terminating} execution from the current node; more precisely, it
asks for an infinite computation where a subprogram $\pi^*$ of $\rho$ loops
forever due to infinitely many repetition of $\pi$.
Said differently, it asks for a path such that every finite prefix, despite not
being compatible with $\rho$, can be extended to a terminating execution
compatible with it.
This should be contrasted with $\Delta(\rho)$, which requires an infinite
sequence of \emph{completed} executions of $\rho$, each starting where the
previous one ended. Thus, for instance, $\Loop(\bullet)$ is always false, since
a single atomic step necessarily terminates, whereas $\Delta(\bullet)$ holds
whenever there is an infinite path.
For an iterated program $\rho^*$, non-termination induced by $\Loop(\rho^*)$ can
arise in two ways: either some execution of $\rho$ already fails to terminate,
or $\rho$ is executed infinitely many times in succession and each iteration of
$\rho$ terminates, which is exactly the condition expressed by $\Delta(\rho)$.

\begin{example} \label{exm:pdl<lpdl}
Consider the tree language ``every path eventually visits a node labeled $a$''.
On the one hand, in \cite[Introduction]{ABL21} it is stated that this language is not definable in \PDL. The language is however definable in \LPDL:    
\[
\underbrace{\neg \vphantom{\Loop((b?\bullet)^*)}}_{\text{there is no}} \; \underbrace{\Loop(((\neg a)?\bullet)^*)}_{\text{infinite path avoiding letter } a}
\]
We provide a step-by-step explanation showing that $\Loop(((\neg a)?\bullet)^*)$ captures precisely those infinite paths containing exclusively nodes not labeled by $a$.
If $(t,u) \models \Loop(((\neg a)?\bullet)^*)$, then either (i) $(t,u) \models \langle((\neg a)?\bullet)^*\rangle \Loop((\neg a)?\bullet)$ or (ii) $(t,u) \models \Delta((\neg a)?\bullet)$.
We argue that in fact case (i) cannot happen.
If case (i) held, then there would exist a descendant $u'$ of $u$ such that $(t,u') \models \Loop((\neg a)?\bullet)$.
However, since the $\Loop$ of a test or a single step evaluates to $\bot$, the formula $\Loop((\neg a)?\bullet)$ is unsatisfiable.
This leaves only case (ii) to be considered, which implies $(t,u) \models \Delta((\neg a)?\bullet)$.
The meaning of this formula is that there is an infinite path starting at $u$ along which $a$ never occurs.
The converse implication is also easily verified.
\end{example}

\subparagraph{Expressive power of \PDL, Loop \PDL, and \DPDL.} 

We analyse the expressive power of \PDL and its extensions. We begin by 
recalling the following result, which was originally proved in \cite[Theorems 2 and 4]{HS82}
and shows that \PDL, \LPDL, and \DPDL form a strict hierarchy of expressive power. 
The separating languages are those from \cref{exm:lpdl<dpdl,exm:pdl<lpdl}.

\begin{proposition}[{\cite[Theorems 2 and 4]{HS82}}]\label{prp:pdl<lpdl<dpdl}
\PDL is strictly less expressive than \LPDL, and \LPDL is strictly less expressive than \DPDL. 
\end{proposition}





We refine our understanding of these logics 
by characterizing them as fragments of \MSO (notably those restricting quantification 
to chains or to finite sets) or as fragments of the modal $\mu$-calculus \Lmu.

We start with plain \PDL.
In \cite[Theorem 1]{Car15} it was shown that \PDL is as expressive as \WMCL over
full binary trees.
Moreover, \cite[Theorem 3.6]{CV14} isolates a syntactic fragment of \Lmu, denoted \Lmupdl  
and defined just below, that is shown to be as expressive as \PDL:

\begin{definition} \label{def:mupdl}
Formulae of \Lmupdl are generated by the following 
grammar:
\begin{align*}
\highlight{\varphi} &::=\;
  a
  \;\bigm|\;
  \neg \highlight{\varphi}
  \;\bigm|\;
  \highlight{\varphi} \lor \highlight{\varphi}
  \;\bigm|\;
  \Diamond \highlight{\varphi}
   \;\bigm|\;
  \mu X. \psi_{\{X\}}
\\
\psi_V &::=\;
  X
  \;\bigm|\;
  \highlight{\varphi}
  \;\bigm|\;
  \psi_V \lor \psi_V
  \;\bigm|\;
  \psi_V \land \highlight{\varphi}
  \;\bigm|\;
  \Diamond \psi_V
   \;\bigm|\;
  \mu Y. \psi_{V\cup\{Y\}}
\end{align*}
where $a \in \AP$, $X,Y \in \Var$, $V$ is a finite set of variables 
parameterizing the non-terminal $\psi_V$,
and the production $\psi_V ::= X$ is allowed only when $X\in V$.
To ease readability, we highlight in bold occurrences of the non-terminal $\varphi$: 
note that it occurs also in some rules for $\psi_V$.
\end{definition}

Note that the grammar restricts how fixpoint variables can occur under modalities: 
a variable bound by a least fixpoint may occur under existential modalities $\diamond$, 
but never under a universal modality $\Box$. Dually, greatest fixpoints may interact only with universal modalities. 

\medskip
Next, we turn to \DPDL and show that it is expressively equivalent to \MCL. 
This is a low-hanging fruit: the translation from \DPDL to \MCL is by 
a straightforward induction, while the converse uses a combination of results 
from \cite{HT87,Dam94}, moving from \MCL to an extension of the logic \CTLs, 
and finally to \DPDL (details in the appendix).

\begin{theorem}[name=,restate=dpdlmcl]
\label{thm:dpdl=mcl}
  Over infinite full binary trees, \DPDL and \MCL are effectively
  equiexpressive.
\end{theorem}


We now characterize \DPDL as a fragment of \Lmu, denoted \Lmudpdl and defined below.


\begin{definition} \label{def:mudpdl}
Formulae of \Lmudpdl are generated by the following 
grammar:
\begin{align*}
\highlight{\varphi} &::=\;
  a
  \;\bigm|\;
  \neg \highlight{\varphi}
  \;\bigm|\;
  \highlight{\varphi} \lor \highlight{\varphi}
  \;\bigm|\;
  \Diamond \highlight{\varphi}
   \;\bigm|\;
  \mu X. \psi_{\{X\}}
  \;\bigm|\;
  \mu X. \chi_{\{X\}}
\\
\psi_V &::=\;
  X
  \;\bigm|\;
  \highlight{\varphi}
  \;\bigm|\;
  \psi_V \lor \psi_V
  \;\bigm|\;
  \psi_V \land \highlight{\varphi}
  \;\bigm|\;
  \Diamond \psi_V
   \;\bigm|\;
  \mu Y. \psi_{V\cup\{Y\}}
  \\
\chi_V &::=\;
  X
  \;\bigm|\;
  \highlight{\varphi}
  \;\bigm|\;
  \chi_V \lor \highlight{\varphi}
  \;\bigm|\;
  \chi_V \land \chi_V
  \;\bigm|\;
  \square \chi_V
   \;\bigm|\;
  \nu Y. \chi_{V\cup\{Y\}}
\end{align*}
where $a \in \AP$, $X,Y \in \Var$, $V$ is a finite set of variables 
parameterizing the non-terminals $\psi_V$ and $\chi_V$,
and the productions $\psi_V ::= X$ and $\chi_V ::= X$
are allowed only when $X\in V$.
\end{definition}


The two auxiliary non-terminals impose dual forms of branching on the variables tracked by $V$. 
In $\psi_V$, a conjunction may contain such variables in only one conjunct, while a disjunction may contain them in both. 
Combined with the exclusive use of $\Diamond$, this yields an existential path-like behaviour: 
satisfying the formula requires following suitable successor choices, without simultaneously imposing 
variable-dependent requirements on different branches. 
Dually, in $\chi_V$, conjunction may combine several variable-dependent requirements, whereas disjunction may contain them in only one disjunct. 
Together with the exclusive use of $\square$, this yields a universal branching behaviour, 
where obligations have to be satisfied simultaneously across different successors. In fact, $\psi_V$ is precisely the auxiliary non-terminal already used in \Lmupdl, 
reflecting the existential finite-chain quantification available in \PDL. 
The genuinely new ingredients in \Lmudpdl are the ability to alternate between least and greatest fixpoints and its support for universal branching behaviour following a least fixpoint operator (as well as its dual). These new abilities are made possible because, following a least fixpoint $\mu$, the syntax allows transitions not only into $\psi_V$, but also into its dual grammar, $\chi_V$.
For instance, the language from \cref{exm:pdl<lpdl}, ``every path eventually visits a node labelled $a$'', 
is not definable in \PDL or \Lmupdl, but is expressed by the \Lmudpdl formula $\mu X.(\square X \lor a)$.


Crucially, the above grammar generates formulae of alternation-depth at most two, and this bound is tight. 
For example, the tree language of \cref{exm:lpdl<dpdl}, i.e.~``on every path, there are finitely many occurrences of $a$'', 
is defined by the \Lmudpdl formula $\mu X. \nu Y. (\square X \lor \neg a) \land \square Y$, which has alternation-depth two.
%
%
This need for alternation should not come as a surprise, again by contrasting with 
the fragment \Lmupdl that characterizes \PDL. 
On the one hand, \Lmupdl is contained in \AFLmu (the alternation-free $\mu$-calculus).
On the other hand, we have already seen that \DPDL is equivalent to \MCL.
Moreover, \MCL is incomparable with \WMSO \cite[Theorem~3.1]{Tho87}, 
while \WMSO is expressively equivalent to \AFLmu \cite{AN92}. 
Hence, no alternation-free fragment of \Lmu can capture the expressive power of \DPDL.

\begin{theorem}[name=,restate=mudpdl]
\label{thm:mudpdl=dpdl}
  Over infinite full binary trees, \DPDL and \Lmudpdl are effectively
  equiexpressive.
\end{theorem}

\begin{proof}[Proof sketch]
    The argument leverages the equivalence between \DPDL and \MCL (\cref{thm:dpdl=mcl}), alongside the known equivalence between \MCL and the class of \emph{hesitant parity automata} (\HPT) \cite{BBMP24}. We show that we can translate \Lmudpdl into \HPT, in a rather standard way, while the converse translation, from \HPT to \Lmudpdl, is obtained employing as a technical tool the \emph{linearisation} of components \cite{BBMP24}. The full proof is in the appendix. 
\end{proof}

\medskip
Characterising the expressiveness of \LPDL is more delicate.
Within \MSO, we leave its exact expressive power open, proving only that \LPDL translates into \WMSO (\cref{cor:lpdlinwmso} below).
We give two reasons why this is somewhat surprising.
First, any naive translation of \LPDL into \MSO already uses
quantifications over sets (in fact chains) of unrestricted cardinality,
so obtaining a translation of \LPDL into \WMSO requires a more subtle construction---specifically, an intermediate translation into $\AFLmu$. 
Second, recall that \LPDL is strictly more expressive than \PDL, characterized by \WMCL, 
and strictly less expressive than \DPDL, characterized by \MCL. 
%
%
Hence \WMCL is strictly less expressive than $\WMSO \cap \MCL$, with the
expressive power of \LPDL lying in between these two classes of languages.
To our knowledge, no other logic is known to occupy this intermediate position.

We actually conjecture that \LPDL is expressively equivalent to $\WMSO \cap \MCL$. 
In \cref{sct:lpdldecidable} (\cref{thm:mclcapwmso}), we partially confirm this
conjecture for the restricted class of words-on-trees (\WoT) languages.

\begin{conjecture}[name=,restate=licscon]
\label{con:lics}
  Over the class of $\omega$-regular tree languages, $\LPDL = \WMSO \cap \MCL$.
\end{conjecture}

Most importantly, we are able to establish a characterisation of \LPDL within \Lmu,
which is presented at the end of the section (\cref{thm:mulpdl=lpdl}).
Before proving it, we show that even translating \LPDL into \AFLmu---without yet seeking a characterisation---is already quite difficult. We do so by examining a natural but inadequate attempt and then presenting the correct construction. 
Finally, we extract from this translation the precise fragment of \Lmu (in fact, of \AFLmu) that matches \LPDL.




\subparagraph{The naive translation of \LPDL into \AFLmu fails.} 
We first show that a natural translation of \LPDL into \Lmu may fall outside the alternation-free fragment of \Lmu, and hence outside \WMSO.
Consider the \LPDL formula $\Loop(((a?\bullet)^*b?\bullet)^*)$. 
We unpack its semantics by recalling that evaluating a $\Loop$ operation over a Kleene star yields two possibilities: 
either some finite iteration diverges, or the iterated program is executed infinitely often.
Thus, semantically, the formula corresponds to
\[
        \langle ((a?\bullet)^*b?\bullet)^*\rangle \Loop((a?\bullet)^*b?\bullet)
    \qquad\lor\qquad
        \Delta((a?\bullet)^*b?\bullet) \vphantom{\langle ((a?\bullet)^*b?\bullet)^*\rangle}
\]
(note that this expression is neither an \LPDL nor a \DPDL formula; we use it only as a concise representation of the semantics). 
The first disjunct describes divergence during one execution of $(a?\bullet)^*b?\bullet$. 
Since divergence can occur only inside the $(a?\bullet)^*$ component, it simplifies to
$\langle ((a?\bullet)^*b?\bullet)^*\rangle \: \Loop((a?\bullet)^*)$. 
Hence the semantics of $\Loop(((a?\bullet)^*b?\bullet)^*)$ can be represented as
\[
\begin{array}{c@{\qquad}c@{\qquad}c}
\underbrace{\langle ((a?\bullet)^*b?\bullet)^*\rangle \:
\Loop((a?\bullet)^*)}_{\text{inner divergence}}
&
~~\lor
&
\underbrace{\Delta((a?\bullet)^*b?\bullet)}_{\text{outer divergence}}
\\[4ex]
\vcenter
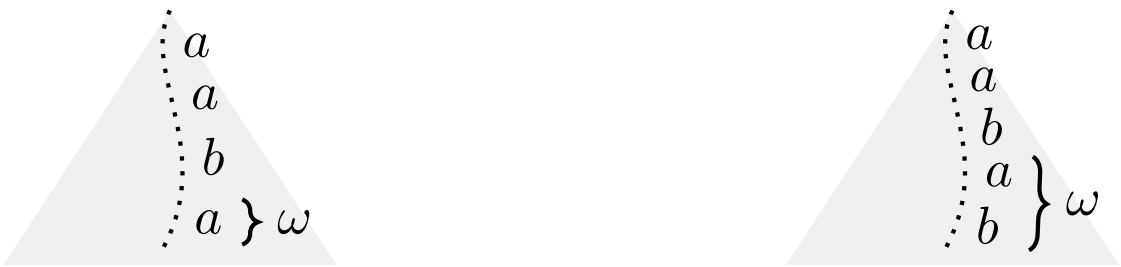
{\hbox{
\begin{tikzpicture}[scale=0.58]
\fill[gray!12]
(0,0) -- (-1.9,-2.9) -- (1.9,-2.9) -- cycle;

\draw[thick,dotted]
    (0,0)
    .. controls (-0.35,-0.7) and (0.55,-1.6) .. (-0.1,-2.75)
    node[pos=0.18,right] {$a$}
    node[pos=0.42,right] {$a$}
    node[pos=0.66,right] {$b$}
    node[pos=0.90,right] (LoopA) {$a$};

\draw[decorate, decoration={brace, amplitude=3pt}, thick]
    ([yshift=-0.1cm]LoopA.north east) --
    ([yshift=0.1cm]LoopA.south east)
    node[midway,right=0.10cm] {$\omega$};

\end{tikzpicture}
}}
&
&
\vcenter{\hbox{
\begin{tikzpicture}[scale=0.58]
\fill[gray!12]
(0,0) -- (-1.9,-2.9) -- (1.9,-2.9) -- cycle;

\draw[thick,dotted]
    (0,0)
    .. controls (-0.35,-0.7) and (0.55,-1.6) .. (-0.1,-2.75)
    node[pos=0.14,right] {$a$}
    node[pos=0.34,right] {$a$}
    node[pos=0.54,right] {$b$}
    node[pos=0.73,right] (LoopStart) {$a$}
    node[pos=0.91,right] (LoopEnd) {$b$};

\draw[decorate, decoration={brace, amplitude=3pt}, thick]
    ([yshift=-0.15cm]LoopStart.north east) --
    ([yshift=0.15cm,xshift=0.12cm]LoopEnd.south east)
    node[midway,right=0.10cm] {$\omega$};

\end{tikzpicture}
}}
\end{array}
\]
The two trees above are examples realizing the respective disjuncts.

It is now natural to translate the two disjuncts separately into \Lmu. 
%
%
For the first disjunct, $\Loop((a?\bullet)^*)$ translates to $\nu X.(a\land\Diamond X)$; 
applying the standard \PDL translation \cite[Section~4.1]{EL86} yields
$
                    \mu Y. \big( (\nu X. a \land \Diamond X) \lor \mu Z. (b \land \Diamond Y) \lor (a \land \Diamond Z)\big)
$,
which is alternation-free.
%
%
The second disjunct is more problematic, as the standard translation \cite{EL86} of
$\Delta((a?\bullet)^*b?\bullet)$ gives
$
        \nu U. \mu W. (b \land \Diamond U) \lor (a \land \Diamond W)
$,
which contains a genuine alternation between greatest and least fixpoints. 
Hence, the naive (i.e.,~compositional) translation of the original \LPDL formula falls outside \AFLmu.

%
%
Semantically, however, the disjunction expresses a much simpler property: 
there is an infinite path whose nodes are all labelled by $a$ or $b$. 
It is therefore equivalent to the alternation-free formula
\[
    \nu X.\bigl((a\land\Diamond X)\lor(b\land\Diamond X)\bigr).
\]
Below, we draw inspiration from this example to define a general translation of \LPDL into the alternation-free $\mu$-calculus.

\subparagraph{A working translation of \LPDL into \AFLmu.} 
We translate the following syntactic variant%
    \footnote{In fact, this is the original syntax of \LPDL, as introduced in \cite{HP78}.}
of \LPDL into \AFLmu: 
\begin{align*}
\varphi ~::= &~
  a \mid \neg \varphi \mid \varphi \lor \varphi \mid  
  \langle\rho\rangle \varphi \mid \langle\rho\rangle^+ \varphi 
\\
  \rho ~::= &~
  \bullet \mid \varphi? \mid \rho + \rho \mid \rho \rho \mid
\rho^*
\end{align*}
The semantics of expression $\langle \rho \rangle ^+ \varphi$ is the following:
\begin{itemize}
    \item $(t,u) \models \langle \rho \rangle ^+ \varphi$ iff either $(t,u) \models \langle \rho \rangle \varphi$ or $(t,u) \models \Loop(\rho)$.
\end{itemize}
Note there are simple translations between the above syntax of \LPDL and the one adopted at the beginning of the section: 
$\Loop(\rho)$ is equivalent to $\langle\rho\rangle^+ \bot$, where $\bot$ is a shorthand for any unsatisfiable formula (e.g.,~$a \land \neg a$),
and $\langle\rho\rangle^+ \varphi$ is equivalent to $\langle\rho\rangle \varphi \lor \Loop(\rho)$.

\begin{theorem}[name=,restate=lpdlintoaf]
\label{thm:lpdlintoaf}
  For every \LPDL formula $\varphi$, one can effectively construct an equivalent
  \AFLmu formula $f(\varphi)$.
\end{theorem}

\begin{proof}[Proof sketch]
  The full translation, showing that \LPDL properties can be expressed in a fragment of \AFLmu, is in \cref{subsct:lpdlintoaf}.
    The crucial case is $f(\langle \rho^*\rangle^+ \varphi) = \nu X. f(\varphi) \lor f(\langle \rho\rangle^+ X)$. The intuition is that the $\langle \rho^* \rangle^+$ \LPDL modality acts as the standard $\langle \rho^* \rangle$ \PDL modality, the only difference being that the latter defines a least fixpoint, while the former defines a greatest one.
\end{proof}

\begin{corollary}[name=,restate=lpdlinwmso]
\label{cor:lpdlinwmso}
  Over infinite full binary trees, \LPDL is strictly more expressive than \WMCL
  and can be effectively translated into \WMSO.
\end{corollary}

\begin{proof}
    \LPDL is strictly more expressive than \PDL, by \cref{prp:pdl<lpdl<dpdl}. By the equivalence of \PDL and \WMCL \cite[Theorem 1]{Car15}, it follows that \LPDL is strictly more expressive than \WMCL. Moreover, since \WMSO is as expressive as \AFLmu \cite{AN92}, and \LPDL can be translated into the latter, by \cref{thm:lpdlintoaf}, it follows that \LPDL can be translated into \WMSO. 
\end{proof}

\Cref{thm:lpdlintoaf} 
does not identify the exact fragment of \AFLmu that is equivalent to \LPDL. 
We do this below, starting with the definition of a new fragment \Lmulpdl of \Lmu:

\begin{definition} \label{def:mulpdl}
Formulae of \Lmulpdl are generated by the following 
grammar: 
\begin{align*}
\highlight{\varphi} &::=\;
  a
  \;\bigm|\;
  \neg \highlight{\varphi}
  \;\bigm|\;
  \highlight{\varphi} \lor \highlight{\varphi}
  \;\bigm|\;
  \Diamond \highlight{\varphi}
   \;\bigm|\;
  \mu X. \psi_{\{X\}}
   \;\bigm|\;
  \nu X. \chi_{\{X\}}
\\
\psi_V &::=\;
  X
  \;\bigm|\;
  \highlight{\varphi}
  \;\bigm|\;
  \psi_V \lor \psi_V
  \;\bigm|\;
  \psi_V \land \highlight{\varphi}
  \;\bigm|\;
  \Diamond \psi_V
   \;\bigm|\;
  \mu Y. \psi_{V\cup\{Y\}}
  \\
\chi_V &::=\;
  X
  \;\bigm|\;
  \highlight{\varphi}
  \;\bigm|\;
  \chi_V \lor \chi_V
  \;\bigm|\;
  \chi_V \land \highlight{\varphi}
  \;\bigm|\;
  \Diamond \chi_V
   \;\bigm|\;
  \nu Y. \chi_{V\cup\{Y\}}
\end{align*}
where $a \in \AP$, $X,Y \in \Var$, $V$ is a finite set of variables 
parameterizing the non-terminals $\psi_V$ and $\chi_V$,
and the productions $\psi_V ::= X$ and $\chi_V ::= X$
are allowed only when $X\in V$.
\end{definition}

\noindent
We observe a few features of the above grammar. 
As expected,
%
%
it identifies a fragment of \Lmudpdl{}---i.e.~the fragment of \Lmu that corresponds to \DPDL---that is alternation-free.
It also overcomes the restrictions enforced by the fragment \Lmupdl that corresponds to \PDL,
thus allowing least fixpoint and $\square$ modalities (resp., greatest fixpoints
and $\Diamond$ modalities) to interact.
This positions \Lmulpdl strictly between \Lmupdl and \Lmudpdl.

A close inspection of the proof of \cref{thm:lpdlintoaf} in \cref{subsct:lpdlintoaf} 
shows that the translation of \LPDL formulae produces formulae
%
%
compatible with the grammar for \Lmulpdl.
%
%
The following lemma states the opposite, i.e., \Lmulpdl can be translated into
\LPDL.
Its proof, presented in \cref{subsct:LmuLPDLintoLPDL}, uses mutual induction to
deal with both sentences, generated from the non-terminal $\highlight{\varphi}$
(cf. \cref{def:mulpdl}), and open formulae, generated from the non-terminals
$\psi_V$ and $\chi_V$ (see also \cref{lem:mulpdltolpdlOpenFormulas} in
\cref{subsct:LmuLPDLintoLPDL}).

\begin{lemma} [name=, restate=mulpdltolpdlSentences]\label{lem:mulpdltolpdlSentences}
  For every \Lmulpdl formula $\varphi$, there is an equivalent \LPDL formula
  $f(\varphi)$.
\end{lemma}

%

\begin{theorem}[name=,restate=mulpdl]
\label{thm:mulpdl=lpdl}
  Over infinite full binary trees, \LPDL and \Lmulpdl are effectively
  equiexpressive.
\end{theorem}




\section{An automaton-based characterisation of Loop \PDL} \label{sct:lpdlauto}

In this section we provide an
automaton-based 
characterisation of \LPDL, 
further refining the 
understanding of its expressive 
power, and showing that this (arguably) forgotten logic defines a very robust subclass of $\omega$-regular tree languages.
We begin from the definition of the automaton class.

\subparagraph{Hesitant weak tree automata.} 
For a set $X$, let $\mathcal{B}^+(X)$ be the set of positive Boolean formulae
constructed from $X \cup \{ \top, \bot \}$.
%
%
An \emph{alternating B\"uchi tree automaton} (\ABT) is a tuple 
$\mathcal{A} = \langle Q, \Sigma, \delta, q_I, F \rangle$, where $Q,\Sigma,q_I,F$ are as usual
and $\delta$ is a transition function from $Q \times \Sigma$ to $\mathcal{B}^+(X)$,
with $X=\{\diamond, \square\} \times Q$. 
Let $t$ be a $\Sigma$-tree. To define runs of $\mathcal{A}$ on $t$, we allow trees with 
arbitrary finite branching, no ordering on siblings, possible leaves, and labels from an infinite alphabet. 
More precisely, a run of $\mathcal{A}$ on $t$ is an \emph{unranked}, \emph{unordered} tree labelled over $Q\times\Dom(t)$. 
A $(q,v)$-labelled node of such a run represents a copy of the automaton in state $q$ reading the node $v$ of $t$.
Let $r$ be a candidate run. 
We define the satisfaction relation between a $(q,v)$-labelled node $u$ of $r$ and 
an atom from $\{\diamond,\square\}\times Q$, as follows:
\begin{itemize}
    \item $u \models (\diamond, q')$ if $v$ has a child $v'$ in $t$ and $u$ has a child $u'$ in $r$ labelled by $(q',v')$;
    \item $u \models (\square, q')$ if for every child $v'$ of $v$ in $t$, there is a child $u'$ of $u$ in $r$ labelled by $(q',v')$.
\end{itemize}
The satisfaction relation $\models$ is naturally extended to $\mathcal{B}^+(\{\diamond,\square\}\times Q)$. 
We then say that $r$ is a \emph{run} of $\mathcal{A}$ on $t$ if:
\begin{enumerate}
    \item the root of $r$ is labelled by $(q_I, \varepsilon_t)$, namely, by the initial state of $\mathcal{A}$ and by the root of $t$;
    \item for every $(q,v)$-labelled node $u$ of $r$, $u \models \delta(q, \sigma)$, where $\sigma$ is the label of $v$ in $t$.
\end{enumerate}
Concerning condition (2), we observe that this requirement forbids a tree from being a valid run if it contains
%
%
a $(q,v)$-labelled node, with $\sigma$ being the label of $v$ in $t$ and $\delta(q, \sigma) = \bot$.
Finally, a run $r$ is \emph{accepting} if every maximal path in it is either finite 
(ending in a leaf, which corresponds to reaching $\top$) or 
visits infinitely often a state in $F$.
We say that a $\Sigma$-tree $t$ is \emph{accepted} by $\mathcal{A}$ if $\mathcal{A}$ admits an accepting run on $t$. 

\medskip

\noindent {\it Weakness.}
%
An \ABT $\mathcal{A} = \langle Q, \Sigma, \delta, q_I, F \rangle$ is \emph{weak}, and abbreviated \AWT,
if its state space can be partitioned into a sequence of components $Q_1, \dots, Q_k$
in such a way that 
(1) for every $q\in Q_i$ and every $\sigma \in \Sigma$, $\delta(q, \sigma)$ can only contain 
\emph{$Q_{\le i}$-atoms}, where $Q_{\le i} = \bigcup_{j\le i} Q_j$ and
a $Q'$-atom is a pair of the form $(\diamond,q)$ or $(\square,q)$, with $q \in Q'$,
and (2) for every $i$, either $Q_i\subseteq F$ or $Q_i\cap F=\emptyset$.
We call \emph{accepting} (resp., \emph{rejecting}) a component that
is contained in $F$ (resp., disjoint from $F$).


\medskip

\noindent {\it Hesitancy.}
%
%
%
An \AWT is \emph{hesitant} (\HWT) 
if every component $Q_i$ of the partition witnessing weakness satisfies one of the following 
additional conditions for every $q\in Q_i$ and $\sigma \in \Sigma$:
\begin{itemize}
    \item \emph{existential component}: all
  $Q_i$-atoms in $\delta(q,\sigma)$ are of the form $(\diamond,q')$, and there
  is at most one $Q_i$-atom in each clause of the disjunctive normal form of
  $\delta(q,\sigma)$;
    \item \emph{universal component}:  all
  $Q_i$-atoms in $\delta(q,\sigma)$ are of the form $(\square,q')$, and there
  is at most one $Q_i$-atom in each clause of the conjunctive normal form of
  $\delta(q,\sigma)$.
\end{itemize}

The main theorem of this section relates the expressive power of \LPDL and \HWT.

\begin{theorem}[name=,restate=lpdlhwt]
\label{thm:mainthm}
  Over infinite full binary trees, \LPDL and \HWT are effectively
  equiexpressive.
\end{theorem}

Before formally proving this claim, we provide two examples of \HWT.

\begin{example}
  We give an \HWT recognizing the 
  \LPDL definable language of \cref{exm:pdl<lpdl}, i.e., ``every path eventually visits a node labeled $a$''.
  For convenience, here we assume the automaton alphabet to contain
  at least two letters, $\mathtt{a}$ and $\mathtt{b}$, indicating the presence, resp., absence of the atomic proposition $a$.
  The automaton has a single state $q_I$, no final state, and its transition function $\delta$ is such that
  $\delta(q_I, \mathtt{a}) = \top$ and $\delta(q_I, \mathtt{b}) = (\square, q_I)$.
  The trivial partition of its state set into a singleton component witnesses both weakness and hesitancy.
\end{example}

\begin{example}
Here we consider a slightly more involved example of \HWT, recognizing the language 
``on every path, there are infinitely many nodes labeled $a$ at even depth''. 
We use the same convention for the automaton alphabet as in the previous example, 
and we consider the root of a tree to be at even depth $0$.
The automaton 
uses four states, $q_{\mathrm{even}}, q_{\mathrm{odd}}, r_{\mathrm{even}}, r_{\mathrm{odd}}$,
partitioned into two universal components. 
One component contains $q_{\mathrm{even}}$ and $q_{\mathrm{odd}}$, is accepting, and supports the global verification process. 
The automaton remains in this component as long as it reads $\mathtt{a}$ at even depths. 
If it reads $\mathtt{b}$ at an even depth, it triggers a universal branch spawning two parallel threads: one remaining in the previous component,
in order to continue scanning the rest of the tree, and another reaching the second component, containing $r_{\mathrm{even}}$ and $r_{\mathrm{odd}}$,
that is rejecting and implements an eventuality check, namely, it terminates successfully when it detects another $\mathtt{a}$ at even depth.
The transition function $\delta$ is defined by 
    \begin{itemize}
        \item $\delta(q_{\mathrm{even}}, \mathtt{a}) = (\square, q_{\mathrm{odd}})$;
        \quad \lipicsitem $\delta(q_{\mathrm{even}}, \mathtt{b}) = (\square, q_{\mathrm{odd}}) \land (\square, r_{\mathrm{odd}})$;
        \item $\delta(q_{\mathrm{odd}}, \mathtt{a}) = \delta(q_{\mathrm{odd}}, \mathtt{b}) = (\square, q_{\mathrm{even}})$; 
        \item $\delta(r_{\mathrm{odd}}, \mathtt{a}) = \delta(r_{\mathrm{odd}}, \mathtt{b}) = (\square, r_{\mathrm{even}})$;
        \item $\delta(r_{\mathrm{even}}, \mathtt{a}) = \top$; 
        \quad \lipicsitem $\delta(r_{\mathrm{even}}, \mathtt{b}) = (\square, r_{\mathrm{odd}})$.
    \end{itemize}
The same language is also defined by the \LPDL formula:
\[
    \underbrace{\neg}_{\text{There is no}} \quad
    \underbrace{\langle (\bullet \bullet)^*\rangle}_{\substack{\text{path to an} \\ \text{even-depth node}}} \quad
    \underbrace{\Loop(((\neg a)?\bullet\bullet)^*)}_{\substack{\text{starting an infinite path} \\ \text{satisfying } \neg a \text{ at every even depth}}}
\]
\end{example}

\subparagraph{From Loop \PDL to \HWT.}

We say that a 
$\mu$-calculus formula in negation normal form is 
\emph{guarded} if, in its 
syntax tree, every path from a 
fixpoint operator to its bound 
variable $X$ goes through a 
modality.
Combined with \cref{thm:mulpdl=lpdl}, 
the next lemma implies that \LPDL can be translated into \HWT, establishing the first direction of \cref{thm:mainthm}.



\begin{lemma} [name=,restate=mulpdltohwt]\label{lem:mulpdltohwt}
    For every \Lmulpdl formula, there exists effectively an equivalent $\HWT$.
\end{lemma}

\begin{proof}[Proof sketch]
The first step of the proof is to show that, for every \Lmulpdl formula, there is an equivalent \emph{guarded} \Lmulpdl formula (\cref{lem:guardmulpdl}, in \cref{sct:appmulpdltohwt}). Next, we adapt the translation from \AFLmu to \AWT \cite[Theorem 4.4]{KVW00}, and we show that their algorithm, if applied to a guarded \Lmulpdl formula, yields an equivalent \HWT.  
\end{proof}

\subparagraph{From \HWT to Loop \PDL.}

For the other direction, we prove that every \HWT can be translated into \Lmulpdl.
By \cref{thm:mulpdl=lpdl}, this implies that an \HWT can be translated into
\LPDL, thus completing the proof of \cref{thm:mainthm}.

\begin{lemma} [name=,restate=hwttovect]\label{lem:hwttovect}
  For every \HWT, there exists effectively an equivalent \Lmulpdl formula.
\end{lemma}

\begin{proof} [Proof sketch]
  First, we define \emph{vectorial \Lmulpdl}, a fragment of \emph{vectorial
    alternation-free $\mu$-calculus} (see \cref{sct:apphwtovect} for a formal
  definition of both logics).
  Then, vectorial \Lmulpdl is shown equivalent to \Lmulpdl
  (\cref{lem:vectmulpdl}, in \cref{sct:apphwtovect}).
  Finally, similarly to \cref{lem:mulpdltohwt}, we show that the usual
  translation from \AWT to \AFLmu, as in, e.g., \cite[Theorem 3.1]{KV05},
  if applied to an \HWT, yields a formula of vectorial \Lmulpdl.
\end{proof}



\section{Loop \PDL definability over Words-on-Trees languages} \label{sct:lpdldecidable}

We say that an $\omega$-regular 
tree language $T$ is \emph{Words-on-Trees} (\WoT) 
if there is an $\omega$-regular word language $W$ such that, 
for every tree $t$, $t\in T$ if and only if all infinite 
branches of $t$ belong to $W$. 
An obvious consequence of the above definition is that 
every \WoT language is definable in Monadic Chain Logic,
and this inclusion is strict:

\begin{proposition} \label{prp:WoTmcl}
\WoT languages are a subset of \MCL-definable languages.
\end{proposition}

We also observe that every example 
language discussed throughout this paper is 
a \WoT language, or the complement of a \WoT language. 
So, \WoT languages form a rich subclass of $\omega$-regular tree 
languages with a major advantage: by 
reducing tree membership to 
path membership, they allow 
to bypass the historical lack 
of a robust algebraic framework 
for trees and directly leverage 
the highly developed algebraic 
theory of words. 
In this section and the next one, we will exploit this restriction to derive decidability results for logical membership problems. 
Given two logics $L_1$ and $L_2$, we denote by $L_1 \mapsto L_2$ the \emph{definability problem} of deciding if a given 
language defined in $L_1$ is also definable in $L_2$.

Before turning to the technical results, we recall a few known facts.
First, it is possible to decide if a given $\omega$-regular tree language is \WoT, and if so, 
extract the underlying word language (see, e.g., \cite{Boj08}). 
Second, not every \WoT language is definable in \WMSO (recall, for instance, \cref{exm:lpdl<dpdl}).
One may therefore consider the 50-year-old open problem $\MSO \mapsto \WMSO$
in the restricted (and arguably much simpler) setting of \WoT languages:
deciding whether a given \WoT language is definable in \WMSO.
This restricted problem was solved in \cite[Theorem~3.4]{KV05}.
%
%
However, in connection with the above result, a natural question still remains open: 
can we find another logic $L$, a proper fragment of \WMSO, that, within the subclass of \WoT languages, is as expressive as \WMSO? Namely, a logic $L$ such that $L \cap \WoT = \WMSO \cap \WoT$?
We answer positively this question in \cref{thm:mclcapwmso}, further below, by identifying the logic of interest as \LPDL.

Similar questions in the restricted settings of \WoT languages can be posed with respect to Monadic Path Logic (\MPL), instead of \WMSO.
For the membership problem $\WoT \mapsto \MPL$, decidability follows from the effective characterization
of \FO-definable $\omega$-word languages as those recognized by aperiodic $\omega$-semigroups \cite{Pin84}.
Indeed,
%
%
the extra expressive power of \MPL compared to \FO is used only to quantify over 
infinite paths, while properties along each path are still described with \FO on words. 
Hence, a \WoT language is \MPL-definable exactly when its underlying word language 
is \FO-definable. Decidability therefore reduces to computing the syntactic $\omega$-semigroup 
recognizing the underlying word language and testing its aperiodicity.

\begin{proposition}\label{prop:mpl-definability}
    It is decidable if a \WoT language is definable in \MPL. 
\end{proposition}

Of course, pairing the decidability of the two membership problems $\WoT \mapsto \WMSO$ and $\WoT \mapsto \MPL$,
we get decidability of $\WoT \mapsto \WMSO \cap \MPL$. Moreover, in \cite{BDMMP26} it is shown that 
the extension of \emph{Computation Tree Logic} with past (denoted \PCTL) captures precisely the expressive
power of $\WMSO \cap \MPL$ over \WoT languages.

\subparagraph{\LPDL vs \WMSO over \WoT languages.}
We first prove that \LPDL and \WMSO have the same expressive power within the subclass of \WoT languages,
and provide automaton-based constructions for these languages.
We then use these results to derive the decidability of the definability problem $\WoT \mapsto \LPDL$.

Given an $\omega$-regular word language $W$, we denote by $\triangle[W]$ the \WoT language with $W$ as underlying word language.
Recall from \cref{sct:prl} our notation for word automata: 
the first letter specifies the transition mode (deterministic, nondeterministic, or universal), 
while the second specifies the acceptance condition (Büchi, co-Büchi, or weak).

\begin{restatable}[name=]{lemma}{dbwtohwt}
\label{lem:dbwtohwt}
  Given a \DBW recognising an $\omega$-regular word language $W$,
  one can compute an \HWT recognising $\triangle[W]$. 
\end{restatable}

\begin{proof}[Proof sketch]
Starting from a \DBW $\mathcal{A}$, we first simulate its Büchi condition 
by an equivalent \UWW $\mathcal{C}$, built from two disjoint copies of its states. 
The first copy is accepting and follows the main run. 
Whenever a non-final state is visited, it universally spawns a second thread 
into the rejecting copy. Such a thread terminates as soon as a final state is reached. 
Hence, acceptance requires every spawned thread to terminate, which is equivalent to 
visiting final states infinitely often. The resulting automaton is weak by construction.

Finally, replacing the universal transitions of $\mathcal{C}$ by $\square$-transitions 
yields an \HWT that accepts exactly those trees where all infinite paths belong to $W$, 
namely, $\triangle[W]$. The construction is similar to that of \cite[Lemma 15]{BDMMP26}.
\end{proof}

Observe that the previous lemma slightly strengthens a result from \cite[Lemma 3.3]{KV05}.


\begin{lemma} \label{lem:mainlem}
Given an $\omega$-regular word language $W$, the following are equivalent:
\begin{enumerate}
\item $W$ is a \emph{recurrence} language in the Manna-Pnueli hierarchy, 
\item $W$ is recognised by a \DBW,
\item $\triangle[W]$ is recognised by an \HWT, 
\item $\triangle[W]$ is recognised by an \AWT.
\end{enumerate}
\end{lemma}

\begin{proof}
The double implication $1. \Leftrightarrow 2.$ is in \cite{MP89}. 
The implication $2. \Rightarrow 3.$ was just shown in \cref{lem:dbwtohwt}. 
The implication $3. \Rightarrow 4.$ is trivial, since \HWT form a subclass of \AWT.
Finally, the implication $4. \Rightarrow 2.$ is established in \cite[Theorem 3.1]{KSV06}.
\end{proof}

\mclwmso

\begin{proof}
It suffices to recall that 
(i) $\LPDL$ is as expressive as $\HWT$ thanks to \cref{thm:mainthm}, 
(ii) $\WMSO$ is as expressive as $\AWT$ thanks to \cite{MSS86}, and 
(iii) over \WoT languages, $\HWT$ is as expressive as $\AWT$ thanks to \cref{lem:mainlem}.
\end{proof}

Observe that the theorem above implies
that \cref{con:lics} is true in the case of \WoT languages.

\begin{corollary}
  Over \WoT languages, $\LPDL = \WMSO \cap \MCL$.
\end{corollary}

\msotolpdl

\begin{proof}
   By \cref{thm:mainthm} and 
   \cref{lem:mainlem}, a \WoT 
   language $\triangle[W]$ is 
   definable in \LPDL if and 
   only if the underlying word 
   language $W$ is recognisable 
   by a \DBW. Consequently, 
   determining the \LPDL-definability of 
   $\triangle[W]$ reduces to 
   checking whether $W$ is 
   recognisable by a \DBW. 
   Since the latter problem is 
   decidable \cite{KV05}, it 
   follows that \LPDL-definability of 
   $\triangle[W]$ is also decidable.
\end{proof}





\section{\FO and \WCL definability over Words-on-Trees languages} \label{sct:fodecidable}


The results from the previous section imply the counterintuitive fact that the
fragment of Monadic Chain Logic definable in \WMSO does \emph{not} coincide with
\WCL (i.e., $\WCL \subsetneq \MCL \cap \WMSO$).
A separation language is the one from \cref{exm:pdl<lpdl}, which is expressible
in \MCL (being a \WoT language) and in \WMSO (as it is expressible in \LPDL,
which is as expressive as \WMSO over \WoT languages), but not in \WCL (as it is
known to be not definable in the equivalent formalism \PDL).
This prompts a deeper investigation into the actual expressive power of \WCL.

A similar discrepancy between the expressive power suggested by the naming conventions and the actual expressive power arises with \FO and \emph{Weak Monadic Path Logic} (\WMPL).
Over trees, \FO is equivalent to \WMPL. However, as proved in \cite[Lemma
11]{BDMMP26}, \WMPL does not coincide with $\MPL \cap \WMSO$ (the common
fragment of \MPL and \WMSO); rather, that intersection is captured by \PCTL
\cite{LS95}, i.e., \CTL with past operators, at least over \WoT languages.

\begin{figure}[htbp]
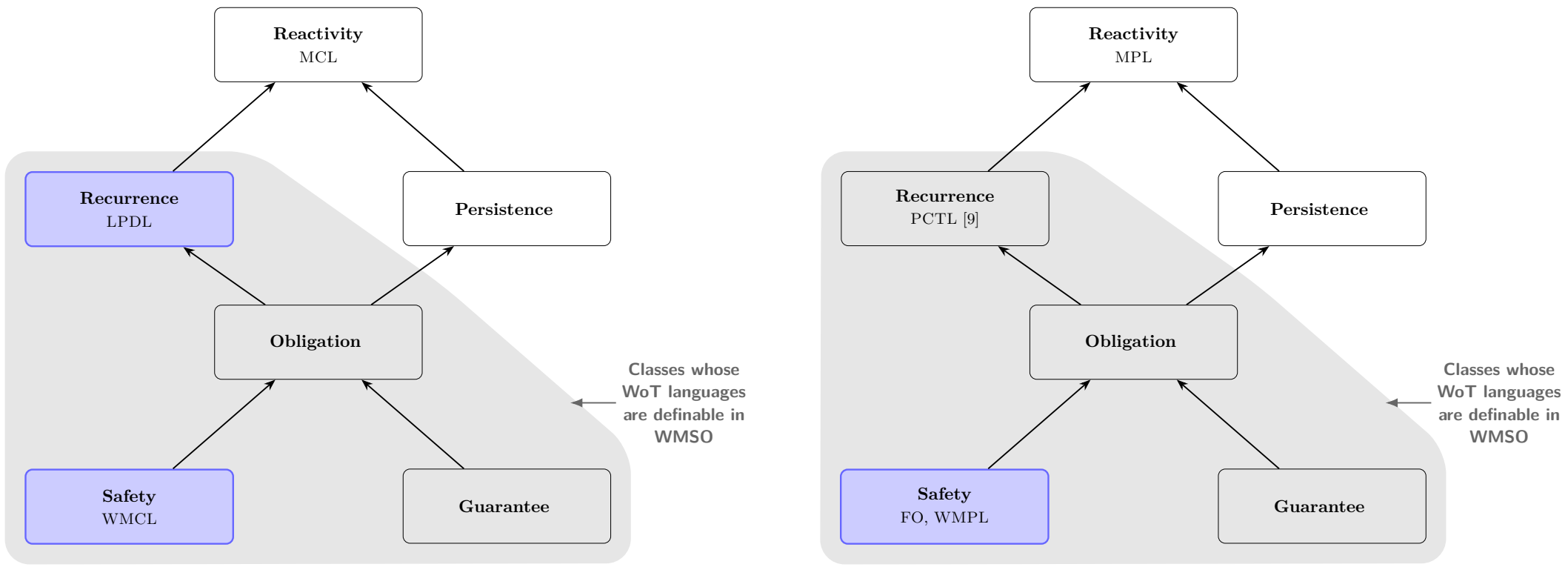

    \centering
    \begin{subfigure}[t]{0.48\textwidth}
        \centering
        \resizebox{\linewidth}{!}{%
          \figomegahier
        }
        \caption{The $\omega$-regular hierarchy.}
        \label{fig:hierarchy_omega}
    \end{subfigure}\hfill
    \begin{subfigure}[t]{0.48\textwidth}
        \centering
        \resizebox{\linewidth}{!}{%
          \figsfomegahier
        }
        \caption{The star-free $\omega$-regular hierarchy.}
        \label{fig:hierarchy_starfree}
    \end{subfigure}

    \caption{Manna-Pnueli hierarchy and its relation with \WoT languages.
      The gray region encompasses the classes of languages whose corresponding \WoT languages are definable in \WMSO.}
    \label{fig:hierarchy_combined}
\end{figure}

In this section, we pinpoint the exact expressive power of \WMCL (equivalently,
\PDL) and \FO (equivalently, \WMPL) over \WoT languages.
We achieve this by establishing a correspondence with the classes of the
Manna-Pnueli hierarchy.
Building on the results of the previous section, which mapped \LPDL to the class
of \emph{recurrence} languages, we summarize the broader landscape in
\cref{fig:hierarchy_combined}, illustrating both the $\omega$-regular and
star-free $\omega$-regular hierarchies.
In the figure, the gray region encompasses the classes of languages whose
corresponding \WoT languages are definable in \WMSO, by~\cite{KV05}.
%
%
For some classes of languages, we also indicate, below the name of the language
class, one or more logics that capture the corresponding \WoT languages, with
our new contributions highlighted in blue.
Most notably, we prove that \WoT languages definable in \WMCL and \FO correspond
exactly to the classes of \emph{safety} and \emph{star-free safety} languages,
respectively.
This characterisation isolates their expressive power, better clarifying the
separation between \WMCL and \LPDL and, similarly, between \FO and \PCTL.
Furthermore, this result implies that it is decidable whether a given \WoT
language is definable in \WCL, and, similarly, whether it is definable in \FO.

\subparagraph{Polarised and counter-free \HWT.} 
We will use two important restrictions of \HWT: polarised and counter-free \HWT \cite{BDMMP25},
that we recall below.

Recall that states of \HWT are partitioned in components; moreover, weakness
imposes a partitioning of components into accepting/rejecting ones, while
hesitancy imposes another independent partitioning into universal/existential
components.
Polarisation constrains the interaction of weakness and hesitancy by only
allowing accepting universal components and rejecting existential ones.
Formally, an \HWT $\mathcal{A}$ is \emph{polarised} (denoted \HTApm) if, for every universal (resp., existential) component $Q_i$,
%
%
we have $Q_i \subseteq F$ (resp., $Q_i \cap F = \emptyset$). 
This polarisation property is the automaton counterpart of the syntactic restriction for the fragment \Lmupdl of
the $\mu$-calculus, which we recall is as expressive as \PDL and \WMCL. 
Indeed, in \cite[Theorem 2]{Car15} \WCL was also shown to be as expressive as \HTApm  (in that paper, \HTApm are called \emph{additive weak automata}). 

We further restrict to the subclass of \emph{counter-free} \HTApm. 
While the formal definition is deferred to the appendix due to its technical nature, the intuition is based on two natural requirements.
First, a visibility condition ensures that transitions to lower components can be faithfully represented by annotations on the input 
when each component is viewed in isolation as a word automaton.
This conversion from branching transitions to linear ones is called \emph{linearisation}.
Second, subject to the visibility condition, the linearisation of each
%
%
component must yield a counter-free $\omega$-regular word automaton. An $\omega$-regular word automaton $\mathcal{A}$ is counter-free if it recognises an \FO-definable $\omega$-word language. This condition can also be verified by effective means, as shown in, e.g., \cite{DG08a}. In \cite[Theorems 12,14]{BDMMP25}, it was proved that \FO is as expressive as counter-free \HTApm.

\subparagraph{Decidability results.}
We will now show that a \WoT language $\triangle[W]$ is definable in \WCL
(resp., \FO) if and only if $W$ is a \emph{safety} language (resp.,
\emph{star-free safety} language). 
To this end, we shall relate \HTApm-recognisability of $\triangle[W]$ 
to recognisability of $W$ by the automaton model that captures safety 
languages, namely, the \emph{Deterministic Safety Word Automaton} (\DSW). 
This is a \DBW $\mathcal{A} = \langle Q, \Sigma, \delta, q_I, F \rangle$ for which there is a
state $q_{\mathrm{sink}} \in Q$ with $Q \setminus \{q_{\mathrm{sink}}\} = F$
and $\delta(q_{\mathrm{sink}},\sigma) = q_{\mathrm{sink}}$ for every
$\sigma \in \Sigma$. Accordingly, a word is rejected by $\mathcal{A}$ 
exactly when some finite prefix of it forces the run into $q_{\mathrm{sink}}$, 
and this is precisely the shape of a safety condition: rejection is 
witnessed by a finite prefix, none of whose extensions can be accepted.
It is indeed known that \DSW (resp., counter-free \DSW) 
recognise exactly the safety languages (resp., the
star-free safety languages), see, e.g., \cite{BLS22}.

\begin{lemma}[name=,restate=dswtohwtpm] \label{lem:dswtohwtpm}
Given a \DSW (resp., a counter-free \DSW) recognising a word language $W$,
there is an \HTApm (resp., a counter-free \HTApm) recognising $\triangle[W]$.
\end{lemma}

\begin{proof}[Proof sketch]
Intuitively, applying the same construction from the proof of \cref{lem:dbwtohwt} to a (counter-free) \DSW 
makes the second, rejecting copy of the state space superfluous. 
Thus, the intermediate \UWW $\mathcal{C}$ collapses into a single accepting component. 
Finally, replacing the universal transitions of $\mathcal{C}$ by $\square$-transitions 
yields a \HTApm that remains counter-free if $\mathcal{C}$ was so.
\end{proof}

The converse correspondence also holds, but this time the proof is technical
and deferred to the appendix.

\begin{lemma} \label{lem:twlemma}
Given an \HTApm (resp., a counter-free \HTApm) recognising a \WoT language
$\triangle[W]$, there is a \DSW (resp., a counter-free \DSW) that
recognises the underlying word language $W$.
\end{lemma}

\begin{proof}[Proof sketch]
We fix an \HTApm $\mathcal{A}=\langle Q,\Sigma,\delta,q_I,F\rangle$ recognising
a \WoT language $\triangle[W]$, and we head towards proving that $W$ is recognised by a \DSW
(later we will treat the counter-free case).
We rely on the classical characterisation of the languages recognised by \DSW as the
topologically closed ones \cite[Equation~(3.1)]{AS87}. 
Recall that the topological closure $\overline{W}$ consists of those words 
whose every finite prefix can be extended to a word in $W$; thus, $W$ is 
closed precisely when $\overline{W} \subseteq W$. 
It therefore suffices to show that $W$ contains every word $x$ whose finite 
prefixes can all be extended to words in $W$.
The key step is to prove that, for every $x\in\overline{W}$, 
one can build a tree accepted by the \HTApm $\mathcal{A}$ that has a branch 
spelling out $x$. Since $\mathcal{A}$ recognises $\triangle[W]$, 
every branch of such a tree must belong to $W$, yielding $x\in W$.
 
Fix such a word $x \in \overline{W}$. By definition of topological closure,
for every $n$, we can choose a word $w_n$ from the language $W$ that agrees with $x$ on its first $n$ positions.
Let $\triangle[w_n]$ denote the homogeneous tree, where every branch spells out $w_n$. 
Since $\mathcal{A}$ recognises $\triangle[W]$, it accepts every tree of the form $\triangle[w_n]$.
In such a homogeneous tree, the subtree below a node depends only on its depth, 
so the set of states from which $\mathcal{A}$ accepts the subtree also depends 
only on the depth.
This allows to summarize an accepting run of $\mathcal{A}$ on $\triangle[w_n]$ 
by a sequence $I_0(w_n),I_1(w_n),I_2(w_n),\dots$ of subsets of $Q$, with consecutive 
sets connected by transitions of $\mathcal{A}$ on the corresponding letter of $w_n$.

Note that the above sequence depends on $w_n$, and we have one such sequence for
each $n\in\mathbb{N}$.
Since there are finitely many subsets of $Q$, an infinite pigeonhole
argument extracts a limit sequence $J_0,J_1,J_2,\ldots$ that does not depend on $w_n$ anymore,
but agrees with the previous sequences on every finite prefix, and for infinitely many words $w_n$. 
As the $w_n$'s agree with $x$ on longer and longer prefixes, the limit sequence is also 
linked by transitions on the letters of $x$: $J_0$ contains the initial state, every
state of $J_k$ has a transition on $x(k)$ whose target states all lie in
$J_{k+1}$, and every state of $J_{k+1}$ accepts $\triangle[z_k]$, where 
$z_k$ is the suffix of a suitable word $w_n$ after position $k$.

One can now construct a tree $t$ with a distinguished spine spelling out $x$, 
and with the subtree hanging off the spine at depth $k$ equal to $\triangle[z_k]$.
Note that every infinite path from the root of $t$ that eventually leaves the spine 
spells out a word of $W$.
One can also build a run of $\mathcal{A}$ on $t$ by following, along the spine, 
the transitions linking consecutive sets of the sequence $J_0,J_1,J_2,\dots$, 
and by discharges every $\diamond$-atom off the spine, where acepting
continuations on the corresponding trees $\triangle[z_k]$ are available by construction.

Crucially, in the constructed run of $\mathcal{A}$ on $t$, states along the spine 
can only be spawned through $\square$-atoms. 
By weakness of $\mathcal{A}$, the sequence of states along the spine 
eventually remains within a single component. This component cannot be existential, 
since otherwise it would propagate states through $\diamond$-atoms. 
Moreover, by polarisation, this universal component must be accepting.
This proves that $\mathcal{A}$ accepts the tree $t$, whose spine spells out $x$,
and hence $x\in W$. Since $x$ was chosen arbitrarily in $\overline{W}$, one
concludes that $\overline{W} \subseteq W$, and hence $W$ is recognised by a 
\DSW, i.e.~a so-called safety language.

The proof in the counter-free case goes as follows. 
Suppose that $\mathcal{A}$ is a \emph{counter-free} \HTApm recognising
$\triangle[W]$. Since counter-free \HTApm form a subclass of \HTApm, the
previous argument already shows that $W$ is recognised by a \DSW. 
It remains to show that $W$ is recognised by a \emph{counter-free} \DSW. 
Since counter-free \HTApm are expressively equivalent to \FO \cite{BDMMP25}, 
the tree language $\triangle[W]$ is \FO-definable, and, since \FO is 
in particular a fragment of \MPL, also \MPL-definable. 
By the correspondence recalled just before \cref{prop:mpl-definability}
(a \WoT language is \MPL-definable exactly when its underlying 
word language is \FO-definable), we conclude that $W$ itself 
is \FO-definable. Finally, by \cite{BLS22} 
(see also the discussion preceding \cref{lem:dswtohwtpm}), 
$W$ is recognised by a counter-free \DSW.
This concludes the proof also for the counter-free case.
\end{proof}

\begin{lemma} \label{lem:safeequiv}
Given an $\omega$-regular word language $W$, the following are equivalent:
\begin{enumerate}
\item $W$ is a safety (resp., star-free safety) language, in the Manna-Pnueli hierarchy,
\item $W$ is recognised by a \DSW (resp., a counter-free \DSW),
\item $\triangle[W]$ is recognised by an \HTApm (resp., a counter-free \HTApm).
\end{enumerate}
\end{lemma}

\begin{proof}
The double implication $1. \Leftrightarrow 2.$ comes from \cite{MP89}.
The implications $2. \Rightarrow 3.$ and $3. \Rightarrow 2.$ come from
\cref{lem:dswtohwtpm} and \cref{lem:twlemma}, respectively.
\end{proof}

We conclude the section with our third main contribution:

\fodecid

\begin{proof}
By \cref{lem:safeequiv}, determining whether a \WoT language $\triangle[W]$ is definable in \WCL (resp., \FO) 
reduces to deciding recognizability by \DSW (resp., counter-free \DSW). 
The latter problems are known to be decidable thanks to \cite[Theorem 4.3]{Lan69} and \cite[Theorem 12.3]{PP95}.
\end{proof}




\section{Conclusions}
\label{sct:conc}

This paper provided twofold contributions. First, we established new expressiveness results for two extensions of \PDL over the class of $\omega$-regular tree languages. For the most well-known of the two, \DPDL, we proved its equivalence to \emph{Monadic Chain Logic} (\cref{thm:dpdl=mcl}) and identified the syntactic fragment of \Lmu that matches its expressive power (\cref{thm:mudpdl=dpdl}). Finally, building on the existing automaton-based characterization of \MCL by \cite{BBMP24}, our equivalence result (\cref{thm:dpdl=mcl}) directly implied the existence of an equiexpressive class of automata for \DPDL, the class of \HPT. Furthermore, we investigated Loop \PDL (\LPDL), an arguably overlooked extension of \PDL that lies strictly between \PDL and \DPDL in expressive power. Previously, little was known about \LPDL beyond this strict hierarchy. In this paper, we identified a syntactic fragment of \Lmu that is expressively equivalent to \LPDL (\cref{thm:mulpdl=lpdl}) and introduced an automaton-based characterization of the logic (\cref{thm:mainthm}), in terms of \emph{hesitant weak automata}. We also showed that \LPDL can be translated directly into \AFLmu (\cref{thm:lpdlintoaf}), and consequently into \WMSO (\cref{cor:lpdlinwmso}). This implies that \LPDL corresponds to an as-yet-undefined fragment of \WMSO, leading to a natural open problem.

\begin{openquestion}
Which fragment of \WMSO is equivalent to \LPDL over binary trees? Equivalently, \LPDL is the bisimulation invariant fragment of which fragment of \WMSO?
\end{openquestion}

This open problem is of particular interest, as its resolution demands the definition of a new fragment of \WMSO that generalises \emph{Weak Chain Logic}.

The second part of the paper focused on decidability results over a specific subclass of $\omega$-regular tree languages: \emph{Words-on-Trees} (\WoT) languages. Here, we showed the usefulness of our automaton-based characterization of \LPDL by proving that it is decidable whether a given \WoT language is definable in \LPDL (\cref{thm:msotolpdl}). Furthermore, we proved that over the class of \WoT languages, \LPDL exactly captures the intersection of languages definable in \MCL and \WMSO (\cref{thm:mclcapwmso}). This establishes \LPDL as the natural \emph{weak} fragment of Monadic Chain Logic over this class of languages.

\begin{openquestion}
    Over the class of $\omega$-regular tree languages, is it the case that \MCL $\cap$ \WMSO = \LPDL?
\end{openquestion}

We conjecture that this equivalence holds (\cref{con:lics}). Furthermore, we proved that a \WoT language is definable in \LPDL if and only if its underlying word language is a \emph{recurrence} language in the Manna-Pnueli hierarchy \cite{MP89}. Building on this connection, we characterised the \WoT languages definable in \emph{Weak Chain Logic} (\WCL) and \emph{First-Order Logic} (\FO) in a similar manner. Specifically, \WCL corresponds to \WoT languages with an underlying safety language, while \FO corresponds to those with a star-free safety language. As a result, we showed it is decidable whether a given \WoT language is definable in either \WCL or \FO (\cref{thm:fodeci}). To the best of our knowledge, this is the first time the membership problem from \MSO to these two logics has been shown decidable in a subclass of $\omega$-regular tree languages. We conclude by posing a final open question regarding the completion of the Manna-Pnueli hierarchy for \WMSO definable \WoT languages.

\begin{openquestion}
    Which logic characterises the exact class of \WoT languages whose underlying word language belongs to the obligation or guarantee classes?
\end{openquestion}


\section*{Declaration on Generative AI}
The author(s) utilized Generative AI tools solely for writing assistance, language refinement, and proofreading during the preparation of this manuscript.

\bibliography{ReferencesFM}

@string{confAIML = "Advances in Modal Logic'"}

@string{confCONCUR = "Concurrency Theory'"}

@string{confCSL = "Computer Science Logic'"}

@string{confDL = "Description Logics'"}

@string{confFOCS = "Foundation of Computer Science'"}

@string{confFOSSACS = "Foundations of Software Science and Computational
  Structures'"}

@string{confGANDALF = "Games, Automata, Logics, and Formal Verification'"}

@string{confICALP = "International Colloquium on Automata, Languages, and
  Programming'"}

@string{confICLMPS = "International Congress on Logic, Methodology, and
  Philosophy of Science'"}

@string{confLICS = "Logic in Computer Science'"}

@string{confLP = "Logic of Programs'"}

@string{confMFCS = "Mathematical Foundations of Computer Science'"}

@string{confPOPL = "Principles of Programming Languages'"}

@string{confSCT = "Symposium on Computation Theory'"}

@string{seriCEURWS = "CEUR Workshop Proceedings "}

@string{seriEPTCS = "Electronic Proceedings in Theoretical Computer Science "}

@string{seriLIPIcs = "Leibniz International Proceedings in Informatics "}

@string{seriLNCS = "Lecture Notes in Computer Science "}

@string{seriTLG = "Texts in Logic and Games "}

@string{jourAPAL = "Annals of Pure and Applied Logic"}

@string{jourDC = "Distributed Computing"}

@string{jourFMSD = "Formal Methods in System Design"}

@string{jourIC1 = "Information and Computation"}

@string{jourIC2 = "Information and Control"}

@string{jourJACM = "Journal of the ACM"}

@string{jourJCSS = "Journal of Computer and System Sciences"}

@string{jourMST = "Mathematical Systems Theory"}

@string{jourNATOSSC = "NATO Science Series C: Mathematical and Physical
  Sciences"}

@string{jourTAMS = "Transactions of the American Mathematical Society"}

@string{jourTCS1 = "Theoretical Computer Science"}

@string{jourTOCL = "Transactions on Computational Logic"}

@string{publACM = "Association for Computing Machinery"}

@string{publAMS = "American Mathematical Society"}

@string{publAUP = "Amsterdam University Press"}

@string{publCP = "College Publications"}

@string{publCUP = "Cambridge University Press"}

@string{publElsevier = "Elsevier"}

@string{publEMSPH = "European Mathematical Society Publishing House"}

@string{publIEEECS = "IEEE Computer Society"}

@string{publLeibniz = "Leibniz-Zentrum fuer Informatik"}

@string{publMITP = "MIT Press"}

@string{publNH = "North-Holland"}

@string{publSpringer = "Springer"}

@string{publSUP = "Stanford University Press"}

@inproceedings {
  ABL21,
  author       = {Eric Alsmann and
                  Florian Bruse and
                  Martin Lange},
  editor       = {Ornela Dardha and
                  Valentina Castiglioni},
  title        = {Separating the Expressive Power of Propositional Dynamic and Modal
                  Fixpoint Logics},
  booktitle    = {Proceedings Combined 28th International Workshop on Expressiveness
                  in Concurrency and 18th Workshop on Structural Operational Semantics,
                  {EXPRESS/SOS} 2021, and 18th Workshop on Structural Operational SemanticsParis,
                  France (online event), 23rd August 2021},
  series       = {{EPTCS}},
  volume       = {339},
  pages        = {10--26},
  year         = {2021},
  url          = {https://doi.org/10.4204/EPTCS.339.4},
  doi          = {10.4204/EPTCS.339.4},
  bibsource    = {dblp computer science bibliography, https://dblp.org}
}

@incollection {
  AN92,
  author      = "A.~Arnold and D.~Niwi{\'n}ski",
  title       = "{Fixed Point Characterization of Weak Monadic Logic Definable
                Sets of Trees}",
  booktitle   = "{Tree Automata and Languages}",
  publisher   = publNH,
  pages       = "159-188",
  year        = "1992"
}

@article {
  AS87,
  author      = "B.~Alpern and F.B.~Schneider",
  title       = "{Recognizing Safety and Liveness}",
  journal     = jourDC,
  volume      = "2",
  number      = "3",
  publisher   = publSpringer,
  pages       = "117-126",
  year        = "1987",
  doi         = "10.1007/BF01782772"
}

@incollection{
Bek05,
  title="{Definable operations in general algebras, and the theory of automata and flowcharts}",
  author="H.~Beki{\'c}",
  booktitle="Programming Languages and Their Definition: H. Beki{\v{c}} (1936--1982)",
  pages="30--55",
  year="2005",
  publisher="Springer"
}

@article{
Blu11,
  author       = {Achim Blumensath},
  title        = {Recognisability for algebras of infinite trees},
  journal      = {Theor. Comput. Sci.},
  volume       = {412},
  number       = {29},
  pages        = {3463--3486},
  year         = {2011},
  doi          = {10.1016/J.TCS.2011.02.037}
}

@article{
Blu20,
  author       = {Achim Blumensath},
  title        = {Regular Tree Algebras},
  journal      = {Log. Methods Comput. Sci.},
  volume       = {16},
  number       = {1},
  year         = {2020},
  doi          = {10.23638/LMCS-16(1:16)2020}
}

@inproceedings{
BL21,
  author       = {Achim Blumensath and
                  Jakub L{\'{e}}dl},
  editor       = {Filippo Bonchi and
                  Simon J. Puglisi},
  title        = {{\(\omega\)}-Forest Algebras and Temporal Logics},
  booktitle    = {46th International Symposium on Mathematical Foundations of Computer
                  Science, {MFCS} 2021, Tallinn, Estonia, August 23-27, 2021},
  series       = {LIPIcs},
  volume       = {202},
  pages        = {19:1--19:21},
  publisher    = {Schloss Dagstuhl - Leibniz-Zentrum f{\"{u}}r Informatik},
  year         = {2021},
  doi          = {10.4230/LIPICS.MFCS.2021.19}
}

@article{
Blu26,
  author       = {Achim Blumensath},
  title        = {The Expansion Problem for Infinite Trees},
  journal      = {Log. Methods Comput. Sci.},
  volume       = {22},
  number       = {1},
  year         = {2026},
  doi          = {10.46298/LMCS-22(1:20)2026}
}

@inproceedings {
  Boj08,
  author      = "M.~Boja{\'n}czyk",
  title       = "{The Common Fragment of ACTL and LTL}",
  booktitle   = confFOSSACS # "08",
  series      = seriLNCS # "4962",
  publisher   = publSpringer,
  pages       = "172-185",
  year        = "2008",
  doi         = "10.1007/978-3-540-78499-9_13"
}

@incollection {
  Boj21,
  author      = "M.~Boja{\'n}czyk",
  title       = "{Algebra for Trees}",
  booktitle   = "{Handbook of Automata Theory, Volume I - Theoretical
                Foundations}",
  publisher   = publEMSPH,
  pages       = "801–838",
  year        = "2021"
}

@inproceedings {
  Buc62,
  author      = "J.R.~B{\"u}chi",
  title       = "{On a Decision Method in Restricted Second-Order Arithmetic}",
  booktitle   = confICLMPS # "62",
  publisher   = publSUP,
  pages       = "1-11",
  year        = "1962"
}

@inproceedings {
  BBMP24,
  author      = "M.~Benerecetti and L.~Bozzelli and F.~Mogavero and A.~Peron",
  title       = "{Automata-Theoretic Characterisations of Branching-Time
                Temporal Logics}",
  booktitle   = confICALP # "24",
  series      = seriLIPIcs # "297",
  publisher   = publLeibniz,
  pages       = "128:1-20",
  year        = "2024",
  doi         = "10.4230/LIPIcs.ICALP.2024.128"
}

@inproceedings {
  BDMMP25,
  author      = "M.~Benerecetti and D.~{Della Monica} and A.~Matteo and
                F.~Mogavero and G.~Puppis",
  title       = "{An Automaton-Based Characterisation of First-Order Logic over
                Infinite Trees}",
  booktitle   = confGANDALF # "25",
  series      = seriEPTCS # "428",
  pages       = "45-61",
  year        = "2025",
  doi         = "10.4204/EPTCS.428.5"
}

@inproceedings {
  BDMMP26,
  author      = "M.~Benerecetti and D.~{Della Monica} and A.~Matteo and
                F.~Mogavero and G.~Puppis",
  title       = "{Deciding the Common Fragment of CTL with Past and LTL}",
  booktitle   = confMFCS # "26",
  series      = seriLIPIcs # "386",
  publisher   = publLeibniz,
  pages       = "29:1-18",
  year        = "2026",
  doi         = "10.4230/LIPIcs.MFCS.2026.29"
}

@inproceedings {
  BI09,
  author      = "M.~Boja{\'n}czyk and T.~Idziaszek",
  title       = "{Algebra for Infinite Forests with an Application to the
                Temporal logic EF}",
  booktitle   = confCONCUR # "09",
  series      = seriLNCS # "5710",
  publisher   = publSpringer,
  pages       = "131-145",
  year        = "2009",
  doi         = "10.1007/978-3-642-04081-8_10"
}

@book {
  BK08,
  author      = "C.~Baier and J.-P.~Katoen",
  title       = "{Principles of Model Checking}",
  publisher   = publMITP,
  year        = "2008"
}

@inproceedings {
  BLS22,
  author      = "U.~Boker and K.~Lehtinen and S.~Sickert",
  title       = "{On the Translation of Automata to Linear Temporal Logic}",
  booktitle   = confFOSSACS # "22",
  series      = seriLNCS # "13242",
  publisher   = publSpringer,
  pages       = "140-160",
  year        = "2022",
  doi         = "10.1007/978-3-030-99253-8_8"
}

@inproceedings {
  BS26,
  author      = "B.~Bednarczyk and M.~Swoboda",
  title       = "{Baby Steps towards Finite Satisfiability for LoopPDL}",
  booktitle   = confDL # "26",
  series      = seriCEURWS # "4230",
  year        = "2026",
  url         = "https://ceur-ws.org/Vol-4230/dl-paper30.pdf"
}

@incollection {
  BW18,
  author      = "J.~Bradfield and I.~Walukiewicz",
  title       = "{The mu-Calculus and Model Checking}",
  booktitle   = "{Handbook of Model Checking}",
  publisher   = publSpringer,
  pages       = "871-919",
  year        = "2018",
  doi         = "10.1007/978-3-319-10575-8_26"
}

@inproceedings {
  Car15,
  author      = "F.~Carreiro",
  title       = "{PDL is the Bisimulation-Invariant Fragment of Weak Chain
                Logic}",
  booktitle   = confLICS # "15",
  publisher   = publIEEECS,
  pages       = "341-352",
  year        = "2015",
  doi         = "10.1109/LICS.2015.40"
}

@inproceedings{
CDK25,
  author       = {Thomas Colcombet and
                  Amina Doumane and
                  Denis Kuperberg},
  title        = {Tree Algebras and Bisimulation-Invariant {MSO} on Finite Graphs},
  booktitle    = {52nd International Colloquium on Automata, Languages, and Programming,
                  {ICALP} 2025, Aarhus, Denmark, July 8-11, 2025},
  series       = {LIPIcs},
  volume       = {334},
  pages        = {152:1--152:16},
  publisher    = {Schloss Dagstuhl - Leibniz-Zentrum f{\"{u}}r Informatik},
  year         = {2025},
  doi          = {10.4230/LIPICS.ICALP.2025.152},
}

@inproceedings {
  CKLV13,
  author      = "T.~Colcombet and D.~Kuperberg and C.~L{\"o}ding and M.~Vanden
                Boom",
  title       = "{Deciding the Weak Definability of B{\"u}chi Definable Tree
                Languages}",
  booktitle   = confCSL # "13",
  series      = seriLIPIcs # "23",
  publisher   = publLeibniz,
  pages       = "215-228",
  year        = "2013",
  doi         = "10.4230/LIPIcs.CSL.2013.215"
}

@article {
  CS93,
  author      = "R.~Cleaveland and B.~Steffen",
  title       = "{A Linear-Time Model-Checking Algorithm for the
                Alternation-Free Modal mu-Calculus}",
  journal     = jourFMSD,
  volume      = "2",
  number      = "2",
  publisher   = publSpringer,
  pages       = "121-147",
  year        = "1993",
  doi         = "10.1007/BF01383878"
}

@inproceedings {
  CV14,
  author      = "F.~Carreiro and Y.~Venema",
  title       = "PDL inside the $\mu$-Calculus: A Syntactic and an
                Automata-Theoretic Characterization",
  booktitle   = confAIML # "14",
  publisher   = publCP,
  pages       = "74-93",
  year        = "2014"
}

@article {
  Dam94,
  author      = "M.~Dam",
  title       = "{CTL* and ECTL* as Fragments of the Modal $\mu$-Calculus}",
  journal     = jourTCS1,
  volume      = "126",
  number      = "1",
  publisher   = publElsevier,
  pages       = "77-96",
  year        = "1994",
  doi         = "10.1016/0304-3975(94)90269-0"
}

@inproceedings{
Dan84,
  title={Propositional dynamic logic with strong loop predicate},
  author={Danecki, Ryszard},
  booktitle={International Symposium on Mathematical Foundations of Computer Science},
  pages={573--581},
  year={1984},
  organization={Springer}
}

@inproceedings {
  DG08a,
  author      = "V.~Diekert and P.~Gastin",
  title       = "{First-Order Definable Languages}",
  booktitle   = "{Logic and Automata: History and Perspectives [in Honor of
                Wolfgang Thomas]}",
  series      = seriTLG # "2",
  publisher   = publAUP,
  pages       = "261-306",
  year        = "2008"
}

@book {
  DGL16,
  author      = "S.~Demri and V.~Goranko and M.~Lange",
  title       = "{Temporal Logics in Computer Science: Finite-State Systems}",
  publisher   = publCUP,
  year        = "2016"
}

@inproceedings {
  EJ91,
  author      = "E.A.~Emerson and C.S.~Jutla",
  title       = "{Tree Automata, muCalculus, and Determinacy}",
  booktitle   = confFOCS # "91",
  publisher   = publIEEECS,
  pages       = "368-377",
  year        = "1991"
}

@inproceedings {
  EL86,
  author      = "E.A.~Emerson and C.L.~Lei",
  title       = "{Efficient Model Checking in Fragments of the Propositional
                muCalculus}",
  booktitle   = confLICS # "86",
  publisher   = publIEEECS,
  pages       = "267-278",
  year        = "1986"
}

@article {
  FL79,
  author      = "M.J.~Fischer and R.E.~Ladner",
  title       = "{Propositional Dynamic Logic of Regular Programs}",
  journal     = jourJCSS,
  volume      = "18",
  number      = "2",
  publisher   = publElsevier,
  pages       = "194-211",
  year        = "1979",
  doi         = "10.1016/0022-0000(79)90046-1"
}

@inproceedings {
  HP78,
  author      = "D.~Harel and V.R.~Pratt",
  title       = "{Nondeterminism in Logics of Programs}",
  booktitle   = confPOPL # "78",
  publisher   = publACM,
  pages       = "203-213",
  year        = "1978"
}

@article {
  HS82,
  author      = "D.~Harel and R.~Sherman",
  title       = "{Looping vs. Repeating in Dynamic Logic}",
  journal     = jourIC2,
  volume      = "55",
  number      = "1-3",
  publisher   = publElsevier,
  pages       = "175-192",
  year        = "1982"
}

@inproceedings {
  HT87,
  author      = "T.~Hafer and W.~Thomas",
  title       = "{Computation Tree Logic CTL* and Path Quantifiers in the
                Monadic Theory of the Binary Tree}",
  booktitle   = confICALP # "87",
  series      = seriLNCS # "267",
  publisher   = publSpringer,
  pages       = "269-279",
  year        = "1987"
}

@article {
  Koz83,
  author      = "D.~Kozen",
  title       = "{Results on the Propositional muCalculus}",
  journal     = jourTCS1,
  volume      = "27",
  number      = "3",
  publisher   = publElsevier,
  pages       = "333-354",
  year        = "1983",
  doi         = "10.1016/0304-3975(82)90125-6"
}

@article {
  KSV06,
  author      = "O.~Kupferman and S.~Safra and M.Y.~Vardi",
  title       = "{Relating Word and Tree Automata}",
  journal     = jourAPAL,
  volume      = "138",
  number      = "1-3",
  publisher   = publElsevier,
  pages       = "126-146",
  year        = "2006"
}

@article {
  KV05,
  author      = "O.~Kupferman and M.Y.~Vardi",
  title       = "{From Linear Time to Branching Time}",
  journal     = jourTOCL,
  volume      = "6",
  number      = "2",
  publisher   = publACM,
  pages       = "273-294",
  year        = "2005",
  doi         = "10.1145/1055686.1055689"
}

@article {
  KVW00,
  author      = "O.~Kupferman and M.Y.~Vardi and P.~Wolper",
  title       = "{An Automata Theoretic Approach to Branching-Time Model
                Checking}",
  journal     = jourJACM,
  volume      = "47",
  number      = "2",
  publisher   = publACM,
  pages       = "312-360",
  year        = "2000",
  doi         = "10.1145/333979.333987"
}

@article {
  Lan69,
  author      = "L.H.~Landweber",
  title       = "{Decision Problems for $\omega$-Automata}",
  journal     = jourMST,
  volume      = "3",
  number      = "4",
  publisher   = publSpringer,
  pages       = "376-384",
  year        = "1969",
  doi         = "10.1007/BF01691063"
}

@incollection {
  Lod21,
  author      = "C.~L{\"o}ding",
  title       = "{Automata on Infinite Trees}",
  booktitle   = "{Handbook of Automata Theory, Volume I - Theoretical
                Foundations}",
  publisher   = publEMSPH,
  pages       = "265-302",
  year        = "2021"
}

@article {
  LS95,
  author      = "F.~Laroussinie and P.~Schnoebelen",
  title       = "{A Hierarchy of Temporal Logics with Past}",
  journal     = jourTCS1,
  volume      = "148",
  number      = "2",
  publisher   = publElsevier,
  pages       = "303-324",
  year        = "1995",
  doi         = "10.1016/0304-3975(95)00035-U"
}

@inproceedings {
  Mos84,
  author      = "A.W.~Mostowski",
  title       = "{Regular Expressions for Infinite Trees and a Standard Form of
                Automata}",
  booktitle   = confSCT # "84",
  series      = seriLNCS # "208",
  publisher   = publSpringer,
  pages       = "157-168",
  year        = "1984"
}

@book {
  MP71,
  author      = "R.~McNaughton and S.~Papert",
  title       = "{Counter-Free Automata}",
  publisher   = publMITP,
  year        = "1971"
}

@inproceedings{
MP89,
  title="{A hierarchy of temporal properties (invited paper, 1989)}",
  author="Z.~Manna and A.~Pnueli",
  booktitle="Proceedings of the ninth annual ACM symposium on Principles of distributed computing",
  pages="377--410",
  year="1990"
}

@article {
  MR03,
  author      = "F.~Moller and A.M.~Rabinovich",
  title       = "{Counting on CTL*: On the Expressive Power of Monadic Path
                Logic}",
  journal     = jourIC1,
  volume      = "184",
  number      = "1",
  publisher   = publElsevier,
  pages       = "147-159",
  year        = "2003",
  doi         = "10.1016/S0890-5401(03)00104-4"
}

@inproceedings {
  MSS86,
  author      = "D.E.~Muller and A.~Saoudi and P.E.~Schupp",
  title       = "{Alternating Automata, the Weak Monadic Theory of Trees and its
                Complexity}",
  booktitle   = confICALP # "86",
  series      = seriLNCS # "226",
  publisher   = publSpringer,
  pages       = "275-283",
  year        = "1984"
}

@article {
  PP95,
  author      = "D.~Perrin and J.~Pin",
  title       = "{Semigroups and Automata on Infinite Words}",
  journal     = jourNATOSSC,
  volume      = "466",
  publisher   = publSpringer,
  pages       = "49-72",
  year        = "1995"
}

@article {
  Rab69,
  author      = "M.O.~Rabin",
  title       = "{Decidability of Second-Order Theories and Automata on Infinite
                Trees}",
  journal     = jourTAMS,
  volume      = "141",
  publisher   = publAMS,
  pages       = "1-35",
  year        = "1969"
}

@incollection {
  Rab70,
  author      = "M.O.~Rabin",
  title       = "{Weakly Definable Relations and Special Automata}",
  booktitle   = "{Studies in Logic and the Foundations of Mathematics}",
  volume      = "59",
  publisher   = publElsevier,
  pages       = "1-23",
  year        = "1970"
}

@article {
  Sch65,
  author      = "M.P.~Sch{\"u}tzenberger",
  title       = "{On Finite Monoids Having Only Trivial Subgroups}",
  journal     = jourIC1,
  volume      = "8",
  number      = "2",
  pages       = "190-194",
  year        = "1965",
  doi         = "10.1016/S0019-9958(65)90108-7"
}

@article {
  Str82,
  author      = "R.S.~Streett",
  title       = "{Propositional Dynamic Logic of Looping and Converse is
                Elementarily Decidable}",
  journal     = jourIC2,
  volume      = "54",
  number      = "1-2",
  publisher   = publElsevier,
  pages       = "121-141",
  year        = "1982",
  doi         = "10.1016/S0019-9958(82)91258-X"
}

@inproceedings {
  Str85,
  author      = "R.S.~Streett",
  title       = "{Fixpoints and Program Looping: Reductions from the
                Propositional Mu-Calculus into Propositional Dynamic Logics of
                Looping}",
  booktitle   = confLP # "85",
  series      = seriLNCS # "193",
  publisher   = publSpringer,
  pages       = "359-372",
  year        = "1985",
  doi         = "10.1007/3-540-15648-8_27"
}

@inproceedings {
  Tho87,
  author      = "W.~Thomas",
  title       = "{On Chain Logic, Path Logic, and First-Order Logic over
                Infinite Trees}",
  booktitle   = confLICS # "87",
  publisher   = publIEEECS,
  pages       = "245-256",
  year        = "1987"
}

@incollection {
  Tho97,
  author      = "W.~Thomas",
  title       = "{Ehrenfeucht Games, the Composition Method, and the Monadic
                Theory of Ordinal Words}",
  booktitle   = "{Structures in Logic and Computer Science: A Selection of
                Essays in Honor of A.~Ehrenfeucht}",
  publisher   = publSpringer,
  pages       = "118-143",
  year        = "1997"
}

@inproceedings{Pin84,
  author       = {Jean{-}Eric Pin},
  editor       = {Maurice Nivat and
                  Dominique Perrin},
  title        = {Star free omega-languages and first order logic},
  booktitle    = {Automata on Infinite Words, Ecole de Printemps d'Informatique Th{\'{e}}orique,
                  Le Mont Dore, France, May 14-18, 1984},
  series       = {Lecture Notes in Computer Science},
  volume       = {192},
  pages        = {56--67},
  publisher    = {Springer},
  year         = {1984},
  url          = {https://doi.org/10.1007/3-540-15641-0\_23},
  doi          = {10.1007/3-540-15641-0\_23},
  bibsource    = {dblp computer science bibliography, https://dblp.org}
}

\newpage
\appendix



\section{Proofs of \texorpdfstring{\cref{sct:lpdl}}{Section \ref{sct:lpdl}}}

\subsection{Proof of \texorpdfstring{\cref{thm:dpdl=mcl}}{Theorem \ref{thm:dpdl=mcl}}}

\dpdlmcl*

\begin{proof}
    The translation from \MCL to \DPDL is easily derived from known results. \mbox{\cite[Section 5]{HT87}} proves that \MCL is equivalent to \ECTLs, an extension of the branching-time logic \CTLs. Since \ECTLs can be translated into \DPDL \mbox{\cite[Section 10]{Dam94}}, it immediately follows that \MCL is at most as expressive as \DPDL. 
    
    For the other direction, it suffices to provide a standard inductive translation from \DPDL into \MCL. We introduce two translation functions, $f_x$ and $g_{x,y,X}$. The function $f_x$ depends on a free first-order variable $x$, while $g_{x,y,X}$ depends on two first-order variables and an additional free monadic second-order variable $X$ (restricted to chains by \MCL). The function $f_x$ is used to translate $\Delta$\PDL formulae, as follows:
\begin{itemize}
    \item $f_x(a) = a(x)$; \quad \lipicsitem $f_x(\neg \varphi) = \neg f_x(\varphi)$;
    \item $f_x(\varphi_1 \otimes \varphi_2) = f_x(\varphi_1) \otimes f_x(\varphi_2)$, for $\otimes \in \{\land, \lor\}$;
    \item $f_x(\langle \rho \rangle \varphi) = \exists X \exists y \left( x \in X \land y \in X \land \forall z (z \in X \leftrightarrow (x \le z \land z \le y)) \land g_{x,y,X}(\rho) \land f_y(\varphi) \right)$;
    \item $f_x(\Delta (\rho)) \!=\! \exists X \exists Y \Big( Y \!\subseteq\! X \land x \!\in\! X \land \forall z \!\in\! X (x \!\le\! z) \land x \!\in\! Y \land \forall y \!\in\! Y \exists w \!\in\! Y (y \!\le\! w \land g_{y,w,X}(\rho)) \Big)$;
\end{itemize}
while $g_{x,y,X}$ is used to translate $\DPDL$ programs, as follows, where $child(x,y)$ means that $y$ is a child of $x$:
\begin{itemize}
\item $g_{x,y,X}(\bullet) = child(x,y)$; \quad \lipicsitem $g_{x,y,X}(\varphi?) = (x = y \land f_x(\varphi))$;
    \item $g_{x,y,X}(\rho_1 + \rho_2) = g_{x,y,X}(\rho_1) \lor g_{x,y,X}(\rho_2)$; 
    \item $g_{x,y,X}(\rho_1 ; \rho_2) = \exists z \in X ( g_{x,z,X}(\rho_1) \land g_{z,y,X}(\rho_2) )$;
    \item $g_{x,y,X}(\rho^*) = \forall Z \Big( ( Z \!\subseteq\! X \land x \!\in\! Z \land \forall z \!\in\! X \forall w \!\in\! X ((z \in Z \land g_{z,w,X}(\rho)) \rightarrow w \!\in\! Z) ) \rightarrow y \!\in\! Z \Big)$.
\end{itemize}
The soundness of this translation is routine.
\end{proof}

\subsection{Proof of \texorpdfstring{\protect\cref*{thm:mudpdl=dpdl}}{Theorem \protect\ref*{thm:mudpdl=dpdl}}}

Before proving \cref{thm:mudpdl=dpdl}, we introduce the main tool we will use, i.e., \emph{Hesitant Parity Tree automata} (\HPT). 

\subparagraph{Alternating parity automata.} 
Given a set $X$, we think of its elements as \emph{atoms} and we denote by $\mathcal{B}^+(X)$ 
the set of positive Boolean formulae over $X$. An \emph{Alternating Parity Tree automaton} (\APT) is a tuple 
$\mathcal{A} = \langle Q, \Sigma, \delta, q_I, \Omega \rangle$, where $Q,\Sigma,q_I$ are as usual, $\Omega: Q \rightarrow \mathbb{N}$ is a colouring function
and $\delta$ is a transition function from $Q \times \Sigma$ to $\mathcal{B}^+(\{\Diamond, \square\} \times Q)$. 

Let $t$ be a $\Sigma$-tree.
We will slightly abuse our definition of a tree, and we will consider candidate runs of $\mathcal{A}$ on $t$ to be \emph{unranked}, \emph{unordered} trees possibly with leaves, i.e., trees in which 
every node has an arbitrary but finite set of children. Moreover, candidate runs are trees labelled over the infinite alphabet 
$Q\times\Dom(t)$, associating with each node a state of $\mathcal{A}$ and a corresponding 
node in $t$. Intuitively, a labelling $(q,v)$ of a node of a candidate run represents a copy of the automaton 
that reads an input node $v$ with state $q$. Let $r$ be an unranked tree labeled over $Q\times\Dom(t)$. 
We define the satisfaction relation between a $(q,v)$-labelled node $u$ of $r$ and a positive Boolean 
formula in $\mathcal{B}^+(\{\Diamond,\square\}\times Q)$ as follows:
\begin{itemize}
    \item $u \models (\Diamond, q')$ if $v$ has a child $v'$ in $t$ and $u$ has a child $u'$ labelled by $(q',v')$;
    \item $u \models (\square, q')$ if for every child $v'$ of $v$ in $t$, there is a child $u'$ of $u$ labelled by $(q',v')$.
\end{itemize}
The satisfaction relation $\models$ is naturally extended to the Boolean constants $\top$ and $\bot$ and
to every positive Boolean combination of atoms. We then say that $r$ is a run on $t$ if:
\begin{enumerate}
    \item the root of $r$ is labelled by $(q_I, \epsilon_t)$, namely, by the initial state of $\mathcal{A}$ and by the root of $t$;
    \item for every $(q,v)$-labelled node $u$ of $r$, $u \models \delta(q, \sigma)$, where $\sigma$ is the label of $v$ in $t$.
\end{enumerate}
Concerning condition (2), we observe that this requirement strictly forbids a tree from being a valid run if it contains any node satisfying $\bot$.
Finally, a run $r$ is \emph{accepting} if every maximal path $\pi$ in it is either finite (ending in a leaf, which corresponds to reaching $\top$) or 
it is infinite and the minimal color of the states appearing infinitely often along $\pi$ is \emph{even}. We say that a $\Sigma$-tree $t$ 
is accepted by $\mathcal{A}$ if $\mathcal{A}$ admits an accepting run on $t$.

\subparagraph{Hesitancy.}
An \emph{Alternating Parity} automaton, \APT is \emph{hesitant} (\HPT) if its state space can be partitioned into a sequence of components $Q_1, ..., Q_k$
in such a way that for every $q\in Q_i$ and every $\sigma \in \Sigma$, 
$\delta(q, \sigma)$ can only contain atoms with states in $\bigcup_{j\le i} Q_j$,
and each component satisfies one of the 
following conditions for every $q,q'\in Q_i$ and $\sigma \in \Sigma$:
\begin{itemize}
    \item \emph{existential component}: all
  $Q_i$-atoms in $\delta(q,\sigma)$ are of the form $(\Diamond,q')$, and there
  is at most one $Q_i$-atom in each clause of the disjunctive normal form of
  $\delta(q,\sigma)$; moreover, there exists at most one even color $e \in \mathbb N$ and at most one odd color $o \in \mathbb N$ such that every state in $Q_i$ is colored either $e$ or $o$, with $e < o$;
    \item \emph{universal component}:  all
  $Q_i$-atoms in $\delta(q,\sigma)$ are of the form $(\square,q')$, and there
  is at most one $Q_i$-atom in each clause of the conjunctive normal form of
  $\delta(q,\sigma)$; moreover, there exists at most one even color $e \in \mathbb N$ and at most one odd color $o \in \mathbb N$ such that every state in $Q_i$ is colored either $e$ or $o$, with $e > o$;
\end{itemize}

Observe that the above 
restrictions on colors 
mean that existential 
components have a 
B\"uchi acceptance 
condition while 
universal components 
have a coB\"uchi 
acceptance condition. 

\begin{proposition} [\cite{BBMP24}] \label{prp:mclhpt}
    \MCL is as expressive as \HPT.
\end{proposition}

Next, we introduce the notion of linearisation of components.

\subparagraph{Linearisation.}
We will describe a linearisation
operation that transforms any component of an \HPT $\mathcal{A}$ into an 
$\omega$-word automaton that reads annotated inputs. 
The idea is to simulate the path of a run of $\mathcal{A}$ that stays inside a given
component by a suitable $\omega$-word automaton, with either Büchi or coBüchi acceptance conditions
and non-determinism used either existentially or universally depending on the type of component, 
and at the same time encode the subruns of $\mathcal{A}$ that branch off the path by a suitable 
annotation of the input.

Let $\mathcal{A} = \langle Q, \Sigma, \delta, q_I, \Omega \rangle$ be an \HPT
and let $q$ be a state that belongs to a component $Q_i$, 
according to some partition witnessing hesitancy of $\mathcal{A}$.
Further let $B$ be the set of atoms from $\{\Diamond, \square\} \times (Q\setminus \{Q_i, Q_{i+1}, \dots, Q_n\})$, 
namely, with states in components strictly lower than $Q_i$.
The \emph{linearisation} of $\mathcal{A}$ from $q$ is defined as the 
$\omega$-word automaton $\mathcal{A}^q = \langle Q_i \uplus \{q_{\mathrm{exit}}\}, \Sigma \times 2^B, \delta', q, \Omega'_{Q_i}\rangle$ obtained from $\mathcal{A}$ 
by restricting the state set to $Q_i$ and adding a fresh sink state $q_{\mathrm{exit}}$,
declaring $q$ to be the new initial state,
annotating the input letters with subsets $V \in 2^B$, representing a \emph{complete valuation} of the lower-component atoms holding at the current node,
and redefining the transition function $\delta'$ and the coloring function $\Omega'_{Q_i}$ by a case distinction, as follows:
\begin{itemize}
    \item If $Q_i$ is an existential component, then $\Omega'_{Q_i}$ matches $\Omega$ on $Q_i$ and assigns the unique even color of $Q_i$ to $q_{\mathrm{exit}}$, if there is one, or a fresh even color otherwise. The transition function is defined as:
          \begin{enumerate}
            \item for all $q'\in Q_i\cup\{q_{\mathrm{exit}}\}$, 
                  $\delta'(q',(\sigma,V))$ contains $q_{\mathrm{exit}}$ 
                  iff $q' = q_{\mathrm{exit}}$ 
                  or the disjunctive normal form of $\delta(q',\sigma)$ contains 
                  a clause of the form $\bigwedge C'$ without any $Q_i$-atoms and $V \models \bigwedge C'$;
            \item for all $q',q''\in Q_i$,
                  $\delta'(q',(\sigma,V))$ contains $q''$ iff
                  the disjunctive normal form of $\delta(q',\sigma)$ contains
                  a clause of the form $(\Diamond, q'') \land \bigwedge C'$ and $V \models \bigwedge C'$.
          \end{enumerate}
          Observe that $\mathcal{A}^q$ acts as an \NBW, where $q_{\mathrm{exit}}$ serves as an \emph{accepting sink} for paths that successfully discharge their obligations to lower components.
    \item If $Q_i$ is a universal component, then $\Omega'_{Q_i}$ matches $\Omega$ on $Q_i$ and assigns the unique odd color of $Q_i$ to $q_{\mathrm{exit}}$, if there is one, or a fresh odd color otherwise. The transition function is defined as:
          \begin{enumerate}
            \item for all $q'\in Q_i\cup\{q_{\mathrm{exit}}\}$, 
                  $\delta'(q',(\sigma,V))$ contains $q_{\mathrm{exit}}$ 
                  iff $q' = q_{\mathrm{exit}}$ 
                  or the conjunctive normal form of $\delta(q',\sigma)$ contains 
                  a clause of the form $\bigvee C'$ without any $Q_i$-atoms and $V \not\models \bigvee C'$;
            \item for all $q',q''\in Q_i$,
                  $\delta'(q',(\sigma,V))$ contains $q''$ iff
                  the conjunctive normal form of $\delta(q',\sigma)$ contains
                  a clause of the form $(\square, q'') \vee \bigvee C'$ and $V \not\models \bigvee C'$.
          \end{enumerate}
          Observe that $\mathcal{A}^q$ acts as a \UCW. Whenever a clause is satisfied by the valuation ($V \models \bigvee C'$), no transitions are generated, acting as a successful termination of that universal branch. Conversely, $q_{\mathrm{exit}}$ serves as a \emph{rejecting sink}, trapping runs that fail to satisfy a lower-component obligation.
\end{itemize}
Observe that, since states in existential (resp., universal) components can only be colored by at most one even and one odd color, with the even one being smaller (resp., bigger), it follows that the linearisation of existential (resp., universal) components employs a B\"uchi (resp., coB\"uchi) acceptance condition. Finally, we interpret the nondeterminism of the linearisation of an existential (resp., universal) component existentially (resp., universally). Thus, the linearisation of an existential component is an \NBW, while the linearisation of a universal component is a \UCW.

We will prove through linearisation that \HPT can be translated into \Lmudpdl, assuming familiarity with $\omega$-regular expressions.

\begin{lemma} \label{prp:hptmudpdl}
    For every \HPT $\mathcal{A}$, there is an equivalent \Lmudpdl formula $\varphi_\mathcal{A}$.
\end{lemma}

\begin{proof}
    Fix an \HPT $\mathcal{A} = \langle Q, \Sigma, \delta, q_I, \Omega \rangle$. For each $\theta \in \mathcal{B}^+(\{\Diamond, \square\} \times Q)$ and $q \in Q$, we construct \Lmudpdl formulae $\varphi_\theta$ and $\varphi_q$ such that $\Lang(\mathcal{A}_\theta) = \Lang(\varphi_\theta)$ and $\Lang(\mathcal{A}_q) = \Lang(\varphi_q)$, where $\mathcal{A}_\theta$ and $\mathcal{A}_q$ are obtained by setting the transition from a fresh root to $\theta$ and stating that the new root is $q$, respectively. Clearly, $\varphi_{q_I}$ is the desired formula $\varphi_\mathcal{A}$. The translation of formulae in $\mathcal{B}^+(\{\Diamond, \square\} \times Q)$ is standard:
    \begin{itemize}
        \item $\varphi_\top =\top$; \quad \lipicsitem $\varphi_\bot = \bot$;
        \item $\varphi_{\theta_1 \otimes \theta_2} = \varphi_{\theta_1} \otimes \varphi_{\theta_2}$, for $\otimes \in \{\land, \lor\}$;
        \item $\varphi_{(\bigcirc, q)} = \bigcirc \varphi_q$, for $\bigcirc \in \{\Diamond, \square\}$.
    \end{itemize}
    We translate the states $q \in Q$ by induction on the topological order of the components of $\mathcal{A}$:
    \begin{itemize}
    \item Let $q$ belong to an existential component $Q_i$. Consider its linearisation $\mathcal{A}^q$, which is an \NBW over the alphabet $\Sigma \times 2^B$. For any atom $c = (\bigcirc, q') \in B$, since $q'$ belongs to a strictly lower component, the inductive hypothesis guarantees the existence of an equivalent \Lmudpdl formula $\varphi_{q'}$. Following the base translation rules, we denote by $\varphi_c$ the well-defined formula $\bigcirc \varphi_{q'}$. For any $\Sigma$-tree $t$ and node $v \in \Dom(t)$, let $\sigma(v) \in \Sigma$ denote the label of $v$, and let 
    $V(v) = \{ c \in B \mid t, v \models \varphi_c \}$
    denote the complete valuation of lower-component atoms holding at $v$. For any infinite path $\pi = v_0 v_1 \dots$ in $t$ starting from the root, we define its annotated trace as $w_\pi = (\sigma(v_0), V(v_0))(\sigma(v_1), V(v_1))\dots \in (\Sigma \times 2^B)^\omega$.
    
    \begin{proposition} \label{prp:auttree}
        A tree $t$ is accepted by $\mathcal{A}_q$ iff there exists an infinite path $\pi$ in $t$ starting from the root such that the annotated trace $w_\pi$ is accepted by the \NBW $\mathcal{A}^q$.
    \end{proposition}
    \begin{proof}
        If $\mathcal{A}_q$ accepts $t$, there is an accepting run tree $r$. By hesitancy, along any maximal path in $r$, either $Q_i$-states appear infinitely often (with minimum color $e$), or the run leaves $Q_i$ at some node $v_K$ via a transition containing only lower-component atoms (or $\top$). In the former case, the projection of this run path onto $t$ yields a path $\pi$ whose annotated trace $w_\pi$ is accepted by staying in $Q_i$. In the latter case, the transition at $v_K$ satisfies $V(v_K) \models \bigwedge C'$, sending $\mathcal{A}^q$ to $q_{\mathrm{exit}}$, where it loops forever on $w_\pi$ with even color $e$. Conversely, any accepting run of $\mathcal{A}^q$ on $w_\pi$ directly induces an accepting run of $\mathcal{A}_q$ on $t$ by stitching the lower-component runs guaranteed by the valuation $V(v_k)$.
    \end{proof}

    Next, we exploit the equivalence of \NBW with $\omega$-regular expressions \cite{BK08} to obtain an $\omega$-regular expression $E_{\mathcal{A}^q}$ over $\Sigma \times 2^B$ equivalent to $\mathcal{A}^q$. By \cite[Theorem 10.1.8]{DGL16}, $E_{\mathcal{A}^q}$ translates into an equivalent linear-time $\mu$-calculus formula $\psi_{\mathcal{A}^q}$ in negation normal form. Crucially, by \cite[Lemma 10.2.4]{DGL16}, $\psi_{\mathcal{A}^q}$ is \emph{separated}: in every subformula $\psi' \land \psi''$, at least one conjunct does not contain the next modality $\bigcirc$.
    
    Consequently, $w_\pi$ is accepted by $\mathcal{A}^q$ if and only if $w_\pi \models \psi_{\mathcal{A}^q}$. For each symbol $(\sigma, V) \in \Sigma \times 2^B$, we define the test formula:
    \[
    \chi_{(\sigma, V)} = \bigwedge_{a \in \sigma} a \land \bigwedge_{a \notin \sigma} \neg a \land \bigwedge_{c \in V} \varphi_c \land \bigwedge_{c' \in B \setminus V} \neg \varphi_{c'},
    \]
    where each $\neg \varphi_{c'}$ is in negation normal form. Notice that for any node $v$ of $t$, $t, v \models \chi_{(\sigma, V)}$ holds if and only if $\sigma = \sigma(v)$ and $V = V(v)$.
    
    Now let $\widehat{\psi_{\mathcal{A}^q}}$ be the branching formula obtained from $\psi_{\mathcal{A}^q}$ by replacing every $\bigcirc$ modality with $\Diamond$, and let $\varphi_q = \widehat{\psi_{\mathcal{A}^q}}[(\sigma, V) / \chi_{(\sigma, V)}]$ be the formula obtained by substituting each letter $(\sigma, V)$ with $\chi_{(\sigma, V)}$.
    
    \begin{proposition}
        A tree $t$ is accepted by $\mathcal{A}_q$ iff $t \models \varphi_q$.
    \end{proposition}
    \begin{proof}
        By \cite[Lemma 10.2.5]{DGL16}, substituting $\bigcirc$ with $\Diamond$ in a separated linear-time formula evaluates whether there exists a path whose atomic trace satisfies the linear specification. Since $\chi_{(\sigma, V)}$ uniquely characterises the label and lower-component valuation at each node, $t \models \varphi_q$ iff there exists a path $\pi$ in $t$ such that $w_\pi \models \psi_{\mathcal{A}^q}$, which by Proposition \ref{prp:auttree} is equivalent to $t \in \Lang(\mathcal{A}_q)$.
    \end{proof}
    
    Since $\psi_{\mathcal{A}^q}$ results from translating an \NBW, it has alternation-depth at most 2 of the form $\nu X.\mu Y. \gamma$, by \cite[Lemma 10.2.5]{DGL16}, and is intuitively prefixed by only an existential path quantifier, $\widehat{\psi_{\mathcal{A}^q}}$ only contains $\Diamond$ modalities. Moreover, since $\psi_{\mathcal{A}^q}$ is separated, any conjunction $\psi' \land \psi''$ contains a non-modal conjunct that evaluates to a closed sentence $\chi_{(\sigma, V)}$ without free fixpoint variables. Thus, the substitution only creates conjunctions of the form $\psi_Y \land \varphi$, adhering strictly to the grammar of \Lmudpdl. Hence, $\varphi_q$ is a valid \Lmudpdl formula.
    
    \item If $q$ belongs to a universal component $Q_i$, we dualise the automaton to make the component existential, apply the translation above, and negate the resulting formula (pushed to negation normal form). The details are standard and follow \cite[Section 5]{BBMP24}. \qedhere
    \end{itemize}
\end{proof}

For the other direction, we will prove that it is possible to translate any \Lmudpdl formula into an \HPT.

\begin{lemma} \label{prp:mudpdlhpt}
    For every \Lmudpdl formula $\varphi$, there is an equivalent \HPT $\mathcal{A}_\varphi$.
\end{lemma}

\begin{proof}
    We first account for the usual translation of modal $\mu$-calculus into \APT, see \cite[Theorem 4.8]{KVW00}. We will just re-write the usual translation to make this paper self-contained. For any \Lmu formula $\lambda X. \gamma$ (where $\lambda \in \{\mu, \nu\})$, we define its unfolding as $u(\lambda X. \gamma) = \gamma [\lambda X. \gamma / X]$, i.e., the formula $\gamma$ in which every occurrence of $X$ is replaced by the formula $\lambda X. \gamma$. We define the closure of a given \Lmu formula $\varphi$ in negation normal form, denoted $cl(\varphi$) as the union of its subformulae and the unfoldings of its fixpoint subformulae. Following \cite{KVW00}, we define a function \spli: $\mathcal{B}^+(\{\Diamond, \square\} \times cl(\varphi))\rightarrow \mathcal{B}^+(\{\Diamond, \square\} \times cl(\varphi))$:
    \begin{itemize}
    \item $\spli (\top)= \top$;\quad \lipicsitem $\spli (\bot)=\bot$;
    \item $\spli (\theta_1 \otimes \theta_2) = \spli (\theta_1) \otimes \spli (\theta_2)$, for $\otimes \in \{\land, \lor\}$;
    \item $\spli ((\bigcirc, \psi)) = (\bigcirc, \psi)$, for $\psi$ of the form $a, \neg a, \Diamond \gamma, \square \gamma, \mu X.\gamma$ and $\nu X. \gamma$, and $\bigcirc \in \{\Diamond, \square\}$;
    \item $\spli ((\bigcirc, \psi_1 \otimes \psi_2)) = \spli ((\bigcirc, \psi_1)) \otimes \spli ((\bigcirc, \psi_2))$, for $\otimes \in \{\land, \lor\}$ and $\bigcirc \in \{\Diamond, \square\}$.
\end{itemize}
    This function will let us avoid the use of $\epsilon$-transition in the transition function. Given an \Lmu sentence $\varphi$, and a subformula $\psi \in cl(\varphi)$, we define the fixpoint type of $\psi$, denoted $\lambda_\varphi(\psi)$, as follows:
    \begin{itemize}
        \item if $\psi$ is a fixpoint formula of the form $\lambda' X. \gamma$, for $\lambda' \in \{\mu, \nu\}$, then $\lambda_\varphi(\psi) = \lambda'$;
        \item otherwise, let $\xi$ be the innermost fixpoint subformula of $\varphi$ which has $\psi$ as a strict subformula. If $\xi$ exists, $\lambda_\varphi(\psi) = \lambda_\varphi(\xi)$; if it does not, $\lambda_\varphi(\psi) = \mu$.
    \end{itemize}
    Then, we define the alternation level of $\psi$ in $\varphi$, denoted by $al_\varphi(\psi)$, as follows:
    \begin{itemize}
        \item $al_\varphi(\psi) = 1$, if $\psi$ is a sentence;
        \item otherwise, let $\xi = \lambda' Y. \gamma'$ be the innermost fixpoint subformula of $\varphi$ which has $\psi$ as a strict subformula. Then, if $\psi$ is a fixpoint formula of the form $\lambda X. \gamma''$, $Y$ is free in $\psi$, and $\lambda_\varphi(\psi) \neq \lambda'$, $al_\varphi(\psi) = al_\varphi(\xi) +1$. Otherwise, $al_\varphi(\psi) = al_\varphi(\xi)$.
    \end{itemize}
    Finally, given an \Lmu sentence $\varphi$, we define an \APT $\mathcal{A}_\varphi = \langle cl(\varphi), \Sigma, \delta, \varphi, \Omega \rangle$, where for every $\sigma \in \Sigma$, the transition function $\delta$ is defined as follows:
    \begin{itemize}
    \item $\delta(a, \sigma) = \top$, if $a \in \sigma$; \quad \lipicsitem $\delta(a, \sigma) = \bot$, if $a \notin \sigma$;
    \item $\delta(\neg a, \sigma) = \top$, if $a \notin \sigma$; \quad \lipicsitem $\delta(\neg a, \sigma) = \bot$, if $a \in \sigma$;
    \item $\delta(\psi_1 \otimes \psi_2, \sigma) = \spli (\delta(\psi_1,\sigma) \otimes \delta(\psi_2, \sigma))$, for $\otimes \in \{\land, \lor\}$;
    \item $\delta(\bigcirc \psi, \sigma) = \spli((\bigcirc, \psi))$, for $\bigcirc \in \{\Diamond, \square\}$;
    \item $\delta (\lambda X. \gamma, \sigma) = \spli (\delta(u (\lambda X. \gamma), \sigma))$, for $\lambda \in \{\mu, \nu\}$.
\end{itemize}
    while the coloring function $\Omega$ is defined as follows: for every subformula $\psi$ of alternation level $i$, we define $\Omega(\psi) = 2i - 1$, if $\lambda_\varphi(\psi) = \mu$ and $\Omega(\psi) = 2i$, otherwise. \cite[Theorem 4.8]{KVW00} guarantees that this is a sound translation of an \Lmu sentence $\varphi$ into an \APT. Now, we will show that if the same construction is applied to an \Lmudpdl formula, the resulting automaton is an \HPT. The syntax of \Lmudpdl in negation normal form is the following, where $a \in AP$:
    \begin{align*}
\varphi &::=\;
  a
  \mid
  \neg a
  \mid
  \varphi \lor \varphi
   \mid
  \varphi \land \varphi
  \mid
  \Diamond \varphi
   \mid
  \square \varphi
   \mid
  \mu X. \psi_{\{X\}}
   \mid
  \nu X. \psi_{\{X\}}
  \mid
  \mu X. \chi_{\{X\}}
   \mid
  \nu X. \chi_{\{X\}}
\\
\psi_V &::=\;
  X \in V
  \mid
  \varphi
  \mid
  \psi_V \lor \psi_V
  \mid
  \psi_V \land \varphi
  \mid
  \Diamond \psi_V
   \mid
  \mu Y. \psi_{V\cup\{Y\}}
  \\
\chi_V &::=\;
  X \in V
  \mid
  \varphi
   \mid
  \chi_V \lor \varphi
  \mid
  \chi_V \land \chi_V
  \mid
  \square \chi_V
   \mid
  \nu Y. \chi_{V\cup\{Y\}}
\end{align*}
Now, consider an automaton $\mathcal{A}_\varphi = \langle cl(\varphi), \Sigma, \delta, \varphi, \Omega \rangle$, obtained by applying the above procedure to an \Lmudpdl formula $\varphi$ (which must be a sentence, by construction). We define the transition graph induced by $\mathcal{A}_\varphi$ as the graph whose vertices are states in $cl(\varphi)$, and the edges are defined by the transition function $\delta$. Namely, there is an edge from the state $\psi_1$ to the state $\psi_2$ if $(\bigcirc, \psi_2) \in \delta(\psi_1, \sigma)$, for some $\sigma \in \Sigma$ and $\bigcirc \in \{\Diamond, \square\}$. Then, in the transition graph induced by the automaton, a cycle, i.e., a non-trivial strongly connected component (SCC), exists iff a state transitions to a subformula that eventually unfolds a fixed-point variable bound within that same component. To prove that the state space of $\mathcal
A_\varphi$ can be partitioned into existential and universal components, we must show that the provided grammar prevents mutual recursion between existential and universal syntaxes. According to the grammar, a fixed-point binder starts at the $\varphi$ grammar and must enter either a $\psi_V$ component or a $\chi_V$ component. Consider an SCC originating from a $\psi_V$ component. The syntax imposes that the variables in $V$, which correspond to the $Q_i$-atoms of the current component in the automaton, can only be referenced through the rules $\psi_V \lor \psi_V$, $\psi_V \land \varphi$, $\Diamond \psi_V$, and $\mu Y. \psi_{V\cup\{Y\}}$. The only way to introduce dual structural operators (such as $\square$ or general $\land$) is by using the rule that transitions to a $\varphi$ subformula. However, the $\varphi$ grammar does not allow free variables and any fixed-point variable used inside a $\varphi$ component is bound within it. Since a $\varphi$ subformula cannot contain any free variables from the $\psi_V$ component in which it is contained, transitioning to $\varphi$ implies that it is not possible to return back to the $\psi_V$ component. This transition moves the automaton to a lower SCC in the graph. Consequently, it is impossible for an SCC to mix $\psi_V$ derivations with $\chi_V$ derivations. Every non-trivial SCC is then generated by only one of the two blocks. Since an SCC generated by a $\psi_V$ component is completely isolated from $\varphi$ transitions returning to it, it is evaluated solely through its internal rules. The recursive $\psi_V$ states, meaning the states staying in the component, appear on both sides of the disjunction but only on one side of the conjunction, and they are always prefixed by $\Diamond$. If one transforms the transition function for these states into disjunctive normal form, this structural asymmetry implies that there is at most one $Q_i$-atom in each clause of the disjunctive normal form, respecting the definition of existential components. Symmetrically, any SCC originating from a $\chi_V$ component is entirely isolated from $\psi_V$ rules. Its recursive variables appear on both sides of a conjunction but only on one side of a disjunction, and they are always prefixed by $\square$. If one transforms this into conjunctive normal form, then there must be at most one $Q_i$-atom in each clause of the conjunctive normal form, fulfilling the definition of a universal component. Therefore, simply partitioning the graph into its maximal SCCs and topologically sorting them yields an ordered sequence $Q_1, \dots, Q_k$ of components, ensuring that every component respects either the definition of existential or universal components. This obviously holds only because the input is assumed to be a \Lmudpdl formula. 

To discuss the acceptance condition, observe a property of \Lmudpdl formulae: any formula generated by the top grammar $\varphi$ is a sentence. Now, consider an existential component $Q_i$ generated as above described. Consider the case in which $Q_i$ corresponds to a formula $\psi$ starting with an outer fixpoint binding $\lambda X. \gamma$ generated by the $\varphi$ grammar, with $\gamma$ being generated by the $\psi_V$ grammar. The other existential cases are trivial. Since $\lambda X. \gamma$ is generated by the $\varphi$ grammar, it is a sentence, and its alternation level is $al_\psi(\lambda X. \gamma) = 1$. Clearly, if $\lambda = \mu$, then $\Omega(\lambda X. \gamma) = 1$, otherwise $\Omega(\lambda X. \gamma) = 2$. Now, if $\gamma$ contains a least fixpoint subformula $\mu Y. \gamma'$ with a free occurrence of $X$, then $al_\psi(\mu Y. \gamma') = 1$, if $\lambda = \mu$, and $al_\psi(\mu Y. \gamma') = 2$, otherwise. As a consequence, $\Omega(\mu Y. \gamma') = 1$, if $\Omega(\lambda X. \gamma) = 1$, and $\Omega(\mu Y. \gamma') = 3$, otherwise. All the non-fixpoint subformulae then inherit the fixpoint types and colors of their enclosing fixpoints, ensuring that no new colors are introduced. This clearly respects the B\"uchi condition imposed on existential components, and a symmetric argument would show that universal components employ a coB\"uchi condition, implying that any \Lmudpdl can be translated into an equivalent \HPT.
\end{proof}

Finally, we can conclude.

\mudpdl*

\begin{proof}
    By \cref{prp:hptmudpdl} and \cref{prp:mudpdlhpt}, it follows that \Lmudpdl is as expressive as \HPT. By \cite{BBMP24}, \HPT are as expressive as \MCL, which is in turn as expressive as \DPDL, by \cref{thm:dpdl=mcl}. Consequently, \Lmudpdl is as expressive as \DPDL.
\end{proof}

\subsection{Proof of \texorpdfstring{\protect\cref*{thm:lpdlintoaf}}{Theorem \protect\ref*{thm:lpdlintoaf}}} \label{subsct:lpdlintoaf}

\lpdlintoaf*

\begin{proof}
To formally support the inductive steps involving variables, we temporarily extend the source syntax of \LPDL state formulae with a set of variables $X \in \Var$, which are interpreted according to an assignment $\eta: \Var \to 2^{\Dom(t)}$. We define a translation function $f$ by structural induction on these extended \LPDL formulae, adapting the standard \PDL translation to include the $\langle \rho \rangle^+$ operator and the newly introduced parameters.
\begin{itemize}
    \item $f(a) = a$; \quad \lipicsitem $f(X) = X$; \quad \lipicsitem $f(\neg \varphi) = \neg f(\varphi)$;
    \quad \lipicsitem $f(\varphi_1 \lor \varphi_2) = f(\varphi_1) \lor f(\varphi_2)$;
    \item $f(\langle \bullet \rangle \varphi) = \Diamond f(\varphi)$; \quad \lipicsitem $f(\langle \varphi_1?\rangle \varphi_2) = f(\varphi_1) \land f(\varphi_2)$;
    \item $f(\langle \rho_1 + \rho_2 \rangle \varphi) = f(\langle \rho_1\rangle \varphi) \lor f(\langle \rho_2\rangle\varphi)$;
    \quad \lipicsitem $f(\langle \rho_1\rho_2\rangle \varphi) = f(\langle\rho_1\rangle \langle\rho_2\rangle\varphi)$;
    \item $f(\langle \rho^*\rangle \varphi) = \mu X. f(\varphi) \lor f(\langle \rho \rangle X)$;
    \item $f(\langle \bullet\rangle^+ \varphi) = f(\langle \bullet \rangle \varphi)$; \quad \lipicsitem $f(\langle \varphi_1?\rangle^+ \varphi_2) = f(\langle \varphi_1? \rangle \varphi_2)$;
    \item $f(\langle \rho_1 + \rho_2 \rangle^+ \varphi) = f(\langle \rho_1\rangle^+ \varphi) \lor f(\langle \rho_2\rangle^+\varphi)$;
    \quad \lipicsitem $f(\langle \rho_1\rho_2\rangle^+ \varphi) = f(\langle\rho_1\rangle^+\langle\rho_2\rangle^+\varphi)$;
    \item $f(\langle\rho^*\rangle^+\varphi) = \nu X. f(\varphi) \lor f(\langle\rho\rangle^+ X)$.
\end{itemize}

Observe that, given that $\Loop(\rho)$ is equivalent to $\langle \rho\rangle^+ \bot$, we can define $f(\Loop(\rho)) =f(\langle \rho \rangle^+ \bot)$. We will make use of this shortcut in the subsequent proof. 
We will prove that, for every pointed tree $(t,u)$, every assignment $\eta$, and every extended \LPDL formula $\varphi$:
\begin{center}
    $(t,u), \eta \models \varphi$ iff $(t,u), \eta \models f(\varphi)$
\end{center}
The proof proceeds by structural induction on the complexity of extended \LPDL formulae, where the complexity is measured lexicographically by the size of the programs and the size of the state formulae. This ensures that an extended formula combining a strict subprogram and a propositional variable, such as $\langle \rho \rangle^+ X$, has strictly smaller complexity than $\langle \rho^* \rangle^+ \varphi$. The soundness of the standard \PDL part of the translation follows from the inductive hypothesis and standard results, such as those in \cite[Section 4.1]{EL86}. Therefore, it suffices to prove the soundness of the translation for the $\langle \rho \rangle^+$ modality. 

The base cases, where $\rho = \bullet$ and $\rho = \varphi?$, are trivial. Furthermore, by \cite[Lemma 1]{HP78}, the modalities distribute over union and concatenation as follows:
\begin{center}
   $ \langle \rho_1 + \rho_2 \rangle^+ \varphi \leftrightarrow \langle \rho_1 \rangle^+ \varphi \lor \langle \rho_2 \rangle^+ \varphi \qquad  \text{and} \qquad 
    \langle \rho_1 \rho_2 \rangle^+ \varphi \leftrightarrow \langle \rho_1 \rangle^+ \langle \rho_2 \rangle^+ \varphi$
\end{center}
This establishes the soundness of the translation for these two inductive steps. Consequently, the only remaining case to verify is the translation $f(\langle \rho^* \rangle^+ \varphi)$. We will make use of the following equivalence, which is routine to prove:
\begin{center}
    $\langle \rho^*\rangle^+ \varphi \leftrightarrow \varphi \lor \langle \rho\rangle^+\langle \rho^*\rangle^+ \varphi$
\end{center}
Since $f(\langle \rho^* \rangle^+ \varphi)= \nu X. f(\varphi) \lor f(\langle \rho\rangle^+ X)$, we aim to prove the following, for every pointed tree $(t,u)$ and every assignment $\eta$:
\begin{center}
    $(t,u),\eta \models \langle \rho^*\rangle^+ \varphi$ iff $(t,u), \eta \models \nu X. f(\varphi) \lor f(\langle \rho\rangle^+ X)$
\end{center}

We will make use of the standard notion of approximant of an \Lmu greatest fixpoint formula $\nu X. \psi$ \cite[Section 8.2.1]{DGL16}: given a tree $t$, an assignment $\eta$, and an \Lmu greatest fixpoint formula $\nu X. \psi$, we define the ordinal approximant $X^\alpha$ recursively as follows:
\begin{itemize}
    \item $X^0 = \Dom(t)$;
    \item $X^{\alpha+1} = \{ v \in \Dom(t) \mid (t,v), \eta[X \leftarrow X^\alpha] \models \psi\}$;
    \item $X^\iota = \bigcap_{\gamma < \iota} X^\gamma$
\end{itemize}
By the definition of approximants for greatest fixpoints and the Knaster-Tarski theorem, there exists a closure ordinal $\kappa$ such that $X^\kappa = X^{\kappa+1}$. Therefore, we have:
\begin{equation}\tag{$\dagger$}\label{eq:satisfaction-iff-approximants-nu}
(t,u), \eta \models \nu X. f(\varphi) \lor f(\langle \rho \rangle^+ X) \text{ iff there is a closure ordinal } \kappa \text{ such that } u \in X^\kappa.
\end{equation}

Hence, we are going to prove the following statement:
\begin{equation}\tag{$\ddagger$}\label{eq:approximants-iff-exprAndFormula-lpdl}
(t,u),\eta \models \langle \rho^* \rangle^+ \varphi \text{ iff there is a closure ordinal } \kappa \text{ such that } u \in X^\kappa
\end{equation}

We prove now \eqref{eq:approximants-iff-exprAndFormula-lpdl} by separating the two directions:
\begin{itemize}
    \item $\Rightarrow$. We will prove by transfinite induction on the ordinal $\beta$ that for every node $v \in \Dom(t)$, if $(t,v),\eta \models \langle \rho^* \rangle^+ \varphi$, then $v \in X^\beta$. Consequently, evaluating this claim at our specific node $u$ implies that there is a closure ordinal $\kappa$ such that $u \in X^\kappa$:
\begin{itemize}
    \item $\beta = 0$. Since $X^0 = \Dom(t)$, it trivially follows that $v \in X^0$;
    \item $\beta = \alpha +1$. By the established \LPDL equivalence, $(t,v),\eta \models \langle \rho^* \rangle^+ \varphi$ implies $(t,v),\eta \models \varphi \lor \langle \rho \rangle^+ \langle \rho^* \rangle^+ \varphi$.
We proceed by case distinction on the satisfied disjunct:
\begin{itemize}
    \item Suppose $(t,v),\eta \models \varphi$. By the outer structural inductive hypothesis on $\varphi$, this implies $(t,v), \eta \models f(\varphi)$. Since $X$ does not appear free in $f(\varphi)$, the update of $\eta(X)$ is useless for its satisfaction, from which it follows $(t,v), \eta[X \leftarrow X^\alpha] \models f(\varphi)$ and consequently $(t,v), \eta[X \leftarrow X^\alpha] \models f(\varphi) \lor f(\langle \rho \rangle^+ X)$. Therefore, $v \in X^{\alpha+1}$.
    \item Suppose $(t,v),\eta \models \langle \rho\rangle^+\langle \rho^*\rangle^+ \varphi$. By the semantics of extended \LPDL, this means either $(t,v),\eta \models \langle \rho\rangle \langle \rho^*\rangle ^+ \varphi$ or $(t,v),\eta \models \Loop(\rho)$. Recall that the latter is equivalent to $(t,v),\eta \models \langle \rho \rangle ^+ \bot$:
    \begin{itemize}
        \item Suppose $(t,v),\eta \models \langle \rho\rangle\langle \rho^*\rangle^+ \varphi$. Then, there exists a node $v'$ reachable from $v$ via the program $\rho$ such that $(t,v'), \eta \models \langle \rho^* \rangle^+ \varphi$. By the transfinite inductive hypothesis applied to this reached node $v'$, we have $v' \in X^\alpha$. Since $v$ reaches $v'$ via $\rho$ and $v' \in X^\alpha$, it follows from the outer structural inductive hypothesis (evaluating the extended \LPDL formula $\langle \rho \rangle^+ X$ via the assignment $\eta[X \leftarrow X^\alpha]$) that $(t,v), \eta[X \leftarrow X^\alpha] \models f(\langle \rho \rangle^+ X)$. This implies $(t,v), \eta[X \leftarrow X^\alpha] \models f(\varphi) \lor f(\langle \rho \rangle^+ X)$, and thus, by the definition of the approximant, we can conclude $v \in X^{\alpha+1}$. 
        \item Suppose $(t,v),\eta \models \langle\rho\rangle^+ \bot$. By the outer structural inductive hypothesis on the smaller formula $\langle \rho \rangle^+ \bot$, $(t,v), \eta \models f(\langle \rho \rangle^+ \bot)$. Since the variable $X$ does not appear in $\langle \rho \rangle^+ \bot$, the satisfaction of its translation is independent of the assignment of $X$. Thus, we have $(t,v), \eta[X \leftarrow X^\alpha] \models f(\langle \rho \rangle^+ \bot)$. In \Lmu, the semantics of formulae with positive occurrences of variables are monotonic with respect to set inclusion. The logical constant $\bot$ denotes the empty set $\emptyset$, which is trivially a subset of the approximant $X^\alpha$, regardless of the ordinal $\alpha$. Due to this monotonicity, replacing $\bot$ with the larger set $X^\alpha$ preserves satisfaction. Therefore, $(t,v), \eta[X \leftarrow X^\alpha] \models f(\langle \rho \rangle^+ \bot)$ implies $(t,v), \eta[X \leftarrow X^\alpha] \models f(\langle \rho \rangle^+ X)$, which in turn implies $(t,v), \eta[X \leftarrow X^\alpha] \models f(\varphi) \lor f(\langle \rho\rangle^+ X)$. Thus $v \in X^{\alpha+1}$.
    \end{itemize}
\end{itemize}
    \item $\beta = \iota$. By the transfinite inductive hypothesis, $v \in X^\gamma$ for all $\gamma < \iota$. By definition, $v \in \bigcap_{\gamma < \iota} X^\gamma = X^\iota$.
\end{itemize}
\item $\Leftarrow$. Recall that $(t,v),\eta \models \langle \rho \rangle^+ \psi$ iff $(t,v),\eta \models \langle \rho \rangle \psi$ or $(t,v),\eta \models \Loop(\rho)$, for a given pointed tree $(t,v)$ and formula $\psi$. We will make use of $\Loop(\rho)$ and $\Delta(\rho)$ as shortcuts for the semantic conditions they enforce. Assume that $u \in X^\kappa$ for some closure ordinal $\kappa$. According to the Knaster-Tarski theorem, the fixpoint is reached at this ordinal, meaning $X^\kappa = X^{\kappa+1}$. Consequently, $u$ must also belong to $X^{\kappa+1}$. By the definition of the approximant, this implies that $(t,u), \eta [X\leftarrow X^\kappa] \models f(\varphi) \lor f(\langle \rho \rangle^+ X)$ holds. We evaluate this disjunction by constructing a path. Starting from $u_0 = u \in X^\kappa$, we iteratively build a sequence of nodes $u_0, u_1, \dots$ in $t$ satisfying $u_i \in X^\kappa$ as follows. At any node $u_i \in X^\kappa$, we know $(t,u_i), \eta [X\leftarrow X^\kappa] \models f(\varphi) \lor f(\langle \rho \rangle^+ X)$:
\begin{itemize}
    \item if $(t,u_i), \eta [X\leftarrow X^\kappa] \models f(\varphi)$, the sequence terminates at $u_i$;
    \item if $(t,u_i), \eta [X\leftarrow X^\kappa] \models f(\langle \rho \rangle^+ X)$, by the outer structural inductive hypothesis (which applies since the formula $\langle \rho \rangle^+ X$ is strictly smaller than $\langle \rho^* \rangle^+ \varphi$ under the lexicographic measure), the translation is sound. Thus, $(t,u_i)$ satisfies the semantics of the extended \LPDL formula $\langle \rho \rangle^+ X$ under the parameter assignment mapping $X$ to $X^\kappa$. This implies that either:
    \begin{enumerate}
        \item $(t,u_i),\eta[X \leftarrow X^\kappa] \models \Loop(\rho)$, in which case the sequence terminates at $u_i$; or
        \item $(t,u_i), \eta[X \leftarrow X^\kappa] \models \langle \rho \rangle X$, meaning there exists a node $u_{i+1}$ such that $(u_i, u_{i+1}) \in \mathcal{R}(\rho, t)$ and $u_{i+1} \in X^\kappa$. In this case, we append $u_{i+1}$ to the sequence and continue the process.
    \end{enumerate}
\end{itemize}
By following this construction, the resulting sequence falls into one of three mutually exclusive cases:
\begin{enumerate}
    \item The sequence is finite and terminates at some node $u_n$ because $(t,u_n), \eta [X\leftarrow X^\kappa] \models f(\varphi)$. Since $X$ does not appear free in $\varphi$, this is equivalent to $(t,u_n), \eta \models f(\varphi)$. By the outer structural inductive hypothesis, $(t,u_n), \eta \models \varphi$. Since $(u_i, u_{i+1}) \in \mathcal{R}(\rho, t)$ for all $0 \le i < n$, we have $(u_0, u_n) \in \mathcal{R}(\rho^*, t)$. Hence, $(t,u_0),\eta \models \langle \rho^* \rangle \varphi$. By the semantics of the $\langle \rho^* \rangle^+$ operator, this implies $(t,u_0),\eta \models \langle \rho^* \rangle^+ \varphi$.
    \item The sequence is finite and terminates at some node $u_n$ because $(t,u_n),\eta[X\leftarrow X^\kappa] \models \Loop(\rho)$. Similar to the case above, the construction guarantees that $(u_0, u_n) \in \mathcal{R}(\rho^*, t)$. Therefore, $(t,u_0),\eta \models \langle \rho^* \rangle \Loop(\rho)$. By the semantics of the $loop$ operator for the Kleene star, $(t,u_0),\eta \models \langle \rho^* \rangle \Loop(\rho)$ implies $(t,u_0),\eta \models \Loop(\rho^*)$. Since $(t,u_0),\eta \models \Loop(\rho^*)$, the semantics of $\langle \rho^* \rangle^+$ yield $(t,u_0),\eta \models \langle \rho^* \rangle^+ \varphi$.
    \item The sequence is infinite. In this case, we have an infinite sequence of nodes $u_0, u_1, \dots$ starting at $u_0 = u$, such that for every $i \ge 0$, $(u_i, u_{i+1}) \in \mathcal{R}(\rho, t)$. By the definition of the $\Delta$ operator, this is exactly the condition for $(t,u_0),\eta \models \Delta(\rho)$. According to the semantics of $\Loop(\rho^*)$, $(t,u_0),\eta \models \Delta(\rho)$ implies $(t,u_0),\eta \models \Loop(\rho^*)$. Finally, by the semantics of $\langle \rho^* \rangle^+$, this implies $(t,u_0),\eta \models \langle \rho^* \rangle^+ \varphi$.
\end{enumerate}
In all possible cases, we conclude that $(t,u_0),\eta \models \langle \rho^* \rangle^+ \varphi$. Since $u_0 = u$, we have $(t,u),\eta \models \langle \rho^* \rangle^+ \varphi$. \qedhere
\end{itemize}
\end{proof}

\subsection{Proof of \texorpdfstring{\cref{lem:mulpdltolpdlSentences}}{Lemma \ref{lem:mulpdltolpdlSentences}}} \label{subsct:LmuLPDLintoLPDL}


\mulpdltolpdlSentences*

\cref{lem:mulpdltolpdlSentences} trivially follows from the following lemma.

\begin{lemma} [name=, restate=mulpdltolpdlOpenFormulas]\label{lem:mulpdltolpdlOpenFormulas}
The following claims hold:
    \begin{enumerate}
        \item For every \Lmulpdl formula $\varphi$, there is an equivalent \LPDL formula $f(\varphi)$.
        \item Let $V$ be a set of variables and $\gamma$ be an \Lmulpdl formula generated from the non-terminal $\chi_V$. Then, there exists a $V$-free \LPDL formula $\psi$, a subset $S \subseteq V$, and a family of $V$-free \LPDL programs $\{ \rho_X \mid X \in S \}$ such that
        \[
            \gamma \leftrightarrow \psi \lor \bigvee\nolimits_{\!\!X \in S} \langle \rho_X\rangle^+ X,
        \]
        where $X$ in the right-hand side is treated as an 
        atomic proposition.
        \item Let $V$ be a set of variables and $\gamma$ be an \Lmulpdl formula generated from the non-terminal $\psi_V$. Then, there exists a $V$-free \LPDL formula $\psi$, a subset $S \subseteq V$, and a family of $V$-free \LPDL programs $\{ \rho_X \mid X \in S \}$ such that
        \[
            \gamma \leftrightarrow \psi \lor \bigvee\nolimits_{\!\!X \in S} \langle \rho_X\rangle X,
        \]
        where $X$ in the right-hand side is treated as an 
        atomic proposition.
    \end{enumerate}
\end{lemma}

\begin{proof}
    The proofs of the items are by structural, mutual induction on the formulae. 
    \begin{enumerate}
        \item The cases for atomic propositions, Boolean connectives, and standard modalities follow straightforwardly from the inductive hypothesis.  It remains only to address the fixpoint operators. Consider a greatest fixpoint formula of the form $\nu X. \chi_{\{X\}}$. Since $\chi$ is generated by the $\chi_{\{X\}}$ grammar, we can use the inductive hypothesis (item 2) to rewrite it into the normal form $\psi \lor \langle \rho_X \rangle^+ X$, where $X$ is free in neither $\psi$ nor $\rho_X$. The following is then easy to verify: 
        \begin{center}
            $\nu X. \chi_{\{X\}} \leftrightarrow \langle \rho_X^*\rangle^+ \psi$
        \end{center}
        Observe that the equivalence above is also proved in the proof of \cref{thm:lpdlintoaf}.
        A similar reasoning yields the translation of a formula of the form $\mu X. \psi_{\{X\}}$, by exploiting item 3 of this Lemma.
        \item We will proceed by case distinction.
        \begin{itemize}
            \item $\gamma = X$. This is straightforward, as we can define:
            \begin{center}
                $\gamma \leftrightarrow \bot \lor \langle \top?\rangle^+ X$.
            \end{center}
            \item $\gamma = \varphi$. By definition of the grammar, $\varphi$ does not contain any variable from $V$, hence we can choose $\psi = \varphi$ and $S = \emptyset$, yielding $\gamma \leftrightarrow \varphi \lor \bot$.
            \item The cases for conjunction, disjunction and modality follow straightforwardly by the inductive hypothesis.
            \item $\gamma = \nu Y. \chi_{V \cup \{ Y\}}$. We can apply the inductive hypothesis on $\chi_{ V \cup \{Y\}}$, which yields
            \begin{center}
                $\underbrace{\chi_{V \cup\{Y\}} \leftrightarrow \psi' \lor \bigvee_{X \in V'} \langle \rho'_X\rangle^+ X}_{\text{IH on $\chi_{V\cup\{Y\}}$}}$
            \end{center}
            with $\psi'$ and $\rho'_X$ being $V \cup \{Y\}$-free, for every $X \in V'$. Now, we distinguish two cases: either $Y \notin V'$ or $Y \in V'$.

            If $Y \notin V'$, then $\chi_{V \cup \{Y\}}$ is equivalent to a formula in which the variable $Y$ does not appear at all. Hence:
            \begin{center}
                $\nu Y. \chi_{V \cup\{Y\}} \leftrightarrow \nu Y. \underbrace{\psi' \lor \bigvee_{X \in V'} \langle \rho'_X\rangle^+ X}_{\text{$Y$-free}} \leftrightarrow \psi' \lor \bigvee_{X \in V'} \langle \rho'_X\rangle^+ X$
            \end{center}
            The second equivalence holds because a fixpoint operator is strictly redundant if its bound variable does not appear free within the formula's matrix.

            If $Y \in V'$, we let $V'' = V' \setminus \{Y\}$ and rewrite the formula obtained above by inductive hypothesis as follows:
            \begin{center}
                $\underbrace{\chi_{V \cup\{Y\}} \leftrightarrow \psi' \lor \bigvee_{X \in V''} \langle \rho'_X\rangle^+ X \lor \langle \rho'_Y \rangle^+ Y}_{\text{IH on $\chi_{V\cup\{Y\}}$ with $Y$ made explicit}}$
            \end{center}
            Now, we make explicit the fixpoint binding:
            \begin{center}
                $\underbrace{\nu Y.}_{\text{The $\nu$-binding of $Y$ corresponds to }} \chi_{V \cup \{Y\}} \leftrightarrow \underbrace{\langle(\rho'_Y)^*\rangle^+ }_{\text{ the Kleene star of $\rho'_Y$}} (\psi' \lor \bigvee_{X\in V''} \langle \rho'_X\rangle^+ X)$
            \end{center}
            and finally distribute the modality on the disjunction:
\begin{center}
    $\nu Y. \chi_{V \cup \{Y\}} \leftrightarrow \underbrace{\langle(\rho'_Y)^*\rangle^+\psi'}_{\psi} \lor \bigvee_{X\in \underbrace{V''}_{S}} \langle \underbrace{(\rho'_Y)^*\rho'_X}_{\rho_X}\rangle^+ X$
\end{center}
finally yielding:
            \begin{center}
    $\nu Y. \chi_{V \cup \{Y\}} \leftrightarrow \psi \lor \bigvee_{X \in S} \langle \rho_X \rangle^+ X$
\end{center}
        \end{itemize}
        \item Analogous to the proof of item 2, see also \cite[Proposition 3.9]{CV14}. \qedhere
    \end{enumerate}
\end{proof}



\section{Proofs of \texorpdfstring{\protect\cref*{sct:lpdlauto}}{Section \protect\ref*{sct:lpdlauto}}} \label{sct:applpdlauto}

\subsection{Proof of \texorpdfstring{\protect\cref*{lem:mulpdltohwt}}{Lemma \protect\ref*{lem:mulpdltohwt}}} \label{sct:appmulpdltohwt}

The following lemma will be 
useful to translate \Lmulpdl 
into an \HWT.

\begin{lemma} [name=,restate=guardmulpdl] \label{lem:guardmulpdl}
    For every \Lmulpdl formula, there is an equivalent guarded \Lmulpdl formula. 
\end{lemma}

\begin{proof}
We will show that the algorithm 
presented in \cite[Section 
8.3.5]{DGL16} outputs a 
\Lmulpdl formula, 
whenever the input is a 
\Lmulpdl formula. We will assume \Lmulpdl formulae to be in negation normal form, i.e., to be generated by the following grammar: 
\begin{align*}
\varphi &::=\;
  a
  \mid
  \neg a
  \mid
  \varphi \lor \varphi
   \mid
  \varphi \land \varphi
  \mid
  \Diamond \varphi
   \mid
  \square \varphi
   \mid
  \mu X. \psi_{\{X\}}
   \mid
  \nu X. \chi_{\{X\}}
  \mid
  \mu X. \xi_{\{X\}}
   \mid
  \nu X. \zeta_{\{X\}}
\\
\psi_V &::=\;
  X \in V
  \mid
  \varphi
  \mid
  \psi_V \lor \psi_V
  \mid
  \psi_V \land \varphi
  \mid
  \Diamond \psi_V
   \mid
  \mu Y. \psi_{V\cup\{Y\}}
  \\
\chi_V &::=\;
  X \in V
  \mid
  \varphi
  \mid
  \chi_V \lor \chi_V
  \mid
  \chi_V \land \varphi
  \mid
  \Diamond \chi_V
   \mid
  \nu Y. \chi_{V\cup\{Y\}}
  \\
\xi_V &::=\;
  X \in V
  \mid
  \varphi
  \mid
  \xi_V \lor \varphi
  \mid
  \xi_V \land \xi_V
  \mid
  \square \xi_V
   \mid
  \mu Y. \xi_{V\cup\{Y\}}
  \\
\zeta_V &::=\;
  X \in V
  \mid
  \varphi
  \mid
  \zeta_V \lor \varphi
  \mid
  \zeta_V \land \zeta_V
  \mid
  \square \zeta_V
   \mid
  \nu Y. \zeta_{V\cup\{Y\}}
\end{align*}

where $a \in AP$ and $V$ is a set of variables.

We recall that, given a 
formula, an occurrence of a 
bound variable $X$ is said to 
be \emph{guarded} if, in the 
syntax tree, the path from its 
binding fixpoint operator to 
this occurrence goes through a 
modality $\Diamond$ or 
$\square$. A formula is 
\emph{guarded} if all such 
variable occurrences are 
guarded. Moreover, we will say 
that an occurrence of a 
variable $X$ is \emph{weakly 
guarded}, if it is not guarded but falls under the 
scope of a modality or a 
fixpoint operator that binds a 
different variable within its 
defining fixpoint formula. 

\begin{example}
    The formula $\mu X. (a \lor \mu Y. (X \land \square Y))$ is not strictly guarded because the path in its syntax tree from the $\mu X$ operator to the occurrence of $X$ does not pass through any modal operator. However, this single occurrence of $X$ is considered \emph{weakly guarded} because it falls under the scope of a different fixpoint operator nested within the matrix of its binding fixpoint.
\end{example}

Given a \Lmulpdl formula $\varphi$, let $\varphi [\psi /X]^{nwg}$ be the formula obtained by replacing each \emph{not weakly guarded} occurrence of $X$ by the formula $\psi$. 

\begin{proposition}  [{\cite[Lemma 8.3.20, 8.3.21]{DGL16}}] \label{prp:notweaklyguard}
    Let $\mu X. \varphi$ and $\nu X. \varphi$ be \Lmu formulae. Then, the following holds:
    \begin{center}
        $\mu X. \varphi [\bot/X]^{nwg} \leftrightarrow \mu X. \varphi$ \quad \text{and} \quad         $\nu X. \varphi [\top/X]^{nwg} \leftrightarrow \nu X. \varphi$ 
    \end{center}
\end{proposition}

Therefore, it is possible to eliminate variable occurrences that fail to be weakly guarded. It is also straightforward to see that \Lmulpdl is closed under the transformation defined in \cref{prp:notweaklyguard}. 

The proof of the following proposition is a straightforward structural induction and is therefore omitted.

\begin{proposition} \label{prp:subinlpdl}
    Let $\Theta \in \{\psi, \chi, \xi, \zeta\}$. If $\gamma$ belongs to $\Theta_{V \cup \{Y\}}$ and $\psi$ belongs to $\Theta_V$, then $\gamma[\psi/Y]$ belongs to $\Theta_V$.
\end{proposition}

Before proceeding, we introduce the $X$-depth parameter. For an unguarded occurrence $o$ of $X$, define its \emph{$X$-depth},
written $d_X(o)$, as the number of fixpoint binders strictly between $\lambda X$ and $o$ along the syntax-tree
path from the binder to the occurrence, provided that this path crosses no modalities. Hence, if $d_X(o) = 0$, $o$ is not even weakly guarded, as above. Otherwise, $d_X(o) > 0$. Suppose $o$ is an unguarded occurrence of $X$ with $d_X(o) > 0$. Let $\lambda Y. \gamma$ be the innermost fixpoint binder strictly between $\lambda X$ and $o$ along the modality-free path to $o$. Now, when we apply the standard fixpoint unfolding:
\[
\lambda Y. \gamma = \gamma[\lambda Y.\gamma/ Y]
\]
two possibilities arise: either every copy of $\lambda Y.\gamma$ introduced by substituting for
an occurrence of $Y$ is placed at a position where $Y$ was guarded in $\gamma$. Hence, that entire copy lies
below a modality. Every occurrence of $X$ contained in such a copy is therefore guarded with
respect to the outer binder $\lambda X$ and requires no further treatment; otherwise, occurrences of X already present in the displayed copy of $\gamma$ lose the
intervening binder $\lambda Y$, implying that their $X$-depth decreases by exactly one. Clearly, by iteratively applying this procedure, it will eventually terminate, either by reaching $d_X(o) = 0$, implying that we can then use \cref{prp:notweaklyguard}, or it will eventually become guarded.

\begin{proposition} \label{prp:guardtransform}
    Given an unguarded \Lmulpdl formula, it is possible to transform it into an equivalent guarded one.
\end{proposition}

\begin{proof}
    It suffices to show how to guard any maximal fixpoint subformula $\lambda X. \gamma$, as applying this to all such subformulae yields a fully guarded formula. 
    We proceed bottom-up on \emph{fixpoint nesting depth}. The base case is trivial. Now, assume inductively that
every proper fixpoint subformula of the formula under consideration has already been transformed
into an equivalent guarded \Lmulpdl formula.

Consider a maximal fixpoint subformula $\lambda X.\gamma$. First eliminate every not even weakly guarded
occurrence of $X$, applying \cref{prp:notweaklyguard}. If unguarded occurrences of $X$ remain, each has positive $X$-depth. Choose one such occurrence
and let $\lambda Y. \gamma'$ be the innermost intervening fixpoint binder along its modality-free path from
$\lambda X$. By the bottom-up induction hypothesis, $Y$ is guarded in $\gamma'$. Replace $\lambda Y.\gamma'$ by its unfolding
$\gamma'[\lambda Y.\gamma'/Y]$. Every occurrence of $X$ in a copy substituted for $Y$ is now below a modality and
hence guarded, while every still unguarded occurrence in the unfolded copy of $\gamma'$ has its $X$-depth
decreased by one. After each unfolding, eliminate any newly not weakly guarded occurrences as above and
repeat. The procedure then terminates with all occurrences of $X$ guarded.

Both transformations preserve \Lmulpdl: substitution of $\bot$ or $\top$ uses closed base formulas,
while unfolding preserves the relevant auxiliary grammar by \cref{prp:subinlpdl}. Hence $\lambda X.\gamma$ is
transformed into an equivalent guarded \Lmulpdl formula. Applying the construction successively to all maximal fixpoint subformulae yields an equivalent
guarded \Lmulpdl
formula for the original input. The construction is effective.\qedhere

\end{proof}

The soundness of the algorithm 
detailed in the proof of 
\cref{prp:guardtransform} is 
established in \cite[Section 
8.3.5]{DGL16}, which 
consequently yields the proof 
of \cref{lem:guardmulpdl}.
\end{proof}

Now, for the reader's convenience, we restate \cref{lem:mulpdltohwt}.

\mulpdltohwt*

\begin{proof}
    By \cref{lem:guardmulpdl}, we can assume the input \Lmulpdl formula $\varphi$ to be guarded. Moreover, we assume $\varphi$ to be in negation normal form, i.e., generated by the following grammar:
    \begin{align*}
\varphi &::=\;
  a
  \mid
  \neg a
  \mid
  \varphi \lor \varphi
   \mid
  \varphi \land \varphi
  \mid
  \Diamond \varphi
   \mid
  \square \varphi
   \mid
  \mu X. \psi_{\{X\}}
   \mid
  \nu X. \chi_{\{X\}}
  \mid
  \mu X. \xi_{\{X\}}
   \mid
  \nu X. \zeta_{\{X\}}
\\
\psi_V &::=\;
  X \in V
  \mid
  \varphi
  \mid
  \psi_V \lor \psi_V
  \mid
  \psi_V \land \varphi
  \mid
  \Diamond \psi_V
   \mid
  \mu Y. \psi_{V\cup\{Y\}}
  \\
\chi_V &::=\;
  X \in V
  \mid
  \varphi
  \mid
  \chi_V \lor \chi_V
  \mid
  \chi_V \land \varphi
  \mid
  \Diamond \chi_V
   \mid
  \nu Y. \chi_{V\cup\{Y\}}
  \\
\xi_V &::=\;
  X \in V
  \mid
  \varphi
  \mid
  \xi_V \lor \varphi
  \mid
  \xi_V \land \xi_V
  \mid
  \square \xi_V
   \mid
  \mu Y. \xi_{V\cup\{Y\}}
  \\
\zeta_V &::=\;
  X \in V
  \mid
  \varphi
  \mid
  \zeta_V \lor \varphi
  \mid
  \zeta_V \land \zeta_V
  \mid
  \square \zeta_V
   \mid
  \nu Y. \zeta_{V\cup\{Y\}}
\end{align*}
where $a \in AP$ and $V$ is a set of variables. 

For any \Lmulpdl formula 
$\lambda X. \gamma$ (where 
$\lambda \in \{\mu, \nu\}$), we 
define its unfolding as 
$u(\lambda X. \gamma) = 
\gamma[\lambda X. \gamma/X]$. 
We then define the closure 
$cl(\varphi)$ as the set 
containing all subformulae of 
$\varphi$, together with the immediate
unfoldings of all its fixpoint 
subformulae.

Finally, we can apply the usual 
translation of the alternation-free $\mu$-calculus into \AWT, 
as done in \cite[Theorem 4.4]{KVW00}. The resulting 
automaton is the \AWT $\mathcal{
A}_\varphi = \langle cl(\varphi), 
2^{AP}, \delta, \varphi, F 
\rangle$. By a slight abuse of
notation, we identify each 
state with its corresponding 
formula in $cl(\varphi)$. 
Before defining the transition 
function $\delta$ and the set 
of final states $F$, we 
introduce the equivalence 
relation $R$ over 
$cl(\varphi)$, defined as 
follows:
\begin{center}
    $\psi_1 R \psi_2$ iff $\psi_1 \in cl(\psi_2)$ and $\psi_2 \in cl(\psi_1)$
\end{center}
Since the input formula $\varphi$ is alternation-free, no equivalence class of $R$ contains both least and greatest fixpoint formulae.  
Consequently, we define $F$ as the set of all formulae in $cl(\varphi)$ whose $R$-equivalence class contains a greatest fixpoint formula.

Finally, we give the formal definition of the transition function:
\begin{itemize}
    \item $\delta(a, \sigma) = \top$, if $a \in \sigma$;
    \quad \lipicsitem $\delta(a, \sigma) = \bot$, if $a \notin \sigma$;
    \item $\delta(\neg a, \sigma) = \top$, if $a \notin \sigma$;
    \quad \lipicsitem $\delta(\neg a, \sigma) = \bot$, if $a \in \sigma$;
    \item $\delta(\psi_1 \otimes \psi_2, \sigma) = \delta(\psi_1, \sigma) \otimes \delta(\psi_2, \sigma)$, where $\otimes \in \{\land, \lor\}$;
    \item $\delta(\bigcirc \psi, \sigma) = (\bigcirc, \psi)$, where $\bigcirc \in \{\Diamond, \square\}$;
    \item $\delta(\lambda X. \psi, \sigma) = \delta(u(\lambda X. \psi),\sigma)$, where $\lambda \in \{\mu, \nu\}$.
\end{itemize}
Note that transitions for variables are unnecessary: since we are evaluating sentences, the unfolding principle guarantees that variables are entirely substituted out and never evaluated directly.

It is known that this construction is sound, by \cite[Theorem 4.4]{KVW00}, and that it yields an \AWT. Indeed, the equivalence relation $R$ partitions the state space $cl(\varphi)$ into a set of equivalence classes, which correspond to the automaton's components. To enforce order between the components we can define a partial order, denoted $\le_R$, over the quotient set $cl(\varphi)/R$. Let us also use the notation $[\psi]_R$ to denote the equivalence class containing $\psi$. For any two equivalence classes $[\psi_1]_R$ and $[\psi_2]_R$, we establish that $[\psi_1]_R \le_R [\psi_2]_R$ iff $\psi_1 \in cl(\psi_2)$. Finally, any equivalence class induced by $R$ is either disjoint from $F$ or entirely contained in $F$, as argued before.

Hence, we just need to check that the \AWT $\mathcal{A}_\varphi$ is also \emph{hesitant}, if the input is a \Lmulpdl formula. This follows directly from the syntactic restrictions of the formula classes, which align with the structural requirements of hesitant components. We will show it explicitly for formulae generated by the $\chi_V$ grammar, the remaining cases being similar.
\begin{proposition}
    Let $[\psi]_R$ be a non-trivial SCCs generated inside a $\chi_V$ block. Then, $[\psi]_R$ forms an existential accepting component in $\mathcal{A}_\varphi$.
\end{proposition}
\begin{proof}
    By definition, $F$ contains 
    exactly those states whose 
    $R$-equivalence class 
    includes a greatest 
    fixpoint formula. The 
    grammar $\chi_V$ restricts 
    the binding of all 
    variables in $V$, which are 
    the variables that induce 
    the equivalence class of 
    $\psi$ in $R$, to greatest 
    fixpoint operators. 
    Consequently, $[\psi]_R$ contains greatest 
    fixpoint formulae, implying 
    that the component is in 
    $F$ and accepting.

    To establish that $[\psi]_R$ forms an existential component, we must show that for any state in $[\psi]_R$, its transition function can be expressed in disjunctive normal form such that every clause contains at most one state belonging to $[\psi]_R$ and each state remaining in $[\psi]_R$ is preceded by $\Diamond$. Consider the syntactic structure of a formula in $\chi_V$, after being put in disjunctive normal form. Syntactically, the grammar restricts internal recursion over the variables in $V$ (which induce the equivalence class $[\psi]_R$) to disjunctions and the $\Diamond$ modality. Conjunctions involving the current component are strictly limited to the form $\chi_V \land \varphi$. Consequently, in the disjunctive normal form of any $\chi_V$ formula, each clause contains at most one subformula belonging to $\chi_V$. While the $\square$ modality and unrestricted conjunctions are allowed within $\chi_V$ via the production rule for $\varphi$, the closed formula $\varphi$ contains no free variables from $V$. Therefore, its evaluation cannot mutually depend on $\psi$. By the definition of the partial order $\le_R$, all subformulae generated within $\varphi$ belong to an equivalence class $C$ such that $C <_R [\psi]_R$. As a result, in the transition function $\delta(\psi, \sigma)$, any universal branching merely pairs at most one state of the current component $[\psi]_R$ with states from strictly lower components. Similarly, any $\square$ modality exclusively appears in front of states in strictly lower components. This guarantees that all universal transitions exit the current equivalence class, leaving $[\psi]_R$ as a purely existential component.
\end{proof}
The same can be proved for formulae generated by $\psi_V$ (corresponding to existential rejecting components), $\xi_V$ (corresponding to universal rejecting components) and $\zeta_V$ (corresponding to universal accepting components). This lets us conclude that $\mathcal{A}_\varphi$ is an \HWT, if the input formula $\varphi$ is a \Lmulpdl formula.  
\end{proof}



\subsection{Proof of \texorpdfstring{\protect\cref*{lem:hwttovect}}{Lemma \protect\ref*{lem:hwttovect}}} \label{sct:apphwtovect}

Before proceeding with the proof of the lemma, we introduce the definition of \emph{vectorial alternation-free $\mu$-calculus}.
The \emph{vectorial alternation-free} $\mu$-calculus (vectorial \AFLmu) \cite{CS93} is generated by the following grammars, with $a \!\in\! AP$ and $X, X_1, \!\dots\!, X_n \!\in\! Var$:
\begin{align*}
\alpha &::= a \mid \neg a \mid X \mid \alpha \lor \alpha \mid \alpha \land \alpha \mid \Diamond \alpha \mid \square \alpha
&& \big\} \text{ Modal formulae} \\
\textbf{X} &::= (X_1, \dots, X_n)
&& \big\} \text{ Vectors of variables} \\
\boldsymbol{\alpha} &::= (\alpha_1, \dots, \alpha_n)
&& \big\} \text{ Vectors of modal formulae} \\
B &::= \mu \textbf{X}. \boldsymbol{\alpha} \mid \nu \textbf{X}. \boldsymbol{\alpha}
&& \big\} \text{ Equational blocks} \\
\mathcal{S} &::= \{ B_1, \dots, B_m \}
&& \big\} \text{ Systems of equational blocks}
\end{align*}

A single equational block $B = \lambda \textbf{X}. \boldsymbol{\alpha}$ is well-formed if the length of the variable vector $\textbf{X}$ matches the length of the formula vector $\boldsymbol{\alpha}$. A full system of blocks $\{B_1, \dots, B_m\}$ is well-formed if:
\begin{enumerate}
    \item the sets of variables defined in the left-hand vectors $\textbf{X}_1, \dots, \textbf{X}_m$ are pairwise disjoint.
    \item the dependency graph of $\mathcal{S}$ is acyclic, where a directed edge exists from block $B_j$ to $B_k$ if a variable bound in $\textbf{X}_k$ occurs freely within the formula vector $\boldsymbol{\alpha}_j$.
\end{enumerate}
The second condition ensures alternation-freeness of the logic. It is folklore that \AFLmu is as expressive as vectorial \AFLmu. 

Given a modal formula 
$\alpha$, the set of nodes in a 
tree $t$ that satisfy $\alpha$ 
under the assignment $\eta$ is 
denoted by $\llbracket \alpha 
\rrbracket^t_\eta$. Then, the 
semantics of a vector of variables (resp., modal formulae) $\textbf{X} = (X_1, \dots, X_n)$ (resp.,  $\boldsymbol{\alpha} = 
(\alpha_1, \dots, \alpha_n)$) is $\llbracket \textbf{X}\rrbracket^t_\eta = \llbracket X_1 \rrbracket^t_\eta \times \dots \times \llbracket X_n \rrbracket^t_\eta$ (resp., $\llbracket \boldsymbol{\alpha}\rrbracket^t_\eta = \llbracket \alpha_1 \rrbracket^t_\eta \times \dots \times \llbracket \alpha_n \rrbracket^t_\eta$). 

Let $\mathit{Dom}(t)$ be the set of nodes in $t$. By distinguishing the vector of bound variables $\textbf{X}$, the formula $\boldsymbol{\alpha}$ induces a monotonic function $F: \mathcal{P}(\mathit{Dom}(t))^n \to \mathcal{P}(\mathit{Dom}(t))^n$ defined by $F(\textbf{S}) = \llbracket \boldsymbol{\alpha} \rrbracket^t_{\eta[\textbf{X} \leftarrow \textbf{S}]}$, where $\textbf{S}$ is an $n$-tuple of sets of nodes and $\eta[\textbf{X} \leftarrow \textbf{S}]$ updates the assignment of each $X_i$ to $S_i$. The semantics of an equational block is then defined via fixpoints: $\llbracket \mu\textbf{X}.\boldsymbol{\alpha} \rrbracket^t_\eta$ is the least fixpoint of $F$, and $\llbracket \nu\textbf{X}.\boldsymbol{\alpha} \rrbracket^t_\eta$ is its greatest fixpoint. Finally, consider a well-formed system of equational blocks $\mathcal{S} = \{B_1, \dots, B_m\}$. Since the dependency graph of $\mathcal{S}$ is acyclic, its blocks can be topologically ordered such that if $B_j$ depends on $B_k$, then $k < j$. The semantics of the entire system $\mathcal{S}$ is defined by sequentially evaluating the blocks along this order. Starting with an initial assignment $\eta_0 = \eta$, the evaluation of each block $B_k = \lambda \textbf{X}_k . \boldsymbol{\alpha}_k$ yields a fixpoint tuple $\textbf{S}_k = \llbracket B_k \rrbracket^t_{\eta_{k-1}}$, which is then used to update the assignment to $\eta_k = \eta_{k-1}[\textbf{X}_k \leftarrow \textbf{S}_k]$. The semantics of the system $\mathcal{S}$, denoted $\llbracket \mathcal{S} \rrbracket^t_\eta$, is the final, fully updated assignment $\eta_m$, which maps every variable defined across all blocks to its corresponding set of satisfying nodes in $t$.

\begin{definition}
    The \emph{vectorial} \Lmulpdl is generated by the following grammars, with $a \in AP$ and $Y, X_1, \dots, X_n \in Var$:
\begin{align*}
\textbf{X} &::= (X_1, \dots, X_n)
&& \big\} \text{ Vectors of variables} \\
\varphi_{\textbf{X}} &::= a \mid \neg a \mid Y \mid \varphi_{\textbf{X}} \lor \varphi_{\textbf{X}} \mid \varphi_{\textbf{X}} \land \varphi_{\textbf{X}} \mid \Diamond \varphi_{\textbf{X}} \mid \square \varphi_{\textbf{X}}
&& \big\} \text{ Base formulae (with } Y \notin \textbf{X} \text{)} \\
\psi_{\textbf{X}} &::= X \mid \varphi_{\textbf{X}} \mid \psi_{\textbf{X}} \lor \psi_{\textbf{X}} \mid \psi_{\textbf{X}} \land \varphi_{\textbf{X}} \mid \Diamond \psi_{\textbf{X}}
&& \big\} \text{ Existential formulae (with } X \in \textbf{X} \text{)} \\
\xi_{\textbf{X}} &::= X \mid \varphi_{\textbf{X}} \mid \xi_{\textbf{X}} \lor \varphi_{\textbf{X}} \mid \xi_{\textbf{X}} \land \xi_{\textbf{X}} \mid \square \xi_{\textbf{X}}
&& \big\} \text{ Universal formulae (with } X \in \textbf{X} \text{)} \\
\boldsymbol{\theta}_{\textbf{X}} &::= (\theta_{\textbf{X},1}, \dots, \theta_{\textbf{X},n}) \quad \text{for } \theta \in \{\psi, \xi\}
&& \big\} \text{ Vectors of formulae} \\
B &::= \mu \textbf{X}. \boldsymbol{\psi}_{\textbf{X}} \mid \nu \textbf{X}. \boldsymbol{\psi}_{\textbf{X}} \mid \mu \textbf{X}. \boldsymbol{\xi}_{\textbf{X}} \mid \nu \textbf{X}. \boldsymbol{\xi}_{\textbf{X}}
&& \big\} \text{ Equational blocks} \\
\mathcal{S} &::= \{ B_1, \dots, B_m \}
&& \big\} \text{ Systems of equational blocks}
\end{align*}
A vectorial \Lmulpdl system is defined as a well-formed vectorial \AFLmu system that satisfies one additional condition: every variable $Y$ occurring freely in the base formulae of a block $B_j$ (i.e., $Y \notin \textbf{X}_j$) must be bound by the left-hand vector $\textbf{X}_k$ of exactly one other block $B_k \in \mathcal{S}$. Consequently, a valid vectorial \Lmulpdl system has no unbound variables.
\end{definition}

It is easy to check that the vectorial \Lmulpdl and \Lmulpdl are equally expressive.

\begin{lemma}[name=,restate=vectmulpdl] \label{lem:vectmulpdl}
    \Lmulpdl is as expressive as the vectorial \Lmulpdl.
\end{lemma}

\begin{proof} 
For the direction from \Lmulpdl to vectorial \Lmulpdl, one simply applies the standard transformation of, e.g., \cite[Section 2, Vectorial syntax]{BW18}, which requires introducing a variable for each subformula and then writing a fixpoint formula in the obvious way.

Let $\iota$ be an \Lmulpdl sentence in negation normal form. We proceed by partitioning subformulae generated by the grammar $\varphi$ and subformulae generated by the four existential/universal grammars. We denote by $M$ the set of maximal subformulae in $\iota$ of the form $\mu X. \psi_{\{X\}}$, $\nu X. \chi_{\{X\}}$, $\mu X. \xi_{\{X\}}$, $\nu X. \zeta_{\{X\}}$. For each $\gamma \in M$,we define $C(\gamma)$ to be the set consisting of $\gamma$ and all its subformulae that are reachable in the syntax tree of $\iota$ without crossing a node generated by the base grammar $\varphi$. At this point, for every formula $\beta \in C(\gamma)$, we introduce a variable $X_\beta$. If $\beta$ is a variable $Z$, we just reuse the variable assigned to the subformula that binds it, meaning that $X_Z = X_{\eta}$, where $\eta = \lambda Z. \dots$ is the fixpoint subformula that binds $Z$. This means that no variable is introduced for a variable in $\iota$ (recall that $\iota$ is a sentence). 

To proceed, given a set of subformulae $C(\gamma)$, we let $\textbf{X} = (X_{\beta_1}, \dots, X_{\beta_n})$ be the vector of all variables assigned to the formulae in $C(\gamma)$. We need to define as many modal formulae as variables in $\textbf{X}$, and we will obtain this by translating the formulae $\beta_1, \dots, \beta_n$ in the obvious way. The resulting formulae $E_1, \dots, E_n$ will be a vector of formulae \textbf{E}. The following holds for every $1 \le i \le n$:
\begin{itemize}
    \item if $\beta_i$ is a variable $Z$, then $E_i = X_Z$; 
    \item if $\beta_i = \alpha_1 \lor \alpha_2$, $E_i = X_{\alpha_1} \lor X_{\alpha_2}$;
    \item if $\beta_i = \alpha_1 \land \alpha_2$, $E_i = X_{\alpha_1} \land X_{\alpha_2}$, for $\alpha_1, \alpha_2 \in C(\gamma)$;
     \item if $\beta_i = \alpha \lor \delta$, where $\delta \notin C(\gamma)$, $E_i = X_{\alpha} \lor X_{\delta}$, for $\alpha_1, \alpha_2 \in C(\gamma)$;
    \item if $\beta_i = \alpha \lor \delta$, where $\alpha \in C(\gamma)$ and $\delta \notin C(\gamma)$, then $E_i = X_{\alpha} \lor \delta'$, where $\delta'$ is obtained from $\delta$ by replacing every maximal fixpoint subformula $\gamma' \in M$ within $\delta$ with its assigned root variable $X_{\gamma'}$;
    \item if $\beta_i = \alpha \land \delta$, where $\alpha \in C(\gamma)$ and $\delta \notin C(\gamma)$, then $E_i = X_{\alpha} \land \delta'$ (with $\delta'$ defined as above);
    \item if $\beta_i = \lambda Z. \alpha$, for $\lambda \in \{\mu, \nu\}$, then $E_i = X_\alpha$. 
\end{itemize}

We can now finally create an equational block $\lambda \textbf{X}. \textbf{E}$, where $\lambda$ matches the outermost fixpoint of $\gamma$, and \textbf{X} and \textbf{E} are defined as described above. It is at this point a routine matter to check that \Lmulpdl formulae of the discussed form can only generate equational blocks compliant with the constraints of vectorial \Lmulpdl. Finally, if the top-level sentence $\iota$ is not a maximal fixpoint subformula in $M$, it is translated directly into a formula $\iota'$ of the vectorial \Lmulpdl base grammar $\varphi_\textbf{X}$, replacing every maximal subformula $\gamma \in M$ with its assigned variable $X_\gamma$. We assign a root variable $X_\iota$ to this top-level formula and encapsulate it in a block $B_{root} = \mu (X_\iota). (\iota')$. If $\iota \in M$, its corresponding block acts directly as $B_{root}$, with $X_\iota$ as its variable. The vectorial system is then assembled as $\mathcal{S} = \{ B_{root}, B_1, \dots, B_m \}$, where $B_1, \dots, B_m$ are the blocks generated from $M$. Under the semantics of vectorial \AFLmu, the evaluation of $\mathcal{S}$ yields a fully updated assignment $\llbracket \mathcal{S} \rrbracket^t_\eta$. By construction, the set of nodes satisfying the original sentence $\iota$ is exactly the set of nodes assigned to the variable $X_\iota$ in $\llbracket \mathcal{S} \rrbracket^t_\eta$.

For the other direction, we have to apply repeatedly the Bekić principle \cite{Bek05}, which works like this:
\begin{center}
$\mu \begin{bmatrix} X \\Y \end{bmatrix} 
. 
\begin{bmatrix} \alpha(X, Y) \\ \beta(X, Y) 
\end{bmatrix} 
= 
\begin{bmatrix}
  \mu X. \alpha (X, \mu Y. \beta(X,Y))\\
  \mu Y. \beta (\mu X. \alpha(X,Y),Y)
\end{bmatrix}.$
\end{center}
The result of the application of the Bekić principle is then a vector of formulae, whose $i$-th coordinate gives the semantics of the $i$-th coordinate of the original vectorial formula. It is then an easy exercise to check that this procedure, applied to a vectorial \Lmulpdl equational block, generates \Lmulpdl formulae, due to the strict constraints of its grammars. To translate a full system $\mathcal{S}$, we just translate the equational blocks in the reverse order of their dependency graph, i.e., starting from the blocks which do not depend on others, and then proceed bottom-up. In this way, we can substitute variables depending on lower blocks with their translation, which has already been computed. The acyclicity of the system guarantees the soundness of this procedure.
\end{proof}

Now, we can proceed with the proof of \cref{lem:hwttovect}, that we restate here for convenience.

\hwttovect*

\begin{proof}
    By \cite[Theorem 3.1]{KV05}, for every \AWT $\mathcal{A}$, it is possible to compute an equivalent vectorial \AFLmu system $\mathcal{S}_\mathcal{A}$. Since \HWT are a subclass of \AWT, this holds also for the class of \HWT. What we must prove is that if the input is an \HWT, then the output will be a vectorial \Lmulpdl system. 

    First, we describe the translation of an \AWT into the vectorial \AFLmu, as in \cite[Theorem 3.1]{KV05}. Let $\mathcal{A} = \langle Q, \Sigma, \delta, q_I, F \rangle$, with $\Sigma = 2^{AP}$. To every state $q \in Q$, we associate a fixpoint variable $X_q$. Moreover, we associate the vectorial \AFLmu formula $\psi_\sigma = \bigwedge_{a \in \sigma} a \land \bigwedge_{a \notin \sigma} \neg a$ to every $\sigma \in \Sigma$, and we translate every formula $\theta$ in $\mathcal{B}^+(\{\Diamond, \square\} \times Q)$ into a vectorial \AFLmu formula $f(\theta)$ by replacing each atom of the form $(\Diamond, q)$ (resp., $(\square, q)$) with the formula $\Diamond X_q$ (resp., $\square X_q$). We use these variables to construct a system $\mathcal{S}_\mathcal{A}$, where each state $q$ induces the following equation:
    \[X_q = \bigvee_{\sigma \in \Sigma} \left( \psi_\sigma \land f(\delta(q,\sigma)) \right) \] 
    Since $\mathcal{A}$ is a weak 
    automaton, each component $Q_i$ 
    in the partition is either 
    fully accepting or fully 
    rejecting. Furthermore, the 
    weakness condition ensures that 
    transitions from a state in 
    $Q_i$ only lead to states in 
    $Q_j$ with $j \le i$. 
    Consequently, any cycle is 
    strictly confined within a 
    single component. This 
    guarantees that there is no 
    mutual recursion between 
    variables belonging to 
    different components, meaning 
    there are no alternating 
    recursive calls between 
    different types of fixpoints. 
    This allows us to map the 
    states directly to \AFLmu by 
    determining the type of 
    fixpoint for each equation 
    block: 
    \begin{itemize}
        \item if $q \in Q_i \subseteq F$, the equation for $X_q$ uses a greatest fixpoint;
        \item if $q \in Q_i \subseteq Q \setminus F$, the equation for $X_q$ uses a least fixpoint.
    \end{itemize}
    The system of equations $\mathcal{S}_\mathcal{A}$ is then structured into blocks of mutually recursive variables that follow the partial order of the partition witnessing weakness of $\mathcal{A}$. The overall translation of the automaton $\mathcal{A}$ is evaluated by taking the solution for the variable $X_{q_I}$, which corresponds to the initial state. By \cite[Theorem 3.1]{KV05}, this translation is sound. Now, we show that if $\mathcal{A}$ is an \HWT, then the output of this translation is a vectorial \Lmulpdl system.

    \begin{proposition}
        If a state $q \in Q$ belongs to an existential accepting component, its associated variable $X_q$ is defined within an equational block of the form $\nu \textbf{X}. \boldsymbol{\psi}_{\textbf{X}}$.
    \end{proposition}
    \begin{proof}
        Let $Q_i$ be an existential accepting component and \textbf{X} be the vector of variables $(X_{q_1}, \dots, X_{q_k})$ corresponding to the states in $Q_i$. Since $\mathcal{A}$ is weak, any transition to a state outside of $Q_i$ must go to a component $Q_j$ where $j < i$. Therefore, for any $q' \notin Q_i$, the variable $X_{q'}$ acts as a free variable $Y \notin \textbf{X}$, which means any formula constructed from these variables belongs to the base grammar $\varphi_{\textbf{X}}$.
        Consider the right-hand side of the equation:
        \[X_q = \bigvee_{\sigma \in \Sigma} \left( \psi_\sigma \land f(\delta(q,\sigma)) \right)\]
        By definition, $\psi_\sigma$ is a Boolean combination of atomic propositions. Hence, it trivially belongs to the base grammar $\varphi_\textbf{X}$.
        On the other hand, we assume $\delta(q,\sigma)$ to be in disjunctive normal form, meaning $\delta(q,\sigma) = \bigvee^k_{l = 1} C_l$, where each clause $C_l$ is a conjunction of atoms. The translation distributes over the disjunction: $f(\delta(q,\sigma)) = \bigvee^k_{l=1} f(C_l)$. By the definition of an existential component, each clause $C_l$ contains at most one $Q_i$-atom, and if it exists, it is of the form $(\Diamond, q')$ with $q' \in Q_i$. All other atoms in $C_l$ are $Q_j$-atoms with $j < i$. Now, consider the translation of the conjunction of all $Q_j$-atoms in $C_l$. Since these atoms refer exclusively to states in strictly lower components, their translations consist entirely of variables that belong to lower equational blocks. Because these variables do not belong to the current component's variable vector \textbf{X}, they act as free variables from the perspective of the current block. Consequently, the translation of this conjunction belongs entirely to the base grammar $\varphi_\textbf{X}$. Finally, for every $C_l$, with $1 \le l \le k$, there are two cases:
        \begin{itemize}
            \item $C_l$ does not contain a $Q_i$-atom: then $f(C_l)$ belongs to $\varphi_\textbf{X}$, since it is a conjunction of atoms containing states of lower components, as argued before. Hence, it is a formula generated by $\psi_\textbf{X}$;
            \item $C_l$ contains exactly one $Q_i$-atom: the atom is $(\Diamond, q')$, by construction. Its translation is $\Diamond X_{q'}$. Since $X_{q'} \in \textbf{X}$, the grammar allows $X_{q'}$, which belongs to $\psi_{\textbf{X}}$, and consequently $\Diamond X_{q'}$ belongs to $\psi_{\textbf{X}}$, too, via the rule $\psi_{\textbf{X}} ::= \Diamond \psi_{\textbf{X}}$. The full translation of the clause is $\Diamond X_{q'} \land f(C_l \setminus \{\Diamond, q'\})$, where $C_l \setminus \{(\Diamond, q')\}$ is the conjunction $C_l$ after the removal of the atom $(\Diamond, q')$. Since $\Diamond X_{q'}$ belongs to $\psi_{\textbf{X}}$ and $f(C_l \setminus \{(\Diamond,q'\})$ belongs to $\varphi_{\textbf{X}}$, their conjunction belongs to $\psi_{\textbf{X}}$ via the rule $\psi_{\textbf{X}} ::= \psi_{\textbf{X}} \land \varphi_{\textbf{X}}$.
        \end{itemize}
        Since every $f(C_l)$ belongs to $\psi_{\textbf{X}}$ and $\psi_{\textbf{X}}$ is closed under disjunction, it follows that $f(\delta(q,\sigma))$ belongs to $\psi_{\textbf{X}}$. We now have $f(\delta(q,\sigma))$ belonging to $\psi_{\textbf{X}}$ and $\psi_\sigma$ belonging to $\varphi_{\textbf{X}}$. By the rule $\psi_{\textbf{X}} ::= \varphi_{\textbf{X}} \land \psi_{\textbf{X}}$, their conjunction $\psi_\sigma \land f(\delta(q,\sigma))$ belongs to $\psi_{\textbf{X}}$. Furthermore, since $\psi_{\textbf{X}}$ is closed under disjunction, the outermost disjunction over all $\sigma \in \Sigma$ also belongs to $\psi_{\textbf{X}}$. Finally, since the component $Q_i$ is accepting by assumption, it corresponds to a greatest fixpoint, meaning it gets translated into a block of the form $\nu \textbf{X}. \psi_\textbf{X}$.
    \end{proof}
    A similar reasoning yields that an existential rejecting component gets translated into an equational block of the form $\mu \textbf{X}.\psi_\textbf{X}$, a universal accepting one into a block of the form $\nu \textbf{X}. \xi_\textbf{X}$ and a universal rejecting one into a block of the form $\mu \textbf{X}. \xi_\textbf{X}$. This implies that, if the input is an \HWT, then the output is a vectorial \Lmulpdl system. Then, by \cref{lem:vectmulpdl}, it follows that any \HWT $\mathcal{A}$ can be translated into an \Lmulpdl formula $\varphi_\mathcal{A}$.  
\end{proof}



\section{Proofs of \texorpdfstring{\cref{sct:lpdldecidable}}{Section \ref{sct:lpdldecidable}}}

\subsection{Proof of \texorpdfstring{\cref{lem:dbwtohwt}}{Lemma \ref{lem:dbwtohwt}}}

\dbwtohwt*

\begin{proof}
    Let $\mathcal{A} = \langle Q, \Sigma, \delta, q_I, F \rangle$ be a \DBW recognising $W$. Then, it is possible to compute an equivalent \emph{universal weak word automaton} (\UWW) $\mathcal{C}$ by taking two disjoint copies of $\mathcal{A}$.
    Intuitively, the first copy follows the unique run of $\mathcal{A}$ forever, and it is accepting. 
    Whenever this run enters a non-final state, the universal automaton $\mathcal{C}$ spawns a branch 
    in the second copy, which checks the local obligation that a final state is reached later. 
    Since the second copy is rejecting, such a branch cannot remain there forever; 
    it is discharged exactly when the run reaches a final state. This simulates the fact that if a language is recognised by a \DBW, then it describes a \emph{recurrence} property, according to the Manna-Pnueli hierarchy \cite{MP89}, meaning that it describes an ``infinitely often'' condition.

    Formally, $\mathcal{C} =    \langle (Q\times \{1\})    \cup ((Q \setminus F)     \times\{2\}), \Sigma,     \delta', (q_I, 1), (Q\times\{1\}) \rangle$, where $\delta'$ is defined as follows:
    \begin{itemize}
    \item if $\delta(q, \sigma) = q' \notin F$, then $\delta'((q, 1), \sigma)$ = $\{(q',1), (q', 2)\}$ and $\delta'((q,2), \sigma) = \{(q', 2)\}$;

    \item if $\delta(q, \sigma) = q' \in F$, then $\delta' ((q,1), \sigma) = \{(q', 1)\}$ and $\delta'((q,2), \sigma) = \emptyset$.
    \end{itemize}
    It is easy to see that $\mathcal{C}$ is a weak automaton, as its state space can be partitioned into the two disjoint copies of $Q$, one consisting entirely of accepting states, and the other one consisting entirely of rejecting states. Additionally, no transition exists from the latter component to the former one, thereby fulfilling the weakness requirement.
    Finally, we can construct the desired \HWT $\mathcal{B}$ by taking the state set, alphabet, initial and final states of $\mathcal{C}$, and by letting the transition function map a state $q \in (Q\times \{1\}) \cup ((Q \setminus F) \times \{2\})$ and a letter $\sigma \in \Sigma$ to $\bigwedge_{q' \in \delta'(q,\sigma)} (\square, q')$. It is routine to verify that $\mathcal{B}$ recognises $\triangle[W]$ and is an \HWT, given that it is weak and both of its components are universal. 
\end{proof}

\subsection{Example of a construction from the proof of \texorpdfstring{\cref{lem:dbwtohwt}}{Lemma \ref{lem:dbwtohwt}}}
\begin{example}
We illustrate the construction of the \UWW $\mathcal{C}$ from $\mathcal{A}$ presented in the above proof by an example.
Consider the $\omega$-regular word language $W$ consisting of words over the alphabet $\{a,b\}$ that contain infinitely many $a$'s. 
The language is presented as the \DBW $\mathcal{A}$ depicted in \cref{fig:dbw}. 
The equivalent \UWW $\mathcal{C}$ constructed from $\mathcal{A}$ is depicted in \cref{fig:uww}.

\begin{figure}[htpb]
    \centering
    
    \begin{subfigure}[b]{0.45\textwidth}
        \centering
        \begin{tikzpicture}[
            shorten >=1pt, 
            node distance=2.4cm,
            on grid, 
            auto, 
            >={Stealth[length=2.5mm, width=2.5mm]},
            thick,
            every state/.style={minimum size=1cm, inner sep=2pt} 
        ]
            \node[state, initial]   (q0)                {$q_0$};
            \node[state, accepting] (q1) [right=of q0]  {$q_1$};

            \path (q0) ++(0,-2cm) node {};

            \path[->]
                (q0) edge [loop above] node {$b$} (q0)
                     edge [bend left=20]  node {$a$} (q1)
                (q1) edge [loop above] node {$a$} (q1)
                     edge [bend left=20]  node {$b$} (q0);
        \end{tikzpicture}
        \caption{A \DBW $\mathcal{A}$.}
        \label{fig:dbw}
    \end{subfigure}
    \hfill
   \begin{subfigure}[b]{0.52\textwidth}
    \centering
    \begin{tikzpicture}[
        shorten >=1pt, 
        node distance=1.8cm, 
        on grid, 
        auto, 
        >={Stealth[length=2.5mm, width=2.5mm]},
        thick,
        every state/.style={minimum size=0.6cm, inner sep=1pt}
    ]
        \node[state, initial, accepting] (q01)                {$(q_0,1)$};
        \node[state, accepting]          (q11) [right=of q01] {$(q_1,1)$};
        
        \node[state]                     (q02) [below=of q01] {$(q_0,2)$};

        \path[->]
            (q01) edge [loop above]    node {$b$} (q01)
                  edge                 node [left] {$b$} (q02)
                  edge [bend left=25]  node {$a$} (q11)
                  
            (q11) edge [loop above]    node {$a$} (q11)
                  edge [bend left=25]  node {$b$} (q01)
                  edge                 node [below right, pos=0.4] {$b$} (q02)
                  
            (q02) edge [loop below]    node {$b$} (q02);
    \end{tikzpicture}
    \caption{The corresponding \UWW $\mathcal{C}$.}
    \label{fig:uww}
\end{subfigure}
    
    \caption{Transformation from a \DBW $\mathcal{A}$ to an equivalent \UWW $\mathcal{C}$.}
    \label{fig:automata_transformation}
\end{figure}
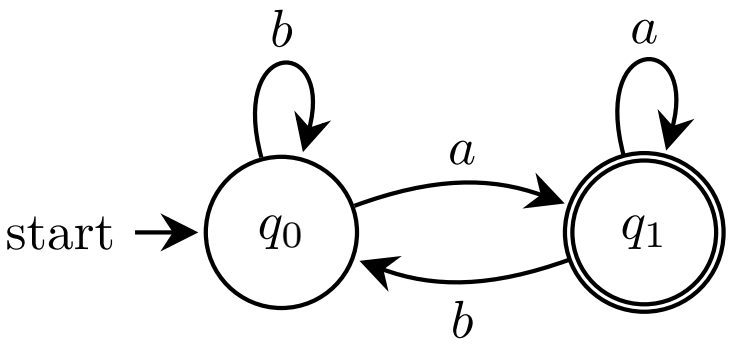
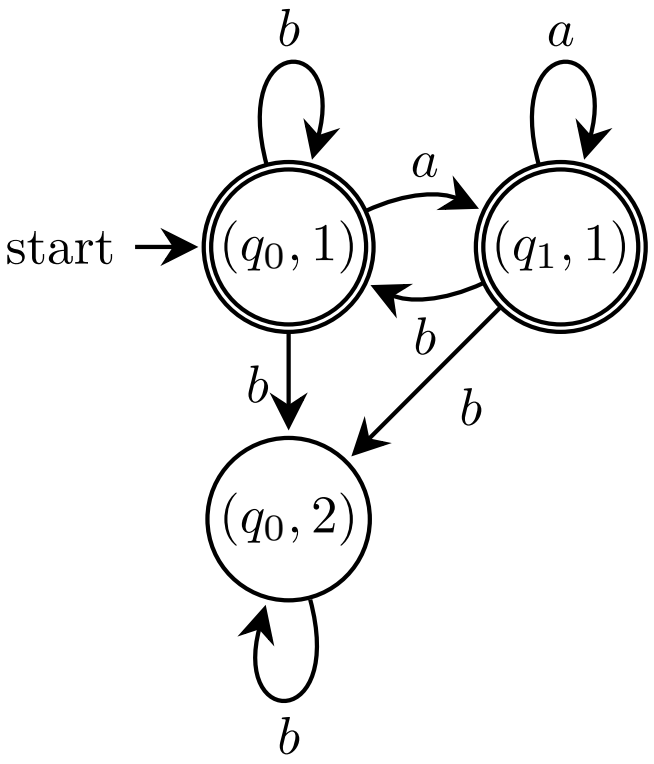
\end{example}



\section{Proofs of \texorpdfstring{\cref{sct:fodecidable}}{Section \ref{sct:fodecidable}}}

\subsection{Proof of \texorpdfstring{\cref{lem:dswtohwtpm}}{Lemma \ref{lem:dswtohwtpm}}}

Before proving the lemma, we formally define the class of counter-free \HTApm. To define this automaton class, we need again the linearisation tool, tailored for this subclass of \HPT.

\subparagraph{Linearisation of \HTApm.}
The idea is completely analogous to the case of linearisation of \HPT, but it is adapted to the setting of \HTApm.

Let $\mathcal{A} = \langle Q, \Sigma, \delta, q_I, F\rangle$ be an \HTApm
and let $q$ be a state that belongs to a component $Q_i$, 
according to some partition witnessing hesitancy of $\mathcal{A}$.
Further, let $B$ be the set of atoms with states from $Q\setminus \{Q_i, Q_{i+1}, \dots, Q_n\}$,
namely with states in components lower than $Q_i$.
The \emph{linearisation} of $\mathcal{A}$ from $q$ is defined as the 
$\omega$-regular word automaton $\mathcal{A}^q$ obtained from $\mathcal{A}$ 
by restricting the state set to $Q_i$, adding a fresh state $q_{\mathrm{exit}}$,
declaring $q$ to be the new initial state,
annotating the input letters with subsets $C$ of $B$,
and redefining the transition function $\delta'$ and the acceptance condition
by a case distinction, as follows:
\begin{itemize}
\item If $Q_i$ is an existential component, then for all $\sigma \in \Sigma$ and
  $C \subseteq B$ the following holds:
          \begin{enumerate}
            \item for all $q'\in Q_i\cup\{q_{\mathrm{exit}}\}$, 
                  $\delta'(q',(\sigma,C))$ contains $q_{\mathrm{exit}}$ 
                  iff $q' = q_{\mathrm{exit}}$ 
                  or
                  the disjunctive normal form of $\delta(q',\sigma)$ contains 
                  a clause of the form $\bigwedge C'$ and $C \models \bigwedge C'$;
            \item for all $q',q''\in Q_i$,
                  $\delta'(q',(\sigma,C))$ contains $q''$ iff
                  the disjunctive normal form of $\delta(q',\sigma)$ contains
                  a clause of the form $(\Diamond, q'') \land \bigwedge C'$  and $C \models \bigwedge C'$.
          \end{enumerate}
          In addition,  $\mathcal{A}^q$ is an \NCW, with $Q_i$ as the set of final states.
    %
        \item If $Q_i$ is a universal component, then for all $\sigma \in
          \Sigma$ and $C \subseteq B$ the following holds:
          \begin{enumerate}
            \item for all $q'\in Q_i\cup\{q_{\mathrm{exit}}\}$, 
                  $\delta'(q',(\sigma,C))$ contains $q_{\mathrm{exit}}$ 
                  iff $q' = q_{\mathrm{exit}}$ 
                  or
                  the conjunctive normal form of $\delta(q',\sigma)$ contains 
                  a clause of the form $\bigvee C'$ and $C \not\models \bigvee C'$;
            \item for all $q',q''\in Q_i$,
                  $\delta'(q',(\sigma,C))$ contains $q''$ iff
                  the conjunctive normal form of $\delta(q',\sigma)$ contains
                  a clause of the form $(\square, q'') \vee \bigvee C'$ and $C \not\models \bigvee C'$.
          \end{enumerate}
          In addition,  $\mathcal{A}^q$ is a \UBW, with $Q_i$ as the set of final states.
\end{itemize}

\subparagraph{Visibility.}
Let $\mathcal{A} = \langle Q,\Sigma,\delta,q_I,F\rangle$ be an \HTApm, 
and let $\theta\in\{\Diamond,\square\} \times Q$.
Recall that we write $\mathcal{A}_\theta$ for the automaton obtained from $\mathcal{A}$ 
by introducing a fresh initial state and by forcing the first transition to be $\theta$, 
independently of the label of the root of the input tree.
We say that a component $Q_i$ of $\mathcal{A}$ is \emph{visible} 
if for every $q\in Q_i$ and every pair of distinct annotations
$C,C'\subseteq B$
that appear in some transitions of the linearisation $\mathcal{A}^q$,
there are atoms $\theta\in C$ and $\theta'\in C'$ for which the tree languages
$\Lang(\mathcal{A}_\theta)$ and $\Lang(\mathcal{A}_{\theta'})$ are complements of each other. 
Accordingly, we say that $\mathcal{A}$ is \emph{visible} if every component is visible. 

\subparagraph{Counter-free \HTApm.} We say that an \HTApm is \emph{counter-free} if it is visible and each of its components is a counter-free word automaton, whenever linearised. A word automaton is counter-free if its syntactic $\omega$-semigroup is aperiodic \cite{DG08a}. As already discussed in the main paper, counter-free \HTApm were proven to be equivalent to \FO in \cite{BDMMP25}. Now we can prove \cref{lem:dswtohwtpm}, which we restate here for convenience.

\dswtohwtpm*

\begin{proof} 
The proof is basically the same as that of \cref{lem:dbwtohwt}. 
Given a \DSW $\mathcal{A} = \langle Q \uplus \{q_{\mathrm{sink}}\}, \Sigma, \delta, q_I, Q\rangle$, 
we first turn it into an equivalent \UWW $\mathcal{C}$, exactly as described in the proof of \cref{lem:dbwtohwt}
(the construction is enabled because \DSW are a special case of \DBW). 
Recall that in this construction the second copy of the automaton's state space 
is restricted to non-final states. Since the sink state $q_{\mathrm{sink}}$ 
is the only state outside $F$, this second copy consists only of $(q_{\mathrm{sink}}, 2)$. 
Consequently, applying the construction directly yields the 
\UWW $\mathcal{C} = \langle ((Q \uplus \{q_{\mathrm{sink}}\}) \times \{1\}) \cup \{(q_{\mathrm{sink}},2)\}, \Sigma, \delta', (q_I, 1), (Q \uplus \{q_{\mathrm{sink}}\}) \times \{1\}\rangle$
that recognises the same language $W$ as $\mathcal{A}$. 
Moreover, for every $\sigma \in \Sigma$, we have $\delta(q_{\mathrm{sink}}, \sigma) = q_{\mathrm{sink}}$ and hence 
$\delta'((q_{\mathrm{sink}},2), \sigma) = \{(q_{\mathrm{sink}},2)\}$.
This implies that if the automaton spawns a process towards the second component, the input is immediately rejected.
%

Next, we construct from $\mathcal{C}$ an \HWT $\mathcal{B}$, by letting the
transition function map, for every letter $\sigma \in \Sigma$, a state $q \in
((Q \uplus \{q_{\mathrm{sink}}\})\times \{1\})$ to $\bigwedge_{q' \in
  \delta'(q,\sigma)} (\square, q')$, as in the proof of \cref{lem:dbwtohwt}, and
state $(q_{\mathrm{sink}},2)$ to $(\diamond, (q_{\mathrm{sink}},2))$.
Clearly, $\mathcal{B}$ is an \HWT, with components $(Q \uplus
\{q_{\mathrm{sink}}\}) \times \{1\}$ and $\{(q_{\mathrm{sink}},2)\}$, that
recognises $\triangle[W]$; moreover, since the former component is accepting and
universal, while the latter is rejecting and existential, $\mathcal{B}$ is, in
fact, an \HTApm.
%
%

A similar reasoning also applies when we start with a counter-free \DSW $\mathcal{A}$.
Indeed, if $\mathcal{A}$ is counter-free, the resulting \HTApm also has a single universal
accepting component.
Its visibility condition is vacuously satisfied, since there are no
lower components.
Moreover, its linearisation is isomorphic to the original \DSW, with
the rejecting sink represented by the exit state of the linearisation.
It is therefore counter-free.
\end{proof}

\subsection{Proof of \texorpdfstring{\protect\cref*{lem:twlemma}}{Lemma \protect\ref*{lem:twlemma}}}



We fix an \HTApm $\mathcal{A}=\langle Q,\Sigma,\delta,q_I,F\rangle$ that recognises a
\WoT language $\triangle[W]$, and we head towards proving that $W$ is
recognised by a \DSW. 
Later we will show how to adapt the proof in the counter-free case.

We are going to use a characterisation of the languages recognised by \DSW\
as those that are topologically closed (\cref{prop:safety-characterization}
below). For $w\in\Sigma^\omega$ and $n\in\mathbb{N}$, let $w(n)$ be the symbol at
position $n$ of $w$, let $w_{\le n}$ be the prefix of $w$ up to position $n$
included, and let $w_{\ge n}$ be the suffix of $w$ starting at position $n$; thus
$w=w_{\le n}\cdot w_{\ge n+1}$. The \emph{topological closure} $\overline{L}$ of a
language $L\subseteq\Sigma^\omega$ is defined as
\[
    \overline{L} ~=~ \{ x\in\Sigma^\omega \::\: \forall n\in\mathbb{N} ~ \exists y\in\Sigma^\omega ~ x_{\le n}\cdot y\in L \}.
\]
Intuitively, this contains every word all of whose prefixes can be prolonged
to words in $L$.

\begin{proposition}[{{\cite[Equation (3.1)]{AS87}}}]\label{prop:safety-characterization}
An $\omega$-regular language $L$ is recognisable by a \DSW precisely when it is
topologically closed, namely, when $\overline{L}\subseteq L$.
\end{proposition}

Thanks to the above characterisation, the desired claim that $W$ is recognised
by a \DSW follows immediately from the next lemma. Indeed, consider an arbitrary
$x\in\overline{W}$.
The lemma provides a tree accepted by $\mathcal{A}$, hence belonging to
$\triangle[W]$, with a branch spelling out $x$. Since every branch of a tree in
$\triangle[W]$ spells out a word of $W$, we get $x\in W$. This shows that
$\overline{W}\subseteq W$, and by \cref{prop:safety-characterization},
$W$ is recognisable by a \DSW.

\begin{lemma}\label{lem:closure}
For every $x\in\overline{W}$, $\mathcal{A}$ accepts some tree that has a branch
spelling out $x$.
\end{lemma}

\begin{proof}
We first introduce additional notation and terminology.
Given $w\in\Sigma^\omega$, we denote by $\triangle[w]$ the full binary tree where
every branch spells out $w$. Note that all subtrees of $\triangle[w]$ at depth $k$
are isomorphic to $\triangle[w_{\ge k}]$. Further let $\mathcal{A}^q$ be the same
automaton $\mathcal{A}$, but with $q$ as initial state, and define
\[
    I_k(w) ~=~ \big\{ q\in Q \::\: \triangle[w_{\ge k}] \in L(\mathcal{A}^q) \big\}.
\]
Intuitively, $I_k(w)$ records the states from which $\mathcal{A}$ accepts the
subtrees of $\triangle[w]$ at depth $k$. In particular, $\mathcal{A}$ accepts
$\triangle[w]$ if and only if $q_I\in I_0(w)$.

Recall that the transition function of $\mathcal{A}$ maps a state and a symbol
to a positive Boolean formula built from atoms in $\{\diamond,\square\}\times Q$.
We assume that every formula $\delta(q,\sigma)$ is in disjunctive normal form,
that is, it is a disjunction of conjunctions of atoms. 
Also recall that 
the definition of hesitancy already refers to this normal form. 
We identify a disjunct $\gamma$ of $\delta(q,\sigma)$
with the set of atoms it contains, and we let $\mathrm{states}(\gamma)$ denote the
set of states that occur in the atoms of $\gamma$. In these terms, a node $u$ of a
run labelled by $(q,v)$ satisfies $\delta(q,\sigma)$, where $\sigma$ is the label
of $v$, precisely when all atoms of some disjunct of $\delta(q,\sigma)$ hold at
$u$. The conditions of weakness, hesitancy, and polarisation that define
\HTApm directly imply the following properties, for every state $q$ of a
component $Q_i$ of $\mathcal{A}$, every letter $\sigma$, 
and every disjunct $\gamma$ of $\delta(q,\sigma)$:
\begin{description}
    \item[(W)] $\mathrm{states}(\gamma) \subseteq Q_{\le i}$ ($= \bigcup_{j\le i} Q_j$);
    \item[(H)] if $Q_i$ is existential, then $\gamma$ contains no atom $(\square,q')$ with $q'\in Q_i$;
    \item[(P)] if $Q_i$ is universal, then $Q_i \subseteq F$.
\end{description}
These properties will be exploited towards the end of the proof.

Now, fix $x\in\overline{W}$. By definition of closure, for every $n\in\mathbb{N}$,
there is a word $y_n\in\Sigma^\omega$ such that
\begin{equation}\label{eq:approximant}
    w_n ~=~ x_{\le n}\cdot y_n ~\in~ W.
\end{equation}
We shall think of the $w_n$'s as approximants of $x$ within $W$: the word $w_n$
agrees with $x$ on positions $0,\ldots,n$. Since $\mathcal{A}$ recognises
$\triangle[W]$ and every branch of $\triangle[w_n]$ spells out $w_n\in W$, the
tree $\triangle[w_n]$ is accepted by $\mathcal{A}$, and hence $q_I\in I_0(w_n)$.

\smallskip
\noindent\emph{Step 1: Consecutive sets $I_k(w)$ and $I_{k+1}(w)$ are linked by transitions.}
We claim that for every $w\in\Sigma^\omega$, $k\in\mathbb{N}$, and $q\in I_k(w)$,
there is a disjunct $\gamma$ of $\delta(q,w(k))$ such that
\begin{equation}\label{eq:one-step}
    \mathrm{states}(\gamma) \subseteq I_{k+1}(w).
\end{equation}
Indeed, let $r$ be an accepting run of $\mathcal{A}^q$ on $\triangle[w_{\ge k}]$,
and let $u$ be the root of $r$. This root $u$ is labelled by $(q,v)$, where $v$
is the root of $\triangle[w_{\ge k}]$, which carries the label $w(k)$.
By definition of run, $u$ satisfies $\delta(q,w(k))$, so there is a disjunct
$\gamma$ of $\delta(q,w(k))$ all of whose atoms hold at $u$.
Consider any $p\in\mathrm{states}(\gamma)$ and any atom $\alpha\in\gamma$ that contains $p$.
Since $\alpha$ holds at node $u$, both for $\alpha=(\diamond,p)$ and
$\alpha=(\square,p)$, there is a child $u'$ of $u$ labelled by $(p,v')$, for
some child $v'$ of $v$.
The subtree of the run $r$ rooted at $u'$ is an accepting run of
$\mathcal{A}^p$ on the subtree of $\triangle[w_{\ge k}]$ rooted at $v'$, which is
isomorphic to $\triangle[w_{\ge k+1}]$. Hence $p\in I_{k+1}(w)$.
This proves the claim.

\smallskip
\noindent\emph{Step 2: A limit sequence compatible with $x$.}
Each approximant $w_n$ (defined in \cref{eq:approximant})
yields a sequence $I_0(w_n), I_1(w_n), \dots$ of subsets of $Q$.
From these infinitely many sequences, using an argument similar to
the proof of Ramsey's theorem, we shall extract a single sequence $J_0, J_1, \dots$
of subsets of $Q$ such that, for every $k$, the prefix $J_0,\dots,J_k$
is shared by infinitely many of the original sequences.
The construction refines an infinite set of indices depth by depth, that is,
it defines, by induction on $k\in\mathbb{N}$, an infinite set $N_k\subseteq\mathbb{N}$
of indices and a set $J_k\subseteq Q$ of states.
Given $k$, assume that $N_{k-1}$ has been defined and is infinite
(for convenience, let $N_{-1}=\mathbb{N}$).
Since $Q$ is finite, the function that maps each $n\in N_{k-1}$
to the set $I_k(w_n)$ takes only finitely many values,
so some value is taken for infinitely many $n\in N_{k-1}$.
Let $J_k$ be such a value and define $N_k=\{n\in N_{k-1} \::\: I_k(w_n)=J_k\}$,
which is infinite by the choice of $J_k$.
The above inductive construction yields a sequence of
infinite sets $\mathbb{N}=N_{-1}\supseteq N_0\supseteq N_1\supseteq\dots$
and a sequence of sets $J_0,J_1,\ldots\subseteq Q$ such that
\[
    I_h(w_n) ~=~ J_h
    \qquad\text{for all } k\in\mathbb{N}, \: h\le k, \: n\in N_k,
\]
since $n\in N_k\subseteq N_h$ for $h\le k$.
In summary, the sequence $J_0,J_1,\dots$ is a limit of the sequences
$I_0(w_n),I_1(w_n),\dots$: it need not coincide with any of them, but each of
its prefixes $J_0,\ldots,J_k$ coincides with the corresponding prefix of
$I_0(w_n),I_1(w_n),\ldots$ for infinitely many $n$ (specifically, for all $n\in N_k$).

Now, since the approximants $w_n$ agree with $x$ on longer and longer prefixes,
one expects the sets $J_k$ to inherit the transition link of Step~1,
now with respect to the letters of $x$.
We make this claim precise. For every $k\in\mathbb{N}$, fix an index
\[
    n_k\in N_{k+1} \qquad\text{with}\qquad n_k\ge k,
\]
which exists because $N_{k+1}$ is infinite, and let $z_k=(w_{n_k})_{\ge k+1}$ be
the \emph{recovery suffix} at depth $k$.
Since $n_k\ge k$, the approximant $w_{n_k}$ agrees with $x$ on positions
$0,\ldots,k$; thus $w_{n_k}=x_{\le k}\cdot z_k$ and, in particular,
$w_{n_k}(k)=x(k)$. Since $n_k\in N_{k+1}$, we also have $I_k(w_{n_k})=J_k$ and
$I_{k+1}(w_{n_k})=J_{k+1}$.
The limit sequence is \emph{compatible with $x$} in the following sense:
\begin{description}
    \item[(init)] $q_I\in J_0$;
    \item[(step)] for every $k\in\mathbb{N}$ and $q\in J_k$, there is a disjunct
        $\gamma_{q,k}$ of $\delta(q,x(k))$ with $\mathrm{states}(\gamma_{q,k})\subseteq J_{k+1}$;
    \item[(recover)] for every $k\in\mathbb{N}$, $J_{k+1}=I_0(z_k)$, that is,
        $\triangle[z_k]\in L(\mathcal{A}^p)$ for every $p\in J_{k+1}$.
\end{description}
Property (init) holds because $J_0=I_0(w_{n_0})$ contains $q_I$, the tree
$\triangle[w_{n_0}]$ being accepted by $\mathcal{A}$. Property (step) is precisely
Step~1 applied to $w_{n_k}$ at depth $k$: for $q\in J_k=I_k(w_{n_k})$ it provides a
disjunct $\gamma_{q,k}$ of $\delta(q,w_{n_k}(k))=\delta(q,x(k))$ with
$\mathrm{states}(\gamma_{q,k})\subseteq I_{k+1}(w_{n_k})=J_{k+1}$. Property (recover) is
the definition of $J_{k+1}=I_{k+1}(w_{n_k})$ unfolded: for every word $w$ and
depth $k$, $I_{k+1}(w)=I_0(w_{\ge k+1})$, and $(w_{n_k})_{\ge k+1}=z_k$.

Summing up, Properties (init) and (step) say that the sets $J_k$ behave with
respect to $x$ exactly as the sets $I_k(w_n)$ behave with respect to an accepted
approximant $w_n$, even though $x$ itself need not belong to $W$. Property
(recover) says that every state sent to depth $k+1$ admits an accepting run on
$\triangle[z_k]$. Nothing else about the limit sequence will be used hereafter.

\smallskip
\noindent\emph{Step 3: The tree and its accepting run.}
Let $t$ be the full binary tree with a distinguished branch $v_0,v_1,\ldots$,
called the \emph{spine}, satisfying the following conditions for every
$k\in\mathbb{N}$, where $v'_{k+1}$ denotes the child of $v_k$ that is not on the
spine: the node $v_k$ is labelled by $x(k)$, and the subtree of $t$ rooted at
$v'_{k+1}$ is isomorphic to $\triangle[z_k]$.
By construction, the spine spells out $x$, whereas any branch leaving the spine
at $v_k$ spells out $x_{\le k}\cdot z_k = w_{n_k}\in W$ (see \cref{fig:spine}).

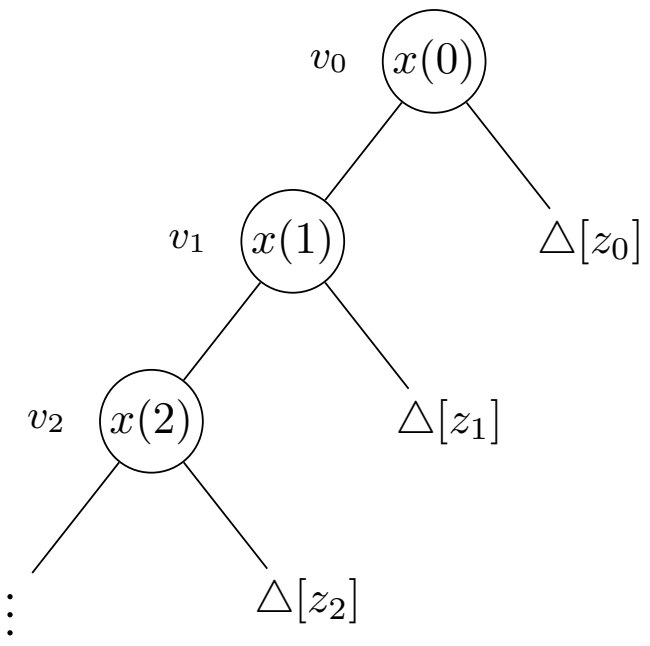
\begin{figure}[htbp]
\centering
\tikzset{
    level distance=1.4cm,
    level 1/.style={sibling distance=2.2cm},
    level 2/.style={sibling distance=2.2cm},
    level 3/.style={sibling distance=2.2cm},
    every node/.style={draw, circle, inner sep=0pt, minimum size=8mm},
    every label/.style={draw=none, rectangle, inner sep=3pt, font=\small},
    subtree node/.style={draw=none, rectangle, inner sep=2pt, minimum size=0pt}
}

\scalebox{0.85}{
\begin{tikzpicture}
    \useasboundingbox (-3.8, 0.5) rectangle (4.2, -4.5);

    \node[label=left:{$v_0$}] {$x(0)$}
        child {
            node[label=left:{$v_1$}] {$x(1)$}
            child {
                node[label=left:{$v_2$}] {$x(2)$}
                child {
                    node[draw=none, minimum size=0, font=\Large] {$\vdots$}
                    edge from parent
                }
                child {
                    node [subtree node] {$\ \ \triangle[z_2]$}
                }
            }
            child {
                node [subtree node] {$\ \ \triangle[z_1]$}
            }
        }
        child {
            node [subtree node] {$\ \ \triangle[z_0]$}
        };
\end{tikzpicture}
}
\caption{The tree $t$ with a spine that spells out $x\in\overline{W}$ and branches
leaving the spine that spell out $x_{\le k}\cdot z_k=w_{n_k}\in W$.}
\label{fig:spine}
\end{figure}

We define a run $r$ of $\mathcal{A}$ on $t$ top-down, maintaining the invariant that
every node of $r$ labelled by $(q,v_k)$ satisfies $q\in J_k$. The root of $r$ is
labelled by $(q_I,v_0)$, in accordance with (init). A node $u$ of $r$ labelled
by $(q,v_k)$ has the following children, determined by the disjunct
$\gamma_{q,k}$ of (step):
\begin{itemize}
    \item for every $(\square,p)\in \gamma_{q,k}$, two children labelled by
        $(p,v_{k+1})$ and $(p,v'_{k+1})$;
    \item for every $(\diamond,p)\in \gamma_{q,k}$, a single child labelled by
        $(p,v'_{k+1})$.
\end{itemize}
The invariant is preserved because $\mathrm{states}(\gamma_{q,k})\subseteq J_{k+1}$.
Below every child labelled by $(p,v'_{k+1})$ we attach an accepting run of
$\mathcal{A}^p$ on the subtree of $t$ rooted at $v'_{k+1}$, which is isomorphic to
$\triangle[z_k]$; such a run exists by (recover), as $p\in J_{k+1}$. This
completes the definition of $r$. Note that the construction discharges every
$\diamond$-atom off the spine, so that a state reaches the node $v_{k+1}$
along the spine only through a $\square$-atom of some disjunct $\gamma_{q,k}$.

We check that $r$ is a run. Its root is labelled by $(q_I,v_0)$, as required.
The other requirement for a run is that every node $u$ labelled
by $(q,v)$ must satisfy $\delta(q,\sigma)$, where $\sigma$ is the label of $v$.
This condition is local, since it depends only on the labels of the children
of $u$ in $r$ and on the children of $v$ in $t$. For a node $u$ of an attached
run $r'$, say a run of $\mathcal{A}^p$ on the subtree $t'$ of $t$ rooted at $v'_{k+1}$,
the children of $u$ in $r$ are its children in $r'$ and the children in $t$ of
the node read by $u$ are its children in $t'$; so $u$ satisfies the condition
in $r$ because it does in $r'$. It remains to consider a node $u$ of $r$
labelled by $(q,v_k)$. Every atom of $\gamma_{q,k}$ holds at $u$:
a $\square$-atom is witnessed at both children $v_{k+1}$ and $v'_{k+1}$ of $v_k$,
and a $\diamond$-atom is witnessed at the child $v'_{k+1}$.
Since $\gamma_{q,k}$ is a disjunct of $\delta(q,x(k))$, the node $u$ satisfies
$\delta(q,x(k))$, where $x(k)$ is precisely the label of $v_k$ in $t$.

It remains to check that $r$ is accepting.
Finite maximal paths are accepting by definition.
An infinite path that leaves the spine eventually runs inside one
of the attached accepting runs, hence it is accepting.
Consider finally an infinite path that stays on the spine, with labels
$(q_0,v_0),(q_1,v_1),(q_2,v_2),\dots$.
By the observation above, $(\square,q_{k+1})\in \gamma_{q_k,k}$ for every $k$,
where $\gamma_{q_k,k}$ is a disjunct of $\delta(q_k,x(k))$.
By (W), the index of the component containing $q_k$ is non-increasing in $k$,
so from some depth on all the states $q_k$ belong to the same component $Q_i$.
By (H), $Q_i$ is not existential, since $(\square,q_{k+1})$ with $q_{k+1}\in Q_i$
belongs to a disjunct of $\delta(q_k,x(k))$ with $q_k\in Q_i$.
Hence $Q_i$ is universal and, by (P), $Q_i\subseteq F$.
The path eventually visits only states of $F$ and is therefore accepting.

We conclude that $\mathcal{A}$ accepts $t$, whose spine spells out $x$.
\end{proof}

The proof of \cref{lem:twlemma} in the counter-free case goes as follows. 
Suppose that $\mathcal{A}$ is a \emph{counter-free} \HTApm recognising
$\triangle[W]$. Since counter-free \HTApm form a subclass of \HTApm, the
previous lemma already shows that $W$ is recognized by a \DSW, i.e.~a so-called
safety language. It remains to show that $W$ is recognized by a \emph{counter-free} \DSW. 
Since counter-free \HTApm are expressively equivalent to \FO \cite{BDMMP25}, 
the tree language $\triangle[W]$ is \FO-definable, and, since \FO is 
in particular a fragment of \MPL, also \MPL-definable. 
By the correspondence recalled just before \cref{prop:mpl-definability}
(a \WoT language is \MPL-definable exactly when its underlying 
word language is \FO-definable), we conclude that $W$ itself 
is \FO-definable. Finally, by \cite{BLS22} 
(see also the discussion preceding \cref{lem:dswtohwtpm}), 
$W$ is recognised by a counter-free \DSW.
This concludes the proof of \cref{lem:twlemma} in the counter-free case.

\begin{remark}
Observe that the proof of \cref{lem:closure} uses only properties (W), (H), and (P),
derived from the restrictions that define \HTApm. 
It therefore applies verbatim to every weak tree automaton that is polarised and 
whose existential components contain no $\square$-atom into themselves, without 
the bound on the number of $Q_i$-atoms per clause required by hesitancy, and 
without any condition on universal components beyond weakness. Since the converse
construction of \cref{lem:dswtohwtpm} produces an \HTApm, which belongs to this 
larger class, over \WoT languages the larger class recognises exactly the same 
\WoT languages recognised by \HTApm. 
This does not mean that the bounds can be dropped from the definition of \HTApm: 
they are what makes each component linearisable into a word automaton, on which 
the equivalence of \HTApm with \PDL and \WMCL \cite{Car15} rests, and it is this 
equivalence that enables the definability result of \cref{thm:fodeci}. 
\end{remark}





\end{document}